\documentclass[aps,prd,showpacs,onecolumn,twoside]{revtex4-2}%
\usepackage{amssymb}
\usepackage{mathrsfs}
\usepackage{amsfonts}
\usepackage{epstopdf}
\usepackage{bm,color,bbm}
\usepackage{amsmath}
\usepackage{graphicx}
\usepackage{natbib}
\usepackage[hidelinks]{hyperref}
\usepackage{caption}
\usepackage{subcaption}
\usepackage{fancyhdr}%
\providecommand{\U}[1]{\protect\rule{.1in}{.1in}}
\begin{document}

\title{\textbf{Invariance Properties of an Information Geometry-Based Complexity
Measure in Qubit Dynamics}}
\author{\textbf{Carlo Cafaro}$^{1}$ and \textbf{James Schneeloch}$^{2}$}
\affiliation{$^{1}$University at Albany-SUNY, Albany, NY 12222, USA}
\affiliation{$^{2}$Air Force Research Laboratory, Information Directorate, Rome, New York,
13441, USA}

\begin{abstract}
We investigate the transformation properties of a geometric complexity measure
for quantum evolutions of two-level systems. We show that the measure is
invariant under changes of basis and under time reversal, establishing these
symmetries explicitly for representative qubit dynamics. In contrast, time
translations generally change the complexity, revealing a nontrivial
dependence on the temporal placement of the evolution. Thus, while the measure
is insensitive to the choice of representation and to reversal of the
dynamical trajectory, it retains information about where the evolution is
situated in time. These results reveal a distinctive symmetry structure of the
proposed complexity measure and provide a geometric characterization of how
quantum dynamical complexity responds to fundamental transformations of the evolution.

\end{abstract}
\maketitle

\thispagestyle{fancy}

\section{Introduction}

Quantum physics encompasses several distinct notions of complexity
\cite{baiguera26,felice18}, including those associated with quantum states,
quantum circuits, and operators. Despite their diverse characteristics, these
measures share a common principle: the complexity of a composite system
typically scales with the number of fundamental components required to build
it. Depending on the context, this relationship can often be understood
through geometrically intuitive concepts such as lengths, spreads, and volumes.

\medskip

In quantum field theory, Krylov's state complexity \cite{bala22} defines
complexity as the minimal extent of a wavefunction's distribution within
Hilbert space, whereas Krylov's operator complexity \cite{parker19} quantifies
the rate at which operators spread across operator space during evolution. A
unified framework for these two facets of Krylov complexity is proposed in
Ref. \cite{banerjee23}, building upon early geometric approaches explored in
Refs. \cite{caputa22,caputa21}. For instance, analysis of irrational
two-dimensional conformal field theories in Ref. \cite{caputa21} reveals that
Krylov operator complexity is directly proportional to the volume in the
information geometry defined by the Fubini-Study metric. Furthermore, Ref.
\cite{craps24} demonstrates that the time-averaged state Krylov complexity can
be expressed as a matrix trace, which establishes an upper bound on Nielsen
complexity- a geometric measure based on geodesic flows on curved manifolds
with a specialized penalty schedule for the Krylov basis. However, as noted in
Ref. \cite{rolph24}, Krylov complexities across three states do not satisfy
the triangle inequality, meaning they cannot serve as a rigorous distance
measure; no metric exists for which Krylov complexity accurately represents
the shortest path length to a target state or operator, a limitation clearly
visible even in the simplest single-qubit scenario. Conversely, Ref.
\cite{nath25} shows that for a single qubit, the square root of Krylov's state
complexity successfully measures the distance between time-evolved states by
explicitly constructing a parameter space onto which Hilbert space states are
mapped. Expanding on these geometric perspectives, Refs. \cite{leo25,emma25}
introduced a metric to evaluate the complexity of quantum evolution based on
the ratio of Bloch sphere volume differences- specifically, the difference
between accessible and accessed volumes during transitions- utilizing the
Fubini-Study metric for both time-optimal and suboptimal Hamiltonian
evolutions. Building directly on this framework, Ref. \cite{emma26} compared
Krylov state complexity with this information-geometric complexity measure for
the quantum evolution of two-level systems proposed in Refs.
\cite{leo25,emma25}.

\medskip

Investigating the invariance properties of a complexity measure is important
for determining whether the quantity captures genuine physical features of a
dynamical process or instead depends on arbitrary aspects of its description.
Basis invariance is particularly relevant in quantum dynamics, where the same
physical state can be represented in different bases without changing the
underlying physics. A complexity measure that remains invariant under a change
of basis therefore characterizes properties intrinsic to the state or its
evolution, rather than features associated with a particular representation.
Time-reversal invariance provides a complementary physical criterion by
probing the behavior of the complexity under a reversal of the direction of
dynamical evolution. Its behavior under time reversal can reveal whether the
measure distinguishes a trajectory from its time-reversed counterpart, thereby
providing insight into its sensitivity to time-directed features of the
dynamics. In this sense, time-reversal invariance can be viewed as a test of
whether the complexity is sensitive to the physical arrow of time. Finally,
the absence of time-translation invariance indicates that the complexity may
depend explicitly on the temporal location at which the system is examined,
rather than solely on the duration of the evolution. This feature is
particularly relevant for nonstationary or externally driven systems, in which
the dynamical conditions can vary with time. Taken together, these three
properties help distinguish representation-dependent effects from genuinely
dynamical features and thereby clarify the physical content and significance
of the proposed complexity measure.

\medskip

While aspects of basis dependence \cite{hash18}, time-reversal symmetry
\cite{torres24}, and time-translation invariance \cite{rolph24} of complexity
have been considered separately in different approaches to quantum complexity,
a systematic analysis of these invariance properties provides a useful
framework for assessing the physical content of a dynamical complexity
measure. Indeed, basis dependence has been examined in the context of
holographic complexity in Ref. \cite{hash18}, while time-reversal symmetry has
been investigated for geometric notions of circuit complexity in Ref.
\cite{torres24}. More recently, the question of time-translation invariance
has been addressed in the context of Krylov complexity in Ref. \cite{rolph24}.
However, these three invariance properties have not yet been systematically
examined for the complexity measure for qubit dynamics proposed in Refs.
\cite{leo25,emma25,emma26}. In this paper, we investigate these properties and
thereby further characterize the physical and geometric content of this measure.

\medskip

The analysis presented in this paper is guided by three fundamental questions:

\begin{enumerate}
\item[{[i]}] Is the complexity measure in Refs. \cite{leo25,emma25,emma26}
invariant under a change of basis? In other words, does it quantify intrinsic
properties of the quantum dynamics, independently of the particular
representation used to describe the system?

\item[{[ii]}] How does this complexity measure behave under time reversal?
Specifically, does the complexity remain unchanged when a dynamical trajectory
is replaced by its physically time-reversed counterpart, or does it retain
information about the direction of the dynamics?

\item[{[iii]}] Is this complexity measure invariant under time translations?
That is, does its value depend only on the duration and structure of the
evolution, or can it depend explicitly on the time at which the dynamics takes
place, as may occur in nonstationary or externally driven systems?

\medskip
\end{enumerate}

The first question examines whether the measure captures intrinsic features of
the quantum dynamics rather than properties associated with a particular
representation. The second probes whether the measure is sensitive to the
direction of dynamical evolution, while the third asks whether the complexity
depends solely on the structure and duration of the evolution or also on the
specific time at which it takes place. Addressing these questions is essential
for assessing the physical significance and robustness of the proposed
complexity measure, as they help distinguish features intrinsic to the
underlying dynamics from those that may depend on the choice of representation
or temporal reference.

\medskip

The rest of the paper is structured as follows. In Section II, we introduce
the essential features of our complexity measure for quantum evolutions
restricted to two-level systems. In Section III, after presenting some useful
preliminary remarks, we demonstrate that our complexity measure is
basis-independent and illustrate this property through simple examples of
qubit dynamics. In Section IV, after introducing the notion of the
time-reversal operator in quantum mechanics, we show that our complexity
measure is invariant under time reversal and illustrate this invariance
through simple applications. In Section V, we investigate the violation of
time-translation invariance of our complexity measure, supported by simple
considerations and examples. In Section VI, we present our concluding remarks.
Finally, further supporting derivations are provided in Appendix A and
Appendix B.

\section{Complexity}

Following Refs.~\cite{leo25,emma25,emma26}, we characterize the complexity of
single-qubit quantum evolutions generated by stationary and nonstationary
Hamiltonians over a finite time interval $[t_{A}$, $t_{B}]$. We define the
information-geometric (IG) complexity as
\begin{equation}
\mathrm{C}\left(  t_{A}\text{, }t_{B}\right)  \overset{\text{def}}{=}%
\frac{\mathrm{V}_{\max}\left(  t_{A}\text{, }t_{B}\right)  -\overline
{\mathrm{V}}\left(  t_{A}\text{, }t_{B}\right)  }{\mathrm{V}_{\max}\left(
t_{A}\text{, }t_{B}\right)  }\text{,} \label{QCD}%
\end{equation}
where $\overline{\mathrm{V}}$ is the time-averaged volume accessed during the
evolution and $\mathrm{V}_{\max}$ is the corresponding maximally accessible
volume. Thus, $\mathrm{C}$ measures the fraction of accessible volume that
remains unexplored.

The choice to define the complexity in terms of the fraction of accessible
parameter-space volume that remains unexplored, rather than the fraction that
is explored, is motivated by the physical interpretation of the accessible
volume as a geometric resource available to the evolution. Since the maximally
accessible volume provides the natural reference for characterizing this
resource, the portion that is not explored represents the amount of available
geometric space left unused by the dynamics. The proposed complexity therefore
measures, in normalized form, this unused geometric resource: evolutions that
exploit a larger fraction of the accessible space have lower complexity,
whereas evolutions that leave a larger fraction unexplored have higher
complexity. In this sense, the measure quantifies not simply how much of the
parameter space is accessed, but how efficiently the available geometric space
is utilized by the quantum evolution.

\subsection{Background motivation}

The motivation for this construction becomes clearer by comparing the
classical probabilistic and quantum settings and, in parallel, recalling the
notion of complexity in Bayesian model selection.

First, in the classical probabilistic setting, the dynamics is described by
entropic geodesics on generally higher-dimensional curved statistical
manifolds \cite{cafaro07,cafarothesis,cafaro17}, whereas here a pure two-level
quantum state evolves deterministically, either geodesically or
nongeodesically, on the two-dimensional Bloch sphere. The natural metrics are
correspondingly different: the Fisher-Rao metric in classical information
geometry and the Fubini-Study metric for pure quantum states. In addition, the
accessible parameter space is bounded in the quantum case, in contrast to the
generally unbounded parameter spaces of classical statistical models, such as
the family of Gaussian distributions. Finally, although deterministic quantum
dynamics is typically less intricate at the fine-grained level, temporal
averaging remains useful for suppressing instantaneous details and
characterizing the global behavior over the interval of interest. Unlike the
classical entropic setting, however, no asymptotic-time limit is required
here: we consider deterministic finite-time quantum processes, for which an
asymptotic regime need not be defined.

Second, in Bayesian model selection, the so-called Bayesian complexity is
defined as the logarithm of the ratio between the total model volume and the
volume of distinguishable distributions close to the truth, \textrm{C}%
$_{\mathrm{Bayesian}}\overset{\text{def}}{=}\ln\left[  V(f)/V_{\mathrm{c}%
}(f)\right]  $, where $V_{\mathrm{c}}(f)$ and $V(f)$ denote the volume of the
distinguishable distributions in $f$ that come close to the truth and the
total volume of the model family $f$, respectively \cite{myung00}. Thus, a
model is considered complex when only a small fraction $V_{\mathrm{c}%
}(f)/V(f)$ of its distinguishable distributions lies near the truth
\cite{myung00}. By analogy, identifying $V_{\mathrm{c}}\leftrightarrow
\overline{\mathrm{V}}$ and $V\leftrightarrow\mathrm{V}_{\max}$, we introduce
the ratio $\overline{\mathrm{V}}/\mathrm{V}_{\max}$ to compare Hamiltonian
evolutions, including those associated with parametric regions of different
dimensionality. This ratio quantifies the fraction of the accessible volume
actually occupied by the evolution and therefore penalizes evolutions
exploring only a small portion of the accessible region. Accordingly, a
complex quantum Hamiltonian evolution is characterized by a small
$\overline{\mathrm{V}}/\mathrm{V}_{\max}$, or equivalently by a large
unoccupied fraction $\left(  \mathrm{V}_{\max}-\overline{\mathrm{V}}\right)
/\mathrm{V}_{\max}$.

\subsection{Formal construction}

We next specify the accessed volume. The time-dependent Schr\"{o}dinger
equation $i\hslash\partial_{t}\left\vert \psi(t)\right\rangle =\mathrm{H}%
\left(  t\right)  \left\vert \psi(t)\right\rangle $ determines the normalized
state, which may be written in the computational basis as $|\psi
(t)\rangle=c_{0}(t)|0\rangle+c_{1}(t)|1\rangle$, with
\begin{equation}
c_{0}(t)\overset{\text{def}}{=}\langle0|\psi(t)\rangle=|c_{0}(t)|e^{i\phi
_{0}(t)}\text{, and }c_{1}(t)\overset{\text{def}}{=}\langle1|\psi
(t)\rangle=|c_{1}(t)|e^{i\phi_{1}(t)}\text{.} \label{qa}%
\end{equation}
Removing the irrelevant global phase, the state can be expressed in the
standard Bloch-sphere form
\begin{equation}
|\psi(t)\rangle=\cos\!\left[  \frac{\theta(t)}{2}\right]  |0\rangle
+e^{i\varphi(t)}\sin\!\left[  \frac{\theta(t)}{2}\right]  |1\rangle\text{,}
\label{qa2}%
\end{equation}
where $\theta(t)\overset{\text{def}}{=}2\arctan\left[  |c_{1}(t)|/|c_{0}%
(t)|\right]  \!$ and $\varphi(t)\overset{\text{def}}{=}\phi_{1}(t)-\phi
_{0}(t)=\arg[c_{1}(t)]-\arg[c_{0}(t)]$. When the real parts of both amplitudes
are positive, $\varphi(t)$ reduces to
\begin{equation}
\varphi(t)=\arctan\!\left(  \frac{\operatorname{Im}[c_{1}(t)]}%
{\operatorname{Re}[c_{1}(t)]}\right)  -\arctan\!\left(  \frac
{\operatorname{Im}[c_{0}(t)]}{\operatorname{Re}[c_{0}(t)]}\right)  \text{.}%
\end{equation}
More generally, the phases should be evaluated using the two-argument
arctangent, $\arg(z)=\operatorname{atan2}(y$, $x)$ for $z\overset{\text{def}%
}{=}x+iy$; see, e.g., Ref.~\cite{grad00}. The unit Bloch vector corresponding
to $|\psi(t)\rangle$ in Eq. (\ref{qa2}) is
\begin{equation}
\mathbf{a}\left(  t\right)  \overset{\text{def}}{=}(\sin\left[  \theta\left(
t\right)  \right]  \cos\left[  \varphi\left(  t\right)  \right]  \text{, }%
\sin\left[  \theta\left(  t\right)  \right]  \sin\left[  \varphi\left(
t\right)  \right]  \text{, }\cos\left[  \theta\left(  t\right)  \right]
)\text{.}%
\end{equation}
For an evolution from $|A\rangle\overset{\text{def}}{=}|\psi(t_{A})\rangle$ to
$|B\rangle\overset{\text{def}}{=}|\psi(t_{B})\rangle$, we define the accessed
volume as the temporal average
\begin{equation}
\overline{\mathrm{V}}(t_{A}\text{, }t_{B})\overset{\text{def}}{=}\frac
{1}{t_{B}-t_{A}}\int_{t_{A}}^{t_{B}}V(t)\,dt\text{.} \label{avgcomplexity}%
\end{equation}
Here $V(t)$ denotes the instantaneous volume,
\begin{equation}
V(t)=V(\theta(t)\text{, }\varphi(t))\overset{\text{def}}{=}\mathrm{vol}%
\!\left[  \mathcal{D}_{\mathrm{accessed}}(\theta(t)\text{, }\varphi
(t))\right]  \text{,} \label{local-complexity}%
\end{equation}
with
\begin{equation}
\mathrm{vol}\!\left[  \mathcal{D}_{\mathrm{accessed}}(\theta(t)\text{,
}\varphi(t))\right]  \overset{\text{def}}{=}\int\int_{\mathcal{D}%
_{\mathrm{accessed}}}\sqrt{g_{\mathrm{FS}}(\theta\text{, }\varphi)}%
\,d\theta\,d\varphi\text{.} \label{q3}%
\end{equation}
In Eq. (\ref{q3})\textbf{,} $g_{\mathrm{FS}}\left(  \theta\text{, }%
\varphi\right)  \overset{\text{def}}{=}\sin^{2}(\theta)/16$ is the determinant
of the metric tensor associated with the Fubini-Study line element
$ds_{\mathrm{FS}}^{2}\overset{\text{def}}{=}(1/4)\left[  d\theta^{2}+\sin
^{2}(\theta)d\varphi^{2}\right]  $, while $\rho_{\mathrm{FS}}\left(
\theta\text{, }\varphi\right)  \overset{\text{def}}{=}\sqrt{g_{\mathrm{FS}%
}\left(  \theta\text{, }\varphi\right)  }$ is the corresponding area-density
factor. This is a geometric weighting factor that accounts for the fact that
equal coordinate increments do not correspond to equal geometric areas
everywhere on the Bloch sphere. The region $\mathcal{D}_{\mathrm{accessed}}$
is taken to be the coordinate-based bounding region
\begin{equation}
\mathcal{D}_{\mathrm{accessed}}[\theta(t)\text{, }\varphi(t)]\overset
{\text{def}}{=}[\theta(t_{A})\text{, }\theta(t)]\times\lbrack\varphi
(t_{A})\text{, }\varphi(t)]\subset\lbrack0\text{, }\pi]_{\theta}\times
\lbrack0\text{, }2\pi)_{\varphi}\text{.} \label{j5B}%
\end{equation}

We emphasize that $\mathcal{D}_{\mathrm{accessed}}$ does not represent the
exact geometric image of the dynamical trajectory segment up to time $t$.
Rather, it defines a coordinate-based bounding region determined by the
endpoint coordinates $\left(  \theta\left(  t_{A}\right)  \text{, }%
\varphi\left(  t_{A}\right)  \right)  $ and $\left(  \theta\left(  t\right)
\text{, }\varphi\left(  t\right)  \right)  $. This region serves as a
convenient proxy for characterizing the two-dimensional portion of the Bloch
sphere explored during the quantum evolution. In particular, it provides a
simple and computationally tractable approximation of the explored region by
capturing the coordinate ranges spanned by the trajectory within the chosen
Bloch-sphere parametrization, while avoiding the difficulties associated with
determining the exact geometric region associated with the dynamical path. A
geometrically exact definition of the area associated with the quantum
evolution requires additional structure. Indeed, a single quantum trajectory
is a one-dimensional curve and, therefore, has zero two-dimensional area.
Consequently, a nonzero swept area cannot be defined solely in terms of the
trajectory itself; one must specify how the trajectory is used to construct a
two-dimensional region. One possible approach is to define the swept area as
the area enclosed by the actual dynamical trajectory and a reference curve
connecting the same initial and final points. Such a construction, however,
depends on the choice of reference curve and therefore requires an additional
convention. A natural choice is to take the reference curve to be the geodesic
connecting the two endpoints on the Bloch sphere. In what follows, whenever we
refer to the accessed volume of the quantum system, we mean the volume
associated with the coordinate-based bounding region defined above.

For nonconstant $\theta$ and $\varphi$, $V(t)=(1/4)\left\vert \left(
\cos\left[  \theta\left(  t_{A}\right)  \right]  -\cos\left[  \theta\left(
t\right)  \right]  \right)  \left(  \varphi(t)-\varphi(t_{A})\right)
\right\vert $. If $\theta(t)=\theta_{0}$ is constant, the evolution is
effectively one-dimensional and $V(t)=(1/2)\left\vert \sin\left(  \theta
_{0}\right)  \left[  \varphi\left(  t\right)  -\varphi\left(  t_{A}\right)
\right]  \right\vert $. Similarly, if $\varphi(t)=\varphi_{0}$ is constant,
$V(t)=(1/2)\left\vert \theta(t)-\theta(t_{A})\right\vert $. Thus, supposing
that the tilde symbol represents the time-average procedure, the accessed
volume $\overline{\mathrm{V}}\left(  t_{A}\text{, }t_{B}\right)  $ can be
rewritten as
\begin{equation}
\overline{\mathrm{V}}(t_{A}\text{, }t_{B})\overset{\text{def}}{=}%
\widetilde{\mathrm{vol}}\left[  \mathcal{D}_{\mathrm{accessed}}(\theta
(t)\text{, }\varphi(t))\right]  \text{, }t_{A}\leq t\leq t_{B}\text{.}%
\label{cafe1}%
\end{equation}
To normalize the accessed volume, we introduce the maximally accessible
volume
\begin{equation}
\mathrm{V}_{\max}(t_{A}\text{, }t_{B})\overset{\text{def}}{=}\mathrm{vol}%
\left[  \mathcal{D}_{\mathrm{accessible}}(\theta\text{, }\varphi)\right]
=\int\!\!\int_{\mathcal{D}_{\mathrm{accessible}}}\sqrt{g_{\mathrm{FS}}%
(\theta\text{, }\varphi)}\,d\theta\,d\varphi\text{.}\label{j4}%
\end{equation}
For a transition between $\left\vert A\right\rangle \overset{\text{def}}%
{=}\left\vert \psi\left(  t_{A}\right)  \right\rangle =|\psi_{A}(\theta_{A}$,
$\varphi_{A})\rangle$ and $\left\vert B\right\rangle \overset{\text{def}}%
{=}\left\vert \psi\left(  t_{B}\right)  \right\rangle =|\psi_{B}(\theta_{B}$,
$\varphi_{B})\rangle$, we define
\begin{equation}
\mathcal{D}_{\mathrm{accessible}}(\theta\text{, }\varphi)\overset{\text{def}%
}{=}\left\{  (\theta\text{, }\varphi):\theta_{\min}\leq\theta\leq\theta_{\max
}\text{, }\varphi_{\min}\leq\varphi\leq\varphi_{\max}\right\}  \text{,}%
\label{j5}%
\end{equation}
where%
\begin{equation}
\theta_{\min}\overset{\text{def}}{=}\min_{t_{A}\leq t\leq t_{B}}%
\theta(t)\text{, }\theta_{\max}\overset{\text{def}}{=}\max_{t_{A}\leq t\leq
t_{B}}\theta(t)\text{, }\varphi_{\min}\overset{\text{def}}{=}\min_{t_{A}\leq
t\leq t_{B}}\varphi(t)\text{, and }\varphi_{\max}\overset{\text{def}}{=}%
\max_{t_{A}\leq t\leq t_{B}}\varphi(t)\text{.}\label{minmax}%
\end{equation}
Here $\varphi$ is understood on the branch $\varphi\in\lbrack0$, $2\pi)$, with
$\varphi_{\min}\leq\varphi_{\max}$ and no wrap-around intervals. At the
coordinate singularities $\theta=0$, $\pi$, where $\varphi$ is undefined, all
values of $\varphi$ are identified. Consequently, $\mathcal{D}%
_{\mathrm{accessed}}\subset\mathcal{D}_{\mathrm{accessible}}\subset\lbrack0$,
$\pi]_{\theta}\times\lbrack0$, $2\pi)_{\varphi}$.

The complexity in Eq.~(\ref{QCD}) therefore compares the time-averaged volume
actually accessed by a Hamiltonian evolution with the volume available to that
evolution. A small ratio $\overline{\mathrm{V}}/\mathrm{V}_{\max}$ corresponds
to a large unexplored fraction and hence to large IG complexity, whereas
extensive exploration of the accessible region yields low complexity. In this
sense, the present measure quantifies not the explored volume itself, but the
fraction of accessible dynamical volume left unused. This interpretation is
the quantum counterpart of the volume-ratio perspective underlying the
construction discussed in Refs.~\cite{leo25,emma25,emma26}.\begin{figure}[t]
\centering
\includegraphics[width=1.0\textwidth] {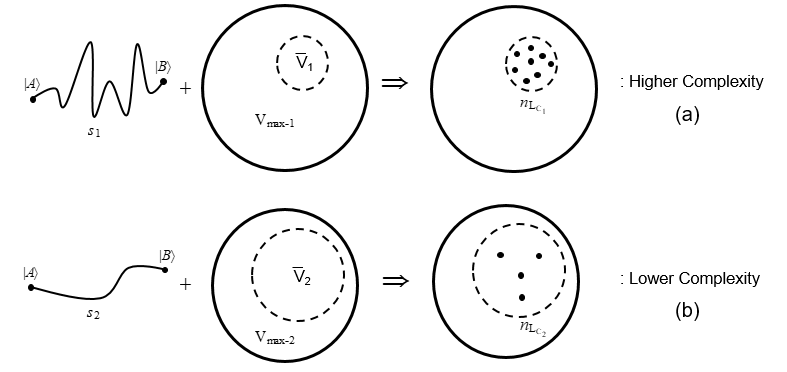}\caption{A visual representation
illustrating the concept of complexity \textrm{C}$\left(  t_{A}\text{, }%
t_{B}\right)  $ with $t_{A}\leq t\leq t_{B}$. In (a), we consider a highly
complex situation in which the accessed volume $\overline{\mathrm{V}}_{1}$,
represented by the region enclosed by the dashed circle, constitutes only a
small fraction of the total accessible volume \textrm{V}$_{\max\text{-}1}$,
enclosed by the thick solid circle. Conversely, (b) illustrates a less complex
situation, in which the accessed volume $\overline{\mathrm{V}}_{2}$ represents
a larger fraction of the corresponding total accessible volume \textrm{V}%
$_{\max\text{-}2}$. The length $s$ of a dynamical path provides an estimate of
the maximum number $n_{s}$ of statistically distinguishable states along that
path. In general, the more complex scenario in (a) is associated with a longer
quantum path of length $s_{1}$, while only a small fraction ($\overline
{\mathrm{V}}_{1}/\mathrm{V}_{\max\text{-}1}$) of the total accessible volume
is explored. By contrast, the less complex scenario in (b) is typically
associated with a shorter quantum path, $s_{2}\leq s_{1}$, that explores a
larger fraction ($\overline{\mathrm{V}}_{2}/\mathrm{V}_{\max\text{-}2}$) of
the total accessible volume \textrm{V}$_{\max\text{-}2}$, satisfying
$\overline{\mathrm{V}}_{2}/\mathrm{V}_{\max\text{-}2}\geq\overline{\mathrm{V}%
}_{1}/\mathrm{V}_{\max\text{-}1}$. The dimensionless number $n_{\mathrm{L}%
_{\mathrm{C}}}$ of statistically distinguishable points within an accessed
volume $\overline{\mathrm{V}}$ is proportional to the square of the dynamical
path length $s^{2}$, enhanced by a factor given by the inverse of the explored
volume fraction, $\overline{\mathrm{V}}/\mathrm{V}_{\max}$, where $0\leq$
$\overline{\mathrm{V}}/\mathrm{V}_{\max}\leq1$. Accordingly, the two scenarios
depicted in (a) and (b) can be characterized by the complexity-scaled length
\textrm{L}$_{\mathrm{C}}$, defined through $n_{\mathrm{L}_{\mathrm{C}}%
}\overset{\text{def}}{=}$\textrm{L}$_{\mathrm{C}}^{2}/s_{0}^{2}=(s^{2}%
/s_{0}^{2})\cdot(\overline{\mathrm{V}}/\mathrm{V}_{\max})^{-1}$, where $s_{0}$
denotes the length of the geodesic path from $\left\vert A\right\rangle $ to
$\left\vert B\right\rangle $.}%
\end{figure}

\subsection{Complexity-scaled length}

While ranking quantum evolutions by geodesic efficiency $\eta_{\mathrm{GE}%
}\overset{\text{def}}{=}s_{0}/s$ \cite{anandan90} is straightforward,
accounting for the average volume of the accessed parametric region
$\overline{\mathrm{V}}(t_{A}$, $t_{B})$ relative to the maximum accessible
volume \textrm{V}$_{\max}(t_{A}$, $t_{B})$ reveals a more subtle picture.
Here, $s_{0}$ is the shortest geodesic distance between the initial and final
states in projective Hilbert space, while $s$ is the length of the actual
dynamical trajectory connecting them. To capture this subtlety, we introduce
the complexity-scaled length%
\begin{equation}
\mathrm{L}_{\mathrm{C}}(t_{A}\text{, }t_{B})\overset{\text{def}}{=}%
s(t_{A}\text{, }t_{B})\left[  \overline{\mathrm{V}}(t_{A}\text{, }%
t_{B})/\mathrm{V}_{\max}(t_{A}\text{, }t_{B})\right]  ^{-1/2}\text{.}%
\end{equation}
From a dimensional perspective, this quantity emerges from the scaling
relation $s^{2}:\overline{\mathrm{V}}=\mathrm{L}_{\mathrm{C}}^{2}%
:\mathrm{V}_{\max}$ (noting that these parametric regions are
two-dimensional). Our intuition behind the proposed complexity-scaled length
is that, for fixed initial and final states, a shorter path exploring a larger
fraction of the locally accessible parameter space is less complex than a
longer path exploring a smaller fraction. Thus, $\mathrm{L}_{\mathrm{C}}$
captures the interplay between path length and the fraction of accessible
parametric volume explored by the evolution. Consequently, a more efficient
evolution is not necessarily less complex; rather, lower complexity
corresponds to an average accessed volume that approaches the maximum
accessible volume. Using $\mathrm{C}\left(  t_{A}\text{, }t_{B}\right)  $ in
Eq. (\ref{QCD}) to represent this volume ratio, $\mathrm{L}_{\mathrm{C}}%
(t_{A}$, $t_{B})$ can be alternatively expressed as:%
\begin{equation}
\mathrm{L}_{\mathrm{C}}(t_{A}\text{, }t_{B})=s(t_{A}\text{, }t_{B})\left[
1-\mathrm{C}\left(  t_{A}\text{, }t_{B}\right)  \right]  ^{-1/2}\text{.}%
\end{equation}
Since $0\leq\mathrm{C}\left(  t_{A}\text{, }t_{B}\right)  \leq1$, it follows
that $\mathrm{L}_{\mathrm{C}}(t_{A}$, $t_{B})\geq s(t_{A}$, $t_{B})$.
Furthermore, a longer path $s_{2}(t_{A}$, $t_{B})\geq s_{1}(t_{A}$, $t_{B})$
does not necessarily yield a larger complexity-scaled length $\mathrm{L}%
_{\mathrm{C}_{2}}(t_{A}$, $t_{B})\geq\mathrm{L}_{\mathrm{C}_{1}}(t_{A}$,
$t_{B})$. If $\mathrm{C}_{2}\left(  t_{A}\text{, }t_{B}\right)  $ is
sufficiently smaller than $\mathrm{C}_{1}\left(  t_{A}\text{, }t_{B}\right)  $
and $s_{2}(t_{A}$, $t_{B})$ does not significantly exceed $s_{1}(t_{A}$,
$t_{B})$, we can have $\mathrm{L}_{\mathrm{C}_{2}}(t_{A}$, $t_{B}%
)\leq\mathrm{L}_{\mathrm{C}_{1}}(t_{A}$, $t_{B})$, meaning evolutions yielding
longer paths can exhibit smaller complexity-scaled lengths provided their
accessed volumes approach the maximum accessible volume. For a visual
representation of $\mathrm{C}\left(  t_{A}\text{, }t_{B}\right)  $ in\ Eq.
(\ref{QCD}), we refer to Fig. $1$.

Having introduced our complexity measure, we now turn to an analysis of its
basis-invariance properties

\section{Basis invariance of complexity}

In this section, after introducing some preliminaries, we discuss the basis
independence of our complexity measure and illustrate this property through
simple examples of qubit dynamics.\begin{figure}[t]
\centering
\includegraphics[width=0.75\textwidth] {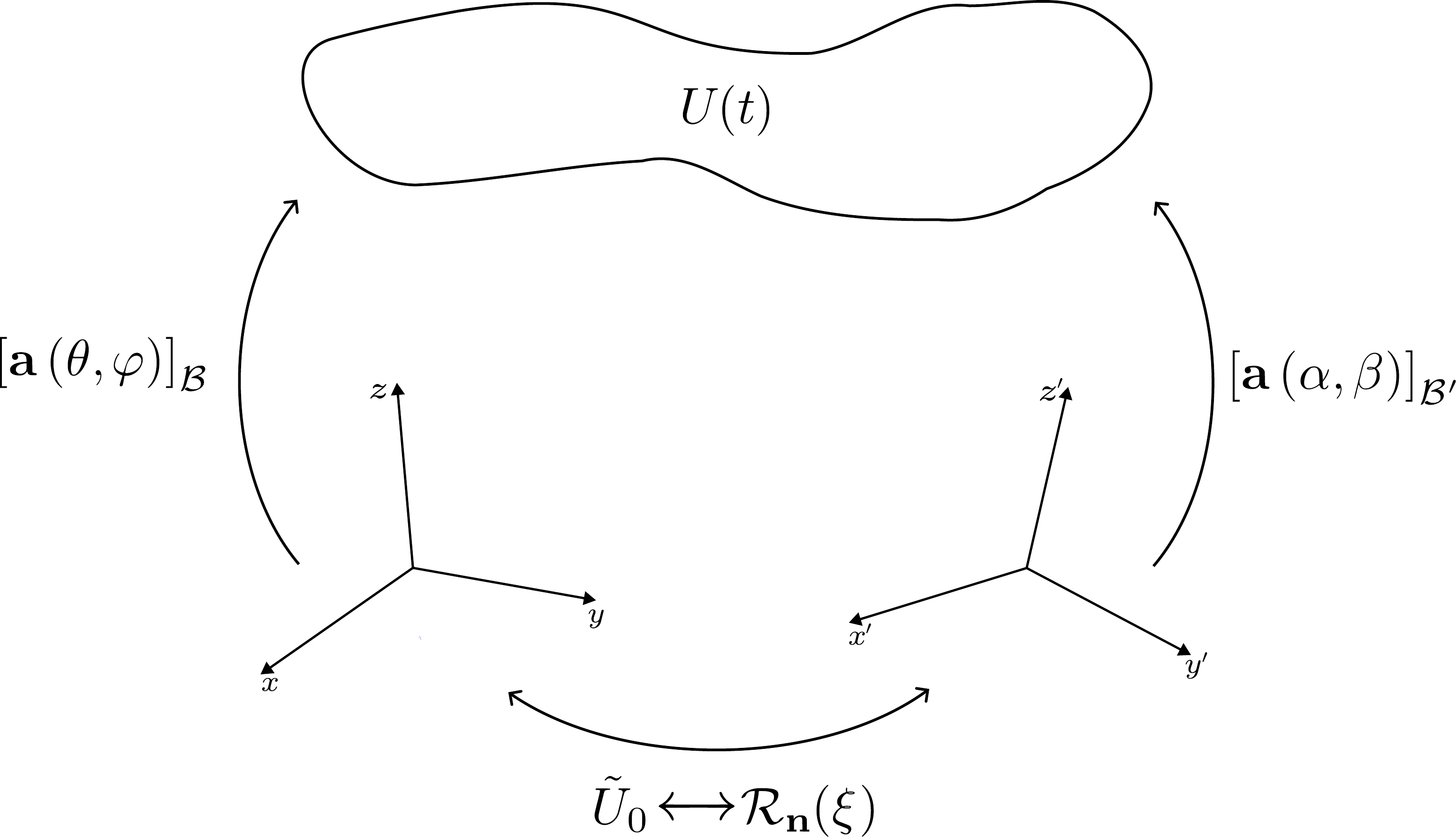}\caption{Illustrative depiction
of the main quantities characterizing the dynamics of a qubit in an evolving
state $\left\vert \psi\left(  t\right)  \right\rangle =U(t)\left\vert
\psi\left(  0\right)  \right\rangle $, described with respect to two different
orthonormal bases, $\mathcal{B}$ and $\mathcal{B}^{\prime}$. Here, $U(t)$
denotes the unitary time-evolution operator, while$\left[  \mathbf{a}\left(
\theta\text{, }\varphi\right)  \right]  _{\mathcal{B}}$ and $\left[
\mathbf{a}\left(  \alpha\text{, }\beta\right)  \right]  _{\mathcal{B}^{\prime
}}$ are two representations of the Bloch vector $\mathbf{a}$ associated with
$\lvert\psi(t)\rangle$, expressed in the respective bases. In the basis
$\mathcal{B}$, the Bloch vector is represented as $\left[  \mathbf{a}\left(
\theta\text{, }\varphi\right)  \right]  _{\mathcal{B}}\mathbf{=}\sin
(\theta)\cos\left(  \varphi\right)  \hat{x}+\sin(\theta)\sin(\varphi)\hat
{y}+\cos\left(  \theta\right)  \hat{z}$, whereas in the basis $\mathcal{B}%
^{\prime}$, it is represented as $\left[  \mathbf{a}\left(  \alpha\text{,
}\beta\right)  \right]  _{\mathcal{B}^{\prime}}=\sin(\alpha)\cos\left(
\beta\right)  \hat{x}^{\prime}+\sin(\alpha)\sin(\beta)\hat{y}^{\prime}%
+\cos\left(  \alpha\right)  \hat{z}^{\prime}$. The pairs $\left(
\theta\text{, }\varphi\right)  $ and $\left(  \alpha\text{, }\beta\right)  $
denote the corresponding spherical coordinates of the Bloch vector on the
Bloch sphere in the two bases, respectively. The two bases are related by
$\mathcal{B}^{\prime}=U_{0}\mathcal{B}$, where $U_{0}\in\mathrm{U}\left(
2\text{; }\mathbb{C}\right)  $ is a unitary matrix. The corresponding
special-unitary matrix is obtained as $\tilde{U}_{0}\overset{\text{def}}%
{=}\left[  \det(U_{0})\right]  ^{-1/2}U_{0}\in\mathrm{SU}\left(  2\text{;
}\mathbb{C}\right)  .$Through the double-cover homomorphism \textrm{SU}%
$\left(  2\text{; }\mathbb{C}\right)  \rightarrow\mathrm{SO}\left(  3\text{;
}\mathbb{R}\right)  $, the matrix $\tilde{U}_{0}$ determines a rotation
$\mathcal{R}_{\mathbf{n}}\left(  \xi\right)  \in\mathrm{SO}\left(  3\text{;
}\mathbb{R}\right)  $, representing a rotation by an angle $\xi$ about the
axis $\mathbf{n}$. Consequently, the two Bloch-vector representations are
related by $[\mathbf{a}(\alpha$, $\beta)]_{\mathcal{B}^{\prime}}%
=\mathcal{R}_{\mathbf{n}}\left(  \xi\right)  [\mathbf{a}(\theta$,
$\varphi)]_{\mathcal{B}}$. Thus, the same physical Bloch vector admits
different spherical-coordinate representations depending on the choice of
orthonormal basis, with the corresponding representations related by the
$\mathrm{SO}\left(  3\text{; }\mathbb{R}\right)  $ rotation induced by the
\textrm{SU}$\left(  2\text{; }\mathbb{C}\right)  $ transformation. The
complexity of the dynamical path generated by $\left\vert \psi\left(
t\right)  \right\rangle $ is independent of the particular representation of
the state on the Bloch sphere. Accordingly, our proposed complexity measure is
invariant under changes of basis, or, equivalently, basis invariant.}%
\end{figure}

\subsection{Preliminaries}

Assume to have two alternative Bloch vector decompositions of a quantum state
$\left\vert \psi\right\rangle $ that evolves according to the Schr\"{o}dinger
equation $i\hslash\partial_{t}\left\vert \psi\left(  t\right)  \right\rangle
=\mathrm{H}\left(  t\right)  \left\vert \psi\left(  t\right)  \right\rangle $,%
\begin{equation}
\left[  \left\vert \psi\left(  \theta\text{, }\varphi\right)  \right\rangle
\right]  _{\mathcal{B}}=\left\vert \psi\right\rangle =\left[  \left\vert
\psi\left(  \alpha\text{, }\beta\right)  \right\rangle \right]  _{\mathcal{B}%
^{\prime}}\text{.} \label{way-1}%
\end{equation}
In Eq. (\ref{way-1}), $\left[  \left\vert \psi\left(  \theta\text{, }%
\varphi\right)  \right\rangle \right]  _{\mathcal{B}}$ and $\left[  \left\vert
\psi\left(  \alpha\text{, }\beta\right)  \right\rangle \right]  _{\mathcal{B}%
^{\prime}}$ are given by%
\begin{equation}
\left[  \left\vert \psi\left(  \theta\text{, }\varphi\right)  \right\rangle
\right]  _{\mathcal{B}}\overset{\text{def}}{=}\cos(\frac{\theta}{2})\left\vert
0\right\rangle +e^{i\varphi}\sin(\frac{\theta}{2})\left\vert 1\right\rangle
\text{ and }\left[  \left\vert \psi\left(  \alpha\text{, }\beta\right)
\right\rangle \right]  _{\mathcal{B}^{\prime}}\overset{\text{def}}{=}%
\cos(\frac{\alpha}{2})\left\vert e_{0}\right\rangle +e^{i\beta}\sin
(\frac{\alpha}{2})\left\vert e_{1}\right\rangle \text{,} \label{way0}%
\end{equation}
respectively. Here $\mathcal{B}\overset{\text{def}}{=}\left\{  \left\vert
0\right\rangle \text{, }\left\vert 1\right\rangle \right\}  $ and
$\mathcal{B}^{\prime}\overset{\text{def}}{=}\left\{  \left\vert e_{0}%
\right\rangle \text{, }\left\vert e_{1}\right\rangle \right\}  $ are two
arbitrary orthonormal basis of a single-qubit Hilbert space $\mathcal{H}%
_{2}^{1}$. The basis $\mathcal{B}$ offers a parametrization of $\left\vert
\psi\right\rangle $ in terms of the spherical angles $\left(  \theta\text{,
}\varphi\right)  $, while $\mathcal{B}^{\prime}$ specifies a parametrization
of $\left\vert \psi\right\rangle $ in terms of the spherical angles $\left(
\alpha\text{, }\beta\right)  $. Clearly, when $\left\vert \psi\right\rangle $
evolves unitarily in time under the time propagator $U\left(  t\text{, }%
t_{A}\right)  $, say $\left\vert \psi\left(  t_{A}\right)  \right\rangle
\rightarrow\left\vert \psi\left(  t\right)  \right\rangle =U\left(  t\text{,
}t_{A}\right)  \left\vert \psi\left(  t_{A}\right)  \right\rangle $, the two
pairs of spherical angles $\left(  \theta\text{, }\varphi\right)  $ and
$\left(  \alpha\text{, }\beta\right)  $ possess dynamical content. Let us
denote the Bloch vector corresponding to $\left\vert \psi\right\rangle $ in
the $\mathcal{B}$-basis decomposition as
\begin{equation}
\mathbf{a}=\sin(\theta)\cos\left(  \varphi\right)  \hat{x}+\sin(\theta
)\sin(\varphi)\hat{y}+\cos\left(  \theta\right)  \hat{z}\text{.} \label{way1}%
\end{equation}
Instead, let us recast the Bloch vector $\mathbf{a}$ corresponding to
$\left\vert \psi\right\rangle $ in the $\mathcal{B}^{\prime}$-basis
decomposition as%
\begin{equation}
\mathbf{a}=\sin(\alpha)\cos\left(  \beta\right)  \hat{x}^{\prime}+\sin
(\alpha)\sin(\beta)\hat{y}^{\prime}+\cos\left(  \alpha\right)  \hat{z}%
^{\prime}\text{.} \label{way2}%
\end{equation}
From Eqs. (\ref{way1}) and (\ref{way2}), we point out that we are simply
dealing with the same vector $\mathbf{a}$ in two alternative parametrizations.
More explicitly, we have%
\begin{equation}
\left[  \mathbf{a}\right]  _{\mathcal{B}}=\left(
\begin{array}
[c]{c}%
\sin(\theta)\cos\left(  \varphi\right) \\
\sin(\theta)\sin(\varphi)\\
\cos\left(  \theta\right)
\end{array}
\right)  \text{, and }\left[  \mathbf{a}\right]  _{\mathcal{B}^{\prime}%
}=\left(
\begin{array}
[c]{c}%
\sin(\alpha)\cos\left(  \beta\right) \\
\sin(\alpha)\sin(\beta)\\
\cos\left(  \alpha\right)
\end{array}
\right)  \text{.} \label{way3}%
\end{equation}
In view of our future discussion on the basis invariance of the complexity
measure, it is worth addressing the following point. Assuming that the bases
$\mathcal{B}$ and $\mathcal{B}^{\prime}$ are related via a unitary
transformation $U_{0}\in\mathrm{U}\left(  2\text{; }%
%TCIMACRO{\U{2102} }%
%BeginExpansion
\mathbb{C}
%EndExpansion
\right)  $ so that $\mathcal{B}^{\prime}=U_{0}\mathcal{B}$, how are $\left[
\mathbf{a}\right]  _{\mathcal{B}}$ and $\left[  \mathbf{a}\right]
_{\mathcal{B}^{\prime}}$ related in Eq. (\ref{way3})? For a single qubit,
every change of orthonormal basis by a unitary $U_{0}\in\mathrm{U}\left(
2\text{; }%
%TCIMACRO{\U{2102} }%
%BeginExpansion
\mathbb{C}
%EndExpansion
\right)  $ induces a rotation $\mathcal{R}_{\mathbf{n}}\left(  \xi\right)  $
on the Bloch sphere. The relation is the well-known double cover homomorphism
\textrm{SU}$\left(  2\text{; }%
%TCIMACRO{\U{2102} }%
%BeginExpansion
\mathbb{C}
%EndExpansion
\right)  $ $\rightarrow\mathrm{SO}\left(  3\text{; }%
%TCIMACRO{\U{211d} }%
%BeginExpansion
\mathbb{R}
%EndExpansion
\right)  $ \cite{frankel}. How do we find the rotation $\mathcal{R}%
_{\mathbf{n}}\left(  \xi\right)  $ about the rotation axis $\mathbf{n}$ by an
angle $\xi$ that relates the Bloch-frame axes $\left\{  \hat{x}\text{, }%
\hat{y}\text{, }\hat{z}\right\}  $ and $\left\{  \hat{x}^{\prime}\text{, }%
\hat{y}^{\prime}\text{, }\hat{z}^{\prime}\right\}  $, given $U_{0}%
\in\mathrm{U}\left(  2\text{; }%
%TCIMACRO{\U{2102} }%
%BeginExpansion
\mathbb{C}
%EndExpansion
\right)  $ or $\tilde{U}_{0}\overset{\text{def}}{=}\left[  \det(U_{0})\right]
^{-1/2}U_{0}\in$\textrm{SU}$\left(  2\text{; }%
%TCIMACRO{\U{2102} }%
%BeginExpansion
\mathbb{C}
%EndExpansion
\right)  $? In what follows, we explain clearly the manner in which one can
construct $\mathcal{R}_{\mathbf{n}}\left(  \xi\right)  $ such that%
\begin{equation}
\left[  \mathbf{a}\left(  \alpha\text{, }\beta\right)  \right]  _{\mathcal{B}%
^{\prime}}=\mathcal{R}_{\mathbf{n}}\left(  \xi\right)  \left[  \mathbf{a}%
\left(  \theta\text{, }\varphi\right)  \right]  _{\mathcal{B}}\text{.}
\label{way3B}%
\end{equation}
Before proceeding, we emphasize that, unlike the pairs of spherical angles
$\left(  \theta\text{, }\varphi\right)  $ and $\left(  \alpha\text{, }%
\beta\right)  $, the parameters $\mathbf{n}$ and $\xi$ in $\mathcal{R}%
_{\mathbf{n}}\left(  \xi\right)  $ contain no dynamical information. While
$\left(  \theta\text{, }\varphi\right)  $ and $\left(  \alpha\text{, }%
\beta\right)  $ encode the same dynamical content, Eq. (\ref{way3B}) makes
clear that $\mathcal{R}_{\mathbf{n}}\left(  \xi\right)  $, together with its
inverse, merely provides the transformation between these two alternative
representations of the Bloch vector $\mathbf{a}$ associated with the state
vector $\left\vert \psi\right\rangle $. To find $\mathcal{R}_{\mathbf{n}%
}\left(  \xi\right)  $, $\mathbf{n}$, and $\xi$, given $U_{0}$ with
$\left\vert e_{k}\right\rangle =U_{0}\left\vert k\right\rangle $ for
$k\in\left\{  0\text{, }1\right\}  $, we proceed as follows. First, note that
\cite{sakurai}%
\begin{equation}
\left[  \mathcal{R}_{\mathbf{n}}\left(  \xi\right)  \right]  _{ij}=\frac{1}%
{2}\mathrm{tr}\left(  \sigma_{i}U_{0}\sigma_{j}U_{0}^{\dagger}\right)
\text{,} \label{way4}%
\end{equation}
with $1\leq i$, $j\leq3$. Modulo an irrelevant global phase of the two-by-two
unitary matrix $U_{0}$, the three-by-three rotation matrix $\left[
\mathcal{R}_{\mathbf{n}}\left(  \xi\right)  \right]  _{ij}$ in Eq.
(\ref{way4}) is the unique element of $\mathrm{SO}\left(  3\text{; }%
%TCIMACRO{\U{211d} }%
%BeginExpansion
\mathbb{R}
%EndExpansion
\right)  $ that corresponds to $U_{0}$. Second, recall that the Rodrigues
rotation formula \cite{cheng89} for a general Bloch sphere rotation
$\mathcal{R}_{\mathbf{n}}\left(  \xi\right)  $ is
\begin{equation}
\mathcal{R}_{\mathbf{n}}\left(  \xi\right)  =\cos\left(  \xi\right)
\mathbf{1+}\left[  1-\cos\left(  \xi\right)  \right]  \mathbf{n\cdot
n}^{\mathrm{T}}+\sin\left(  \xi\right)  \left[  \mathbf{n}\right]
_{x}\text{.} \label{way5}%
\end{equation}
In Eq. (\ref{way5}), the symbol \textquotedblleft$\mathrm{T}$%
\textquotedblright\ denotes transposition, whereas $\left[  \mathbf{n}\right]
_{x}$ is the anti-symmetric matrix defined as%
\begin{equation}
\left[  \mathbf{n}\right]  _{x}\overset{\text{def}}{=}\left(
\begin{array}
[c]{ccc}%
0 & -n_{z} & n_{y}\\
n_{z} & 0 & -n_{x}\\
-n_{y} & n_{x} & 0
\end{array}
\right)  \text{.} \label{way6}%
\end{equation}
Setting $\left[  \mathcal{R}_{\mathbf{n}}\left(  \xi\right)  \right]  _{ij}$
in Eq. (\ref{way4}) (\textrm{LHS}, left-hand-side) equal to $\left[
\mathcal{R}_{\mathbf{n}}\left(  \xi\right)  \right]  _{ij}$ in Eq.
(\ref{way5}) (\textrm{RHS}, right-hand-side), we can find $\mathbf{n}$ and
$\xi$ in an explicit manner. In particular, LHS and RHS are given by%
\begin{equation}
\text{\textrm{LHS}}\overset{\text{def}}{=}\left(
\begin{array}
[c]{ccc}%
R_{11} & R_{12} & R_{13}\\
R_{21} & R_{22} & R_{23}\\
R_{31} & R_{32} & R_{33}%
\end{array}
\right)  \text{,} \label{way7}%
\end{equation}
and%
\begin{equation}
\text{\textrm{RHS}}\overset{\text{def}}{=}\left(
\begin{array}
[c]{ccc}%
n_{x}^{2}+\left(  n_{y}^{2}+n_{z}^{2}\right)  \cos(\xi) & n_{x}n_{y}\left[
1-\cos(\xi)\right]  -n_{z}\sin(\xi) & n_{x}n_{z}\left[  1-\cos(\xi)\right]
+n_{y}\sin\left(  \xi\right) \\
n_{x}n_{y}\left[  1-\cos(\xi)\right]  +n_{z}\sin(\xi) & n_{y}^{2}+\left(
n_{x}^{2}+n_{z}^{2}\right)  \cos(\xi) & n_{y}n_{z}\left[  1-\cos(\xi)\right]
-n_{x}\sin(\xi)\\
n_{x}n_{z}\left[  1-\cos(\xi)\right]  -n_{y}\sin(\xi) & n_{y}n_{z}\left[
1-\cos(\xi)\right]  +n_{x}\sin\left(  \xi\right)  & n_{z}^{2}+\left(
n_{x}^{2}+n_{y}^{2}\right)  \cos(\xi)
\end{array}
\right)  \text{,} \label{way8}%
\end{equation}
respectively. Then, from Eq. (\ref{way8}), one notices that \textrm{tr}%
$\left[  \mathcal{R}_{\mathbf{n}}\left(  \xi\right)  \right]  =1+2\cos(\xi)$.
Therefore, using Eq. (\ref{way7}), we arrive at%
\begin{equation}
\xi=\arccos\left[  \frac{\left[  R_{11}+R_{22}+R_{33}\right]  -1}{2}\right]
\text{,} \label{way9}%
\end{equation}
where $R_{11}+R_{22}+R_{33}=\mathrm{tr}\left[  \mathcal{R}_{\mathbf{n}}\left(
\xi\right)  \right]  $. To find $\mathbf{n}$, we observe that this vector can
be regarded as the normalized eigenvector of $\mathcal{R}_{\mathbf{n}}\left(
\xi\right)  $ with eigenvalue $+1$. Then, employing Eqs. (\ref{way7}) and
(\ref{way8}), we arrive at $\mathbf{n}=\left(  n_{x}\text{, }n_{y}\text{,
}n_{z}\right)  $ given by%
\begin{equation}
\mathbf{n}=\frac{1}{2\sin\left(  \xi\right)  }\left(
\begin{array}
[c]{c}%
R_{32}-R_{23}\\
R_{13}-R_{31}\\
R_{21}-R_{12}%
\end{array}
\right)  \text{.} \label{way10}%
\end{equation}
Eqs. (\ref{way9}) and (\ref{way10}) completely determine the angle of rotation
$\xi$ and the rotation axis $\mathbf{n}$ of the rotation $\mathcal{R}%
_{\mathbf{n}}\left(  \xi\right)  $. We refer to Fig. $2$ for an illustrative
depiction of the main quantities characterizing the dynamics of a qubit in an
evolving state $\left\vert \psi\left(  t\right)  \right\rangle =U\left(
t\right)  \left\vert \psi\left(  0\right)  \right\rangle $, described with
respect to two different orthonormal bases, $\mathcal{B}$ and $\mathcal{B}%
^{\prime}$.

\subsection{Verification}

We proceed with the proof concerning the basis invariance of our proposed
complexity measure. Consider an evolving state vector $\left\vert \psi\left(
t\right)  \right\rangle =U\left(  t\text{, }t_{A}\right)  $ $\left\vert
\psi\left(  t_{A}\right)  \right\rangle $ with $t_{A}\leq t\leq t_{B}$. With
respect to the two previously mentioned parametrizations $\left[  \left\vert
\psi\left(  \theta\text{, }\varphi\right)  \right\rangle \right]
_{\mathcal{B}}$ and $\left[  \left\vert \psi\left(  \alpha\text{, }%
\beta\right)  \right\rangle \right]  _{\mathcal{B}^{\prime}}$ of $\left\vert
\psi\right\rangle $ in Eq. (\ref{way-1}), the instantaneous volumes
$V_{\mathcal{B}}\left(  t\right)  $ and $V_{\mathcal{B}^{\prime}}\left(
t\right)  $ are defined as%
\begin{equation}
V_{\mathcal{B}}\left(  t\right)  \overset{\text{def}}{=}\mathrm{vol}\left[
\mathcal{D}_{\mathcal{B}}\left(  t\right)  \right]  =\frac{1}{4}%
%TCIMACRO{\diint \limits_{\mathcal{D}_{\mathcal{B}}\left(  t\right)  }}%
%BeginExpansion
{\displaystyle\iint\limits_{\mathcal{D}_{\mathcal{B}}\left(  t\right)  }}
%EndExpansion
\sin(\theta)d\theta d\varphi\text{, and }V_{\mathcal{B}^{\prime}}\left(
t\right)  \overset{\text{def}}{=}\mathrm{vol}\left[  \mathcal{D}%
_{\mathcal{B}^{\prime}}\left(  t\right)  \right]  =\frac{1}{4}%
%TCIMACRO{\diint \limits_{\mathcal{D}_{\mathcal{B}^{\prime}}\left(  t\right)
%}}%
%BeginExpansion
{\displaystyle\iint\limits_{\mathcal{D}_{\mathcal{B}^{\prime}}\left(
t\right)  }}
%EndExpansion
\sin(\alpha)d\alpha d\beta\text{,} \label{way11}%
\end{equation}
respectively. The domain of integrations $\mathcal{D}_{\mathcal{B}}\left(
t\right)  $ and $\mathcal{D}_{\mathcal{B}^{\prime}}\left(  t\right)  $ in Eq.
(\ref{way11}) are%
\begin{equation}
\mathcal{D}_{\mathcal{B}}\left(  t\right)  \overset{\text{def}}{=}\left\{
\left(  \theta\text{, }\varphi\right)  :\theta\left(  t_{A}\right)  \leq
\theta\leq\theta\left(  t\right)  \text{ and }\varphi\left(  t_{A}\right)
\leq\varphi\leq\varphi\left(  t\right)  \right\}  \text{,}%
\end{equation}
and%
\begin{equation}
\mathcal{D}_{\mathcal{B}^{\prime}}\left(  t\right)  \overset{\text{def}}%
{=}\left\{  \left(  \alpha\text{, }\beta\right)  :\alpha=\alpha\left(
\theta\text{, }\varphi\right)  \text{ and }\beta=\beta\left(  \theta\text{,
}\varphi\right)  \text{, with }\left(  \theta\text{, }\varphi\right)
\in\mathcal{D}_{\mathcal{B}}\left(  t\right)  \right\}  \text{,} \label{way13}%
\end{equation}
respectively. Clearly, $\alpha=\alpha\left(  \theta\text{, }\varphi\right)  $
and $\beta=\beta\left(  \theta\text{, }\varphi\right)  $ in Eq. (\ref{way13})
denote invertible maps. We observe that if $V_{\mathcal{B}}\left(  t\right)  $
and $V_{\mathcal{B}^{\prime}}\left(  t\right)  $ in Eq. (\ref{way11}) are
identical, then $\overline{\mathrm{V}}_{\mathcal{B}}=\overline{\mathrm{V}%
}_{\mathcal{B}^{\prime}}$ automatically. Let us show that we have
$V_{\mathcal{B}^{\prime}}\left(  t\right)  =V_{\mathcal{B}}\left(  t\right)
$. Making use of standard techniques of real analysis \cite{stewart}, we have%
\begin{align}
V_{\mathcal{B}^{\prime}}\left(  t\right)   &  =\frac{1}{4}%
%TCIMACRO{\diint \limits_{\mathcal{D}_{\mathcal{B}^{\prime}}\left(  t\right)
%}}%
%BeginExpansion
{\displaystyle\iint\limits_{\mathcal{D}_{\mathcal{B}^{\prime}}\left(
t\right)  }}
%EndExpansion
\sin(\alpha)d\alpha d\beta\nonumber\\
&  =\frac{1}{4}%
%TCIMACRO{\diint \limits_{\mathcal{D}_{\mathcal{B}}\left(  t\right)  }}%
%BeginExpansion
{\displaystyle\iint\limits_{\mathcal{D}_{\mathcal{B}}\left(  t\right)  }}
%EndExpansion
\sin\left[  \alpha\left(  \theta\text{, }\varphi\right)  \right]  \left\vert
\det\left(  \frac{\partial\left(  \alpha\text{, }\beta\right)  }%
{\partial\left(  \theta\text{, }\varphi\right)  }\right)  \right\vert d\theta
d\varphi\nonumber\\
&  =\frac{1}{4}%
%TCIMACRO{\diint \limits_{\mathcal{D}_{\mathcal{B}}\left(  t\right)  }}%
%BeginExpansion
{\displaystyle\iint\limits_{\mathcal{D}_{\mathcal{B}}\left(  t\right)  }}
%EndExpansion
\sin(\theta)d\theta d\varphi\nonumber\\
&  =V_{\mathcal{B}}\left(  t\right)  \text{,} \label{way13B}%
\end{align}
where we have used the invariance of the Fubini-Study infinitesimal volume
element $d\mu_{\mathrm{FS}}$, $(1/4)\sin(\theta)d\theta d\varphi
=d\mu_{\mathrm{FS}}=\left(  1/4\right)  \sin(\alpha)d\alpha d\beta$.
Therefore, given that $V_{\mathcal{B}^{\prime}}\left(  t\right)
=V_{\mathcal{B}}\left(  t\right)  $, we naturally have
\begin{equation}
\overline{\mathrm{V}}_{\mathcal{B}}\overset{\text{def}}{=}\frac{1}{t_{B}%
-t_{A}}\int_{t_{A}}^{t_{B}}V_{\mathcal{B}}\left(  t\right)  =\frac{1}%
{t_{B}-t_{A}}\int_{t_{A}}^{t_{B}}V_{\mathcal{B}^{\prime}}\left(  t\right)
\overset{\text{def}}{=}\overline{\mathrm{V}}_{\mathcal{B}^{\prime}}\text{.}
\label{way14}%
\end{equation}
At this point, to show the basis invariance of the complexity measure, we only
need to verify that $\mathrm{V}_{\mathcal{B}}^{\max}=\mathrm{V}_{\mathcal{B}%
^{\prime}}^{\max}$. We observe that $\mathrm{V}_{\mathcal{B}}^{\max}$ and
$\mathrm{V}_{\mathcal{B}^{\prime}}^{\max}$ are formally given by%
\begin{equation}
\mathrm{V}_{\mathcal{B}}^{\max}\overset{\text{def}}{=}\frac{1}{4}%
%TCIMACRO{\diint \limits_{\mathcal{D}_{\mathcal{B}}^{\max}}}%
%BeginExpansion
{\displaystyle\iint\limits_{\mathcal{D}_{\mathcal{B}}^{\max}}}
%EndExpansion
\sin(\theta)d\theta d\varphi\text{, and }\mathrm{V}_{\mathcal{B}^{\prime}%
}^{\max}\overset{\text{def}}{=}\frac{1}{4}%
%TCIMACRO{\diint \limits_{\mathcal{D}_{\mathcal{B}^{\prime}}^{\max}}}%
%BeginExpansion
{\displaystyle\iint\limits_{\mathcal{D}_{\mathcal{B}^{\prime}}^{\max}}}
%EndExpansion
\sin(\alpha)d\alpha d\beta\text{,} \label{way15}%
\end{equation}
respectively. The domain of integrations $\mathcal{D}_{\mathcal{B}}^{\max}$
and $\mathcal{D}_{\mathcal{B}^{\prime}}^{\max}$ in Eq. (\ref{way15}) are given
by
\begin{equation}
\mathcal{D}_{\mathcal{B}}^{\max}\overset{\text{def}}{=}\left\{  \left(
\theta\text{, }\varphi\right)  :\theta_{\min}\leq\theta\leq\theta_{\max}\text{
and }\varphi_{\min}\leq\varphi\leq\varphi_{\max}\right\}  \text{,}%
\end{equation}
and
\begin{equation}
\mathcal{D}_{\mathcal{B}^{\prime}}^{\max}\overset{\text{def}}{=}\left\{
\left(  \alpha\text{, }\beta\right)  :\alpha=\alpha\left(  \theta\text{,
}\varphi\right)  \text{ and }\beta=\beta\left(  \theta\text{, }\varphi\right)
\text{, with }\left(  \theta\text{, }\varphi\right)  \in\mathcal{D}%
_{\mathcal{B}}^{\max}\text{ }\right\}  \text{,}%
\end{equation}
respectively. Then, following the derivation of Eq. (\ref{way13B}), we have%
\begin{align}
\mathrm{V}_{\mathcal{B}^{\prime}}^{\max}  &  =\frac{1}{4}%
%TCIMACRO{\diint \limits_{\mathcal{D}_{\mathcal{B}^{\prime}}^{\max}}}%
%BeginExpansion
{\displaystyle\iint\limits_{\mathcal{D}_{\mathcal{B}^{\prime}}^{\max}}}
%EndExpansion
\sin(\alpha)d\alpha d\beta\nonumber\\
&  =\frac{1}{4}%
%TCIMACRO{\diint \limits_{\mathcal{D}_{\mathcal{B}}^{\max}}}%
%BeginExpansion
{\displaystyle\iint\limits_{\mathcal{D}_{\mathcal{B}}^{\max}}}
%EndExpansion
\sin\left[  \alpha\left(  \theta\text{, }\varphi\right)  \right]  \left\vert
\det\left(  \frac{\partial\left(  \alpha\text{, }\beta\right)  }%
{\partial\left(  \theta\text{, }\varphi\right)  }\right)  \right\vert d\theta
d\varphi\nonumber\\
&  =\frac{1}{4}%
%TCIMACRO{\diint \limits_{\mathcal{D}_{\mathcal{B}}^{\max}}}%
%BeginExpansion
{\displaystyle\iint\limits_{\mathcal{D}_{\mathcal{B}}^{\max}}}
%EndExpansion
\sin(\theta)d\theta d\varphi\nonumber\\
&  =\mathrm{V}_{\mathcal{B}}^{\max}\text{,} \label{way16}%
\end{align}
that is, $\mathrm{V}_{\mathcal{B}^{\prime}}^{\max}=\mathrm{V}_{\mathcal{B}%
}^{\max}$. Finally, using Eqs. (\ref{way14}) and (\ref{way16}), we arrive at%
\begin{equation}
\mathrm{C}_{\mathcal{B}}\left[  \left\vert \psi\left(  \theta\text{, }%
\varphi\right)  \right\rangle \right]  \overset{\text{def}}{=}\frac
{\mathrm{V}_{\mathcal{B}}^{\max}-\overline{\mathrm{V}}_{\mathcal{B}}%
}{\mathrm{V}_{\mathcal{B}}^{\max}}=\frac{\mathrm{V}_{\mathcal{B}^{\prime}%
}^{\max}-\overline{\mathrm{V}}_{\mathcal{B}^{\prime}}}{\mathrm{V}%
_{\mathcal{B}^{\prime}}^{\max}}\overset{\text{def}}{=}\mathrm{C}%
_{\mathcal{B}^{\prime}}\left[  \left\vert \psi\left(  \alpha\text{, }%
\beta\right)  \right\rangle \right]  \text{.} \label{way17}%
\end{equation}
The derivation of Eq. (\ref{way17}) yields $\mathrm{C}_{\mathcal{B}}\left[
\left\vert \psi\left(  \theta\text{, }\varphi\right)  \right\rangle \right]
=\mathrm{C}_{\mathcal{B}^{\prime}}\left[  \left\vert \psi\left(  \alpha\text{,
}\beta\right)  \right\rangle \right]  $ for arbitrary choice of orthonormal
bases $\mathcal{B}$ and $\mathcal{B}^{\prime}$. Therefore, our IG complexity
measure is invariant under a change of basis.

\subsection{Examples}

In this subsection, having demonstrated that our complexity measure is
basis-independent, we illustrate this basis independence through simple
examples of qubit dynamics. Specifically, we focus on a quantum evolution from
the initial state $\left\vert A\right\rangle \overset{\text{def}}{=}\left[
\left\vert 0\right\rangle +i\left\vert 1\right\rangle \right]  /\sqrt{2}$ to
the final state $\left\vert B\right\rangle \overset{\text{def}}{=}\left\vert
0\right\rangle $ under the stationary Hamiltonian \textrm{H}$\overset
{\text{def}}{\mathbb{=}}E\mathbb{\sigma}_{x}$.

\subsubsection{Individual analyses}

\paragraph{$X$\textbf{-basis analysis}}

In this first case, we describe the quantum evolution in the $X$-basis, also
known as the Hadamard basis. This is the orthonormal basis $\mathcal{B}%
_{\mathbb{\sigma}_{x}}\overset{\text{def}}{=}\left\{  \left\vert
+\right\rangle \text{, }\left\vert -\right\rangle \right\}  $ formed by the
eigenstates of the Pauli operator $\mathbb{\sigma}_{x}$. Using the definitions
of the Hadamard states, $\left\vert +\right\rangle \overset{\text{def}}%
{=}\left[  \left\vert 0\right\rangle +\left\vert 1\right\rangle \right]
/\sqrt{2}$ and $\left\vert -\right\rangle \overset{\text{def}}{=}\left[
\left\vert 0\right\rangle -\left\vert 1\right\rangle \right]  /\sqrt{2}$, the
computational-basis states can be expressed as $\left\vert 0\right\rangle
=\left[  \left\vert +\right\rangle +\left\vert -\right\rangle \right]
/\sqrt{2}$ and $\left\vert 1\right\rangle =\left[  \left\vert +\right\rangle
-\left\vert -\right\rangle \right]  /\sqrt{2}$. Consequently, the initial and
final states $\left\vert A\right\rangle $ and $\left\vert B\right\rangle $,
respectively, take the following forms in the basis $\mathcal{B}%
_{\mathbb{\sigma}_{x}}$:%
\begin{equation}
\left\vert A\right\rangle \overset{\text{def}}{=}\frac{\left\vert
0\right\rangle +i\left\vert 1\right\rangle }{\sqrt{2}}=e^{i\frac{\pi}{4}}%
\frac{\left\vert +\right\rangle -i\left\vert -\right\rangle }{\sqrt{2}}%
\simeq\frac{\left\vert +\right\rangle -i\left\vert -\right\rangle }{\sqrt{2}%
}\text{, and }\left\vert B\right\rangle \overset{\text{def}}{=}\left\vert
0\right\rangle =\frac{\left\vert +\right\rangle +\left\vert -\right\rangle
}{\sqrt{2}}\text{.} \label{landA}%
\end{equation}
Here, the symbol \textquotedblleft$\simeq$\textquotedblright\ emphasizes that
the two expressions for $\left\vert A\right\rangle $ differ only by the global
phase factor $e^{i\frac{\pi}{4}}$, which has no physical significance. Having
expressed the initial and final states in the $X$-basis, the corresponding
time-evolving unit state vector, expressed in the same basis, is given by%
\begin{equation}
\left[  \left\vert \psi\left(  t\right)  \right\rangle \right]  _{\mathcal{B}%
_{\mathbb{\sigma}_{x}}}=e^{-\frac{i}{\hslash}E\sigma_{x}t}\left\vert
A\right\rangle =e^{-\frac{i}{\hslash}Et}\left[  \frac{\left\vert
+\right\rangle +e^{i\left(  \frac{2E}{\hslash}t-\frac{\pi}{2}\right)
}\left\vert -\right\rangle }{\sqrt{2}}\right]  \simeq\frac{\left\vert
+\right\rangle +e^{i\left(  \frac{2E}{\hslash}t-\frac{\pi}{2}\right)
}\left\vert -\right\rangle }{\sqrt{2}}\text{.} \label{land0}%
\end{equation}
The Bloch-sphere representation of the state $\left[  \left\vert \psi\left(
t\right)  \right\rangle \right]  _{\mathcal{B}_{\mathbb{\sigma}_{x}}}$ in Eq.
(\ref{land0}) is given by%
\begin{equation}
\left[  \left\vert \psi\left(  t\right)  \right\rangle \right]  _{\mathcal{B}%
_{\mathbb{\sigma}_{x}}}=\left[  \left\vert \psi\left(  \theta_{t}\text{,
}\varphi_{t}\right)  \right\rangle \right]  _{\mathcal{B}_{\mathbb{\sigma}%
_{x}}}=\cos\left[  \frac{\theta\left(  t\right)  }{2}\right]  \left\vert
+\right\rangle +e^{i\varphi\left(  t\right)  }\sin\left[  \frac{\theta\left(
t\right)  }{2}\right]  \left\vert -\right\rangle \text{,} \label{land1}%
\end{equation}
where the corresponding spherical angles $\theta_{t}\overset{\text{def}}%
{=}\theta\left(  t\right)  $ and $\varphi_{t}\overset{\text{def}}{=}%
\varphi\left(  t\right)  $ are
\begin{equation}
\theta\left(  t\right)  =\frac{\pi}{2}\text{, and }\varphi\left(  t\right)
=\frac{2E}{\hslash}t-\frac{\pi}{2}\text{,} \label{land1B}%
\end{equation}
respectively. Finally, using Eq. \ref{land1B}), the Bloch vector $\left[
\mathbf{a}\right]  _{\mathcal{B}_{\mathbb{\sigma}_{x}}}$ in the $X$-basis
$\mathcal{B}_{\mathbb{\sigma}_{x}}$ associated with the time-evolving state
$\left[  \left\vert \psi\left(  t\right)  \right\rangle \right]
_{\mathcal{B}_{\mathbb{\sigma}_{x}}}$ in Eq. (\ref{land1}) takes the form%
\begin{equation}
\left[  \mathbf{a}\right]  _{\mathcal{B}_{\mathbb{\sigma}_{x}}}=\left(
\sin\left(  \frac{2E}{\hslash}t\right)  \text{, }-\cos\left(  \frac
{2E}{\hslash}t\right)  \text{, }0\right)  \text{.} \label{wrong1}%
\end{equation}
We note that the Bloch vector $\left[  \mathbf{a}\right]  _{\mathcal{B}%
_{\mathbb{\sigma}_{x}}}$ in Eq. (\ref{wrong1}) traces a segment of a great
circle on the Bloch sphere.

Using Eq. (\ref{land1B}) and restricting the evolution to the interval $0\leq
t\leq\frac{\pi\hslash}{4E}$, a straightforward calculation gives the
instantaneous volume $V\left(  t\right)  $, the average accessed volume
$\overline{\mathrm{V}}_{\mathcal{B}_{\mathrm{\sigma}_{x}}}$, and the
corresponding maximally accessible volume $\mathrm{V}_{\mathcal{B}%
_{\mathrm{\sigma}_{x}}}^{\max}$ as
\begin{equation}
V\left(  t\right)  =\left\vert \frac{1}{2}\int_{-\frac{\pi}{2}}^{\frac
{2E}{\hslash}t-\frac{\pi}{2}}d\varphi\right\vert =\frac{Et}{\hslash}\text{,
}\overline{\mathrm{V}}_{\mathcal{B}_{\mathrm{\sigma}_{x}}}=\frac{\pi}%
{8}\text{, and }\mathrm{V}_{\mathcal{B}_{\mathrm{\sigma}_{x}}}^{\max}%
=\frac{\pi}{4}\text{,}%
\end{equation}
respectively. Consequently, evaluated in the $X$-basis, the complexity of the
quantum evolution is%
\begin{equation}
\mathrm{C}_{\mathcal{B}_{\mathrm{\sigma}_{x}}}\left[  \left\vert \psi\left(
\theta\text{, }\varphi\right)  \right\rangle \right]  \overset{\text{def}}%
{=}\frac{\mathrm{V}_{\mathcal{B}_{\mathrm{\sigma}_{x}}}^{\max}-\overline
{\mathrm{V}}_{\mathcal{B}_{\mathrm{\sigma}_{x}}}}{\mathrm{V}_{\mathcal{B}%
_{\mathrm{\sigma}_{x}}}^{\max}}=1/2\text{.} \label{com1}%
\end{equation}
Having derived Eq. (\ref{com1}), we now turn to the corresponding description
in a different basis to explicitly verify the basis independence of the
complexity measure.

\medskip

\paragraph{$Y$\textbf{-basis analysis}}

In this second case, we describe the quantum evolution in the $Y$-basis,
namely, the orthonormal basis $\mathcal{B}_{\mathbb{\sigma}_{y}}%
\overset{\text{def}}{=}\left\{  \left\vert i\right\rangle \text{, }\left\vert
-i\right\rangle \right\}  $ formed by the eigenstates of the Pauli operator
$\mathbb{\sigma}_{y}$. Using $\left\vert i\right\rangle \overset{\text{def}%
}{=}\left[  \left\vert 0\right\rangle +i\left\vert 1\right\rangle \right]
/\sqrt{2}$ and $\left\vert -i\right\rangle \overset{\text{def}}{=}\left[
\left\vert 0\right\rangle -i\left\vert 1\right\rangle \right]  /\sqrt{2}$, the
time-evolving state expressed in the $Y$-basis is therefore
\begin{equation}
\left[  \left\vert \psi\left(  t\right)  \right\rangle \right]  _{\mathcal{B}%
_{\mathbb{\sigma}_{y}}}=e^{-\frac{i}{\hslash}E\sigma_{x}t}\left\vert
A\right\rangle =\cos\left(  \frac{E}{\hslash}t\right)  \left\vert
i\right\rangle +\sin\left(  \frac{E}{\hslash}t\right)  \left\vert
-i\right\rangle \text{.} \label{enna}%
\end{equation}
The corresponding Bloch-sphere representation can be written as
\begin{equation}
\left[  \left\vert \psi\left(  t\right)  \right\rangle \right]  _{\mathcal{B}%
_{\mathbb{\sigma}_{y}}}=\left[  \left\vert \psi\left(  \theta_{t}\text{,
}\varphi_{t}\right)  \right\rangle \right]  _{\mathcal{B}_{\mathbb{\sigma}%
_{y}}}=\cos\left[  \frac{\theta\left(  t\right)  }{2}\right]  \left\vert
i\right\rangle +e^{i\varphi\left(  t\right)  }\sin\left[  \frac{\theta\left(
t\right)  }{2}\right]  \left\vert -i\right\rangle \text{,} \label{landcarlo}%
\end{equation}
where the corresponding spherical angles $\theta_{t}\overset{\text{def}}%
{=}\theta\left(  t\right)  $ and $\varphi_{t}\overset{\text{def}}{=}%
\varphi\left(  t\right)  $ are given by
\begin{equation}
\theta\left(  t\right)  =\frac{2E}{\hslash}t\text{, and }\varphi\left(
t\right)  =0\text{,} \label{land1B1}%
\end{equation}
respectively. Thus, in the $Y$-basis, the evolution corresponds to a meridian
of the Bloch sphere, with the azimuthal angle remaining fixed throughout the
evolution. Finally, using Eq. \ref{land1B1}), the Bloch vector $\left[
\mathbf{a}\right]  _{\mathcal{B}_{\mathbb{\sigma}_{y}}}$ corresponding to the
state $\left[  \left\vert \psi\left(  t\right)  \right\rangle \right]
_{\mathcal{B}_{\mathbb{\sigma}_{y}}}$ in Eq. (\ref{landcarlo}) becomes%
\begin{equation}
\left[  \mathbf{a}\right]  _{\mathcal{B}_{\mathbb{\sigma}_{y}}}=\left(
\sin\left(  \frac{2E}{\hslash}t\right)  \text{, }0\text{, }\cos\left(
\frac{2E}{\hslash}t\right)  \right)  \text{.} \label{wrong2}%
\end{equation}
\ \ 

Using Eq. (\ref{land1B1}) and restricting the evolution to the interval $0\leq
t\leq\frac{\pi\hslash}{4E}$, a straightforward calculation yields the
instantaneous volume $V\left(  t\right)  $, the average accessed volume
$\overline{\mathrm{V}}_{\mathcal{B}_{\mathrm{\sigma}_{y}}}$, the corresponding
maximally accessible volume $\mathrm{V}_{\mathcal{B}_{\mathrm{\sigma}_{y}}%
}^{\max}$:
\begin{equation}
V\left(  t\right)  =\left\vert \frac{1}{2}\int_{0}^{\frac{2E}{\hslash}%
t}d\theta\right\vert =\frac{Et}{\hslash}\text{, }\overline{\mathrm{V}%
}_{\mathcal{B}_{\mathrm{\sigma}_{y}}}=\frac{\pi}{8}\text{, and }%
\mathrm{V}_{\mathcal{B}_{\mathrm{\sigma}_{y}}}^{\max}=\frac{\pi}{4}\text{.}%
\end{equation}
Consequently, the complexity of the quantum evolution in the $Y$-basis is%
\begin{equation}
\mathrm{C}_{\mathcal{B}_{\mathrm{\sigma}_{y}}}\left[  \left\vert \psi\left(
\theta\text{, }\varphi\right)  \right\rangle \right]  \overset{\text{def}}%
{=}\frac{\mathrm{V}_{\mathcal{B}_{\mathrm{\sigma}_{y}}}^{\max}-\overline
{\mathrm{V}}_{\mathcal{B}_{\mathrm{\sigma}_{y}}}}{\mathrm{V}_{\mathcal{B}%
_{\mathrm{\sigma}_{y}}}^{\max}}=1/2\text{.} \label{com2B}%
\end{equation}
Thus, we obtain the same complexity value as in the $X$-basis. This explicitly
confirms, for this example, that the complexity measure is independent of the
basis used to represent the quantum evolution. We now turn to the analysis of
the quantum evolution in the $Z$-basis.

\medskip

\paragraph{$Z$\textbf{-basis analysis}}

In this third case, we describe the quantum evolution in the $Z$-basis, also
known as the computational basis. This is the orthonormal basis $\mathcal{B}%
_{\mathbb{\sigma}_{z}}\overset{\text{def}}{=}\left\{  \left\vert
0\right\rangle \text{, }\left\vert 1\right\rangle \right\}  $ formed by the
eigenstates of the Pauli operator $\mathbb{\sigma}_{z}$. The time-evolving
state in the $Z$-basis is equal to%
\begin{equation}
\left[  \left\vert \psi\left(  t\right)  \right\rangle \right]  _{\mathcal{B}%
_{\mathbb{\sigma}_{z}}}=e^{-\frac{i}{\hslash}E\sigma_{x}t}\left\vert
A\right\rangle =\frac{\cos(\frac{E}{\hslash}t)+\sin(\frac{E}{\hslash}t)}%
{\sqrt{2}}\left\vert 0\right\rangle +i\frac{\cos(\frac{E}{\hslash}%
t)-\sin(\frac{E}{\hslash}t)}{\sqrt{2}}\left\vert 1\right\rangle \text{.}
\label{cacca33}%
\end{equation}
The corresponding Bloch-sphere representation of the state in Eq.
(\ref{cacca33}) is
\begin{equation}
\left[  \left\vert \psi\left(  t\right)  \right\rangle \right]  _{\mathcal{B}%
_{\mathbb{\sigma}_{z}}}=\left[  \left\vert \psi\left(  \theta_{t}\text{,
}\varphi_{t}\right)  \right\rangle \right]  _{\mathcal{B}_{\mathbb{\sigma}%
_{z}}}=\cos\left[  \frac{\theta\left(  t\right)  }{2}\right]  \left\vert
0\right\rangle +e^{i\varphi\left(  t\right)  }\sin\left[  \frac{\theta\left(
t\right)  }{2}\right]  \left\vert 1\right\rangle \text{,} \label{cake}%
\end{equation}
where the corresponding spherical angles $\theta_{t}\overset{\text{def}}%
{=}\theta\left(  t\right)  $ and $\varphi_{t}\overset{\text{def}}{=}%
\varphi\left(  t\right)  $ are given by
\begin{equation}
\theta\left(  t\right)  =2\arctan\left(  \sqrt{\left(  \frac{\cos(\frac
{E}{\hslash}t)-\sin(\frac{E}{\hslash}t)}{\cos(\frac{E}{\hslash}t)+\sin
(\frac{E}{\hslash}t)}\right)  ^{2}}\right)  \text{, and }\varphi\left(
t\right)  =\frac{\pi}{2}\text{,} \label{luca3B}%
\end{equation}
respectively. Thus, in the $Z$-basis, the evolution is characterized by a
fixed azimuthal angle, while the polar angle varies with time. Interestingly,
Eq. (\ref{luca3B}) can be considerably simplified by employing the
trigonometric identity%
\begin{equation}
\tan\left(  \xi_{1}-\xi_{2}\right)  =\frac{\tan(\xi_{1})-\tan(\xi_{2})}%
{1+\tan(\xi_{1})\tan(\xi_{2})}\text{.} \label{luca4}%
\end{equation}
Indeed, Eq. (\ref{luca3B}) yields%
\begin{equation}
\tan\left(  \frac{\theta}{2}\right)  =\frac{\cos(\frac{E}{\hslash}%
t)-\sin(\frac{E}{\hslash}t)}{\cos(\frac{E}{\hslash}t)+\sin(\frac{E}{\hslash
}t)}=\frac{1-\tan(\frac{E}{\hslash}t)}{1+\tan(\frac{E}{\hslash}t)}=\tan\left(
\frac{\pi}{4}-\frac{E}{\hslash}t\right)  \text{.} \label{joe1}%
\end{equation}
In the final equality in Eq. (\ref{joe1}), we have used Eq. (\ref{luca4}) with
$\xi_{1}\overset{\text{def}}{=}\pi/4$ and $\xi_{2}\overset{\text{def}}%
{=}(E/\hslash)t$. It follows that the polar angle in Eq. (\ref{luca3B}) can be
written in the particularly simple form
\begin{equation}
\theta\left(  t\right)  =\frac{\pi}{2}-\frac{2E}{\hslash}t\text{.}
\label{luca3BB}%
\end{equation}
Finally, combining Eqs.(\ref{luca3B}) and (\ref{luca3BB}), the Bloch vector
$\left[  \mathbf{a}\right]  _{\mathcal{B}_{\mathbb{\sigma}_{z}}}$ associated
with the state $\left[  \left\vert \psi\left(  t\right)  \right\rangle
\right]  _{\mathcal{B}_{\mathbb{\sigma}_{z}}}$ in Eq. (\ref{cake}) reduces to%
\begin{equation}
\left[  \mathbf{a}\right]  _{\mathcal{B}_{\mathbb{\sigma}_{z}}}=\left(
0\text{, }\cos\left(  \frac{2E}{\hslash}t\right)  \text{, }\sin\left(
\frac{2E}{\hslash}t\right)  \right)  \text{.} \label{wrong3}%
\end{equation}
Thus, in the $Z$-basis, the Bloch vector traces a great-circle arc in the
$yz$-plane, with its azimuthal angle fixed at $\varphi=\pi/2$. As a
consistency check, we note that, upon substituting $\theta\left(  t\right)
=\frac{\pi}{2}-\frac{2E}{\hslash}t$ and $\varphi\left(  t\right)  =\frac{\pi
}{2}$ into the Bloch-sphere representation in the $Z$-basis, we obtain
\begin{align}
\left[  \left\vert \psi\left(  t\right)  \right\rangle \right]  _{\mathcal{B}%
_{\mathbb{\sigma}_{z}}}  &  =\cos\left[  \frac{\theta\left(  t\right)  }%
{2}\right]  \left\vert 0\right\rangle +e^{i\varphi\left(  t\right)  }%
\sin\left[  \frac{\theta\left(  t\right)  }{2}\right]  \left\vert
1\right\rangle \nonumber\\
&  =\cos(\frac{E}{\hslash}t)\left\vert i\right\rangle +\sin(\frac{E}{\hslash
}t)\left\vert -i\right\rangle \nonumber\\
&  =\left[  \left\vert \psi\left(  t\right)  \right\rangle \right]
_{\mathcal{B}_{\mathbb{\sigma}_{y}}}\text{,}%
\end{align}
in agreement with the expression in Eq. (\ref{enna}) previously obtained in
the $Y$-basis.

Using Eqs. (\ref{luca3B}), (\ref{luca3BB}), together with the evolution
interval $0\leq t\leq\frac{\pi\hslash}{4E}$, a straightforward calculation
gives the instantaneous volume $V\left(  t\right)  $, the average accessed
volume $\overline{\mathrm{V}}_{\mathcal{B}_{\mathrm{\sigma}_{z}}}$, and the
corresponding maximally accessible volume $\mathrm{V}_{\mathcal{B}%
_{\mathrm{\sigma}_{z}}}^{\max}$:
\begin{equation}
V\left(  t\right)  =\left\vert \frac{1}{2}\int_{\frac{\pi}{2}}^{\frac{\pi}%
{2}-\frac{2E}{\hslash}t}d\theta\right\vert =\frac{Et}{\hslash}\text{,
}\overline{\mathrm{V}}_{\mathcal{B}_{\mathrm{\sigma}_{z}}}=\frac{\pi}%
{8}\text{, and }\mathrm{V}_{\mathcal{B}_{\mathrm{\sigma}_{z}}}^{\max}%
=\frac{\pi}{4}\text{,}%
\end{equation}
respectively. Consequently, the complexity of the quantum evolution in the
$Z$-basis is%
\begin{equation}
\mathrm{C}_{\mathcal{B}_{\mathrm{\sigma}_{z}}}\left[  \left\vert \psi\left(
\theta\text{, }\varphi\right)  \right\rangle \right]  \overset{\text{def}}%
{=}\frac{\mathrm{V}_{\mathcal{B}_{\mathrm{\sigma}_{z}}}^{\max}-\overline
{\mathrm{V}}_{\mathcal{B}_{\mathrm{\sigma}z}}}{\mathrm{V}_{\mathcal{B}%
_{\mathrm{\sigma}_{z}}}^{\max}}=1/2\text{.} \label{com3A}%
\end{equation}
Combining Eqs. (\ref{com1}), (\ref{com2B}), and (\ref{com3A}), we find that
the complexity of the quantum evolution takes the same value in each of the
three orthonormal bases considered, namely, the $X$-, $Y$-, and $Z$-bases.
This result provides an explicit demonstration, for the present qubit
evolution, of the basis independence of our complexity measure.

\subsubsection{Comparative analyses}

In what follows, we investigate the relationship between different
Bloch-sphere representations of the same time-evolving quantum state.

\medskip

\paragraph{$X$\textbf{-basis vs. }$Z$\textbf{-basis}}

Assume that the Bloch-sphere decomposition of the state $\left\vert
\psi\right\rangle $ in the $Z$-basis $\mathcal{B}_{\mathrm{\sigma}_{z}%
}\overset{\text{def}}{\mathcal{=}}\left\{  \left\vert 0\right\rangle \text{,
}\left\vert 1\right\rangle \right\}  $ is given by,%
\begin{equation}
\left[  \left\vert \psi\right\rangle \right]  _{\mathcal{B}_{\mathrm{\sigma
}_{z}}}=\cos\left(  \frac{\theta}{2}\right)  \left\vert 0\right\rangle
+e^{i\varphi}\sin\left(  \frac{\theta}{2}\right)  \left\vert 1\right\rangle
\text{.} \label{mary0}%
\end{equation}
The corresponding Bloch vector is
\begin{equation}
\left[  \mathbf{a}\right]  _{\mathcal{B}_{\mathrm{\sigma}_{z}}}=\mathbf{a}%
=\left(  a_{x}\text{, }a_{y}\text{, }a_{z}\right)  =\left(  \sin\left(
\theta\right)  \cos\left(  \varphi\right)  \text{, }\sin\left(  \theta\right)
\sin\left(  \varphi\right)  \text{, }\cos\left(  \theta\right)  \right)
\text{.} \label{face1}%
\end{equation}
The state in Eq. (\ref{mary0}) can equivalently be expressed in the $X$-basis
$\mathcal{B}_{\mathrm{\sigma}_{x}}\overset{\text{def}}{\mathcal{=}}\left\{
\left\vert +\right\rangle \text{, }\left\vert -\right\rangle \right\}  $ as%
\begin{align}
\left[  \left\vert \psi\right\rangle \right]  _{\mathcal{B}_{\mathrm{\sigma
}_{x}}}  &  =\frac{\cos(\frac{\theta}{2})+e^{i\varphi}\sin(\frac{\theta}{2}%
)}{\sqrt{2}}\left\vert +\right\rangle +\frac{\cos(\frac{\theta}{2}%
)-e^{i\varphi}\sin(\frac{\theta}{2})}{\sqrt{2}}\left\vert -\right\rangle
\nonumber\\
&  =\frac{c+e^{i\varphi}s}{\sqrt{2}}\left\vert +\right\rangle +\frac
{c-e^{i\varphi}s}{\sqrt{2}}\left\vert -\right\rangle \nonumber\\
&  =A\left\vert +\right\rangle +B\left\vert -\right\rangle \text{,}
\label{mary1}%
\end{align}
where, for convenience, the quantities $A$, $B$, $c$, and $s$ in Eq.
(\ref{mary1}) are defined as%
\begin{equation}
A\overset{\text{def}}{=}\frac{c+e^{i\varphi}s}{\sqrt{2}}\text{, }%
B\overset{\text{def}}{=}\frac{c-e^{i\varphi}s}{\sqrt{2}}\text{, }%
c\overset{\text{def}}{=}\cos(\frac{\theta}{2})\text{, and }s\overset
{\text{def}}{=}\sin(\frac{\theta}{2})\text{,} \label{mary1b}%
\end{equation}
respectively. To determine the Bloch vector in the $X$-basis $\mathcal{B}%
_{\mathrm{\sigma}_{x}}$,
\begin{equation}
\left[  \mathbf{a}\right]  _{\mathcal{B}_{\mathrm{\sigma}_{x}}}=\mathbf{a}%
^{\prime}=(a_{x}^{\prime},a_{y}^{\prime},a_{z}^{\prime})=\left(  \sin\left(
\alpha\right)  \cos\left(  \beta\right)  \text{, }\sin\left(  \alpha\right)
\sin\left(  \beta\right)  \text{, }\cos\left(  \beta\right)  \right)  \text{,}
\label{face2}%
\end{equation}
we rewrite the state in Eq. (\ref{mary1}) so that%
\begin{equation}
\left[  \left\vert \psi\right\rangle \right]  _{\mathcal{B}_{\mathrm{\sigma
}_{x}}}=\cos\left(  \frac{\alpha}{2}\right)  \left\vert +\right\rangle
+e^{i\beta}\sin(\frac{\alpha}{2})\left\vert -\right\rangle \text{,}%
\end{equation}
where%
\begin{equation}
a_{x}^{\prime}=\sin\left(  \alpha\right)  \cos\left(  \beta\right)
=2\operatorname{Re}\left(  A^{\ast}B\right)  \text{, }a_{y}^{\prime}%
=\sin\left(  \alpha\right)  \sin\left(  \beta\right)  =2\operatorname{Im}%
(A^{\ast}B)\text{, and }a_{z}^{\prime}=\cos\left(  \alpha\right)  =\left\vert
A\right\vert ^{2}-\left\vert B\right\vert ^{2}\text{.} \label{mary2}%
\end{equation}
Combining Eqs. (\ref{mary1b}) and (\ref{mary2}), the components of
$\mathbf{a}^{\prime}$ are given by%
\begin{equation}
a_{x}^{\prime}=\cos\left(  \theta\right)  \text{, }a_{y}^{\prime}=-\sin\left(
\theta\right)  \sin\left(  \varphi\right)  \text{, and }a_{z}^{\prime}%
=\sin\left(  \theta\right)  \cos\left(  \varphi\right)  \text{.} \label{mary3}%
\end{equation}
From Eqs. (\ref{mary2}) and (\ref{mary3}), we obtain the relation between the
Bloch vectors $\mathbf{a}$ in Eq. (\ref{face1}) and $\mathbf{a}^{\prime}$ in
Eq. (\ref{face2}). These two vectors, which represent the same physical
quantum state in the $Z$- and $X$-basis representations, respectively, are
related by the rotation%
\begin{equation}
\left(
\begin{array}
[c]{c}%
a_{x}^{\prime}\\
a_{y}^{\prime}\\
a_{z}^{\prime}%
\end{array}
\right)  =\left(
\begin{array}
[c]{ccc}%
0 & 0 & 1\\
0 & -1 & 0\\
1 & 0 & 0
\end{array}
\right)  \left(
\begin{array}
[c]{c}%
a_{x}\\
a_{y}\\
a_{z}%
\end{array}
\right)  \text{.} \label{wrong1a}%
\end{equation}
This result follows directly from,%
\begin{equation}
\left(
\begin{array}
[c]{c}%
\sin\left(  \alpha\right)  \cos\left(  \beta\right) \\
\sin\left(  \alpha\right)  \sin\left(  \beta\right) \\
\cos\left(  \alpha\right)
\end{array}
\right)  =\left(
\begin{array}
[c]{c}%
\cos\left(  \theta\right) \\
-\sin\left(  \theta\right)  \sin\left(  \varphi\right) \\
\sin\left(  \theta\right)  \cos\left(  \varphi\right)
\end{array}
\right)  \text{.} \label{mary4}%
\end{equation}
Interestingly, the \textrm{SO}$\left(  3\text{; }%
%TCIMACRO{\U{211d} }%
%BeginExpansion
\mathbb{R}
%EndExpansion
\right)  $ matrix appearing on the right-hand-side of Eq. (\ref{wrong1a})
represents a rotation $\mathcal{R}_{\mathbf{n}}\left(  \xi\right)  $ about the
axis $\mathbf{n}\overset{\text{def}}{=}\left(  1\text{, }0\text{, }1\right)
/\sqrt{2}$ through an angle $\xi\overset{\text{def}}{=}\pi$. The same rotation
matrix can be obtained by observing that $\mathcal{B}_{\sigma_{x}}%
=U_{xz}\mathcal{B}_{\sigma_{z}}$, where $U_{xz}$ is the Hadamard matrix. To
construct the corresponding matrix $\mathcal{R}_{\mathbf{n}}\left(
\xi\right)  $, we first construct the $\mathrm{SU}\left(  2\text{; }%
%TCIMACRO{\U{2102} }%
%BeginExpansion
\mathbb{C}
%EndExpansion
\right)  $ matrix $\tilde{U}_{xz}=e^{-i\frac{\pi}{2}}U_{xz}$ and then use the
standard correspondence between $\mathrm{SU}\left(  2\text{; }%
%TCIMACRO{\U{2102} }%
%BeginExpansion
\mathbb{C}
%EndExpansion
\right)  $ and \textrm{SO}$\left(  3\text{; }%
%TCIMACRO{\U{211d} }%
%BeginExpansion
\mathbb{R}
%EndExpansion
\right)  $.

As a consistency check, we note that Eq. (\ref{mary4}) is fully consistent
with the dynamical behavior of the spherical angles associated with the two
distinct Bloch-sphere representations obtained in our separate analyses,
namely,%
\begin{equation}
X\text{-basis: }\left\{
\begin{array}
[c]{c}%
\alpha\left(  t\right)  =\frac{\pi}{2}\\
\beta\left(  t\right)  =\frac{2E}{\hslash}t-\frac{\pi}{2}%
\end{array}
\right.  \text{, and }Z\text{-basis:}\left\{
\begin{array}
[c]{c}%
\theta\left(  t\right)  =\frac{\pi}{2}-\frac{2E}{\hslash}t\text{,}\\
\varphi\left(  t\right)  =\frac{\pi}{2}%
\end{array}
\right.  \text{.}%
\end{equation}
To express the spherical angles in the $X$-basis in terms of those in the
$Z$-basis, we combine and manipulate the three relations in Eq. (\ref{mary4}),
obtaining%
\begin{equation}
\alpha=\alpha\left(  \theta\text{, }\varphi\right)  =\arccos\left[
\sin\left(  \theta\right)  \cos\left(  \varphi\right)  \right]  \text{, and
}\beta=\beta\left(  \theta\text{, }\varphi\right)  =\text{\textrm{atan}%
}2\left[  -\sin\left(  \theta\right)  \sin\left(  \varphi\right)  \text{,
}\cos\left(  \theta\right)  \right]  \text{.} \label{mary5}%
\end{equation}
From Eqs. (\ref{mary4}) and (\ref{mary5}), we can determine the Jacobian $J$
associated with the transformation from the spherical coordinates $\left(
\theta\text{, }\varphi\right)  $ to $\left(  \alpha\text{, }\beta\right)  $.
Specifically,%
\begin{equation}
J\overset{\text{def}}{=}\left\vert \det\left(  \frac{\partial\left(
\alpha\text{, }\beta\right)  }{\partial\left(  \theta\text{, }\varphi\right)
}\right)  \right\vert \text{, with }\frac{\partial\left(  \alpha\text{, }%
\beta\right)  }{\partial\left(  \theta\text{, }\varphi\right)  }%
\overset{\text{def}}{=}\left(
\begin{array}
[c]{cc}%
\frac{\partial\alpha}{\partial\theta} & \frac{\partial\alpha}{\partial\varphi
}\\
\frac{\partial\beta}{\partial\theta} & \frac{\partial\beta}{\partial\varphi}%
\end{array}
\right)  \text{.} \label{mary6}%
\end{equation}
Differentiating the expressions in Eq. (\ref{mary5}), we obtain%
\begin{align}
\frac{\partial\alpha}{\partial\theta}  &  =-\frac{\cos\left(  \theta\right)
\cos\left(  \varphi\right)  }{\sin\left(  \alpha\right)  }\text{, }%
\frac{\partial\alpha}{\partial\varphi}=\frac{\sin\left(  \theta\right)
\sin\left(  \varphi\right)  }{\sin\left(  \alpha\right)  }\text{,}\nonumber\\
\frac{\partial\beta}{\partial\theta}  &  =-\frac{\sin\left(  \varphi\right)
}{\cos^{2}(\theta)+\sin^{2}(\theta)\sin^{2}(\varphi)}\text{, }\frac
{\partial\beta}{\partial\varphi}=-\frac{\cos\left(  \theta\right)  \sin\left(
\theta\right)  \cos\left(  \varphi\right)  }{\cos^{2}(\theta)+\sin^{2}%
(\theta)\sin^{2}(\varphi)}\text{.} \label{mary7}%
\end{align}
Substituting these expressions into Eq. (\ref{mary6}), and using elementary
trigonometric identities,
\begin{equation}
J=\left[  \frac{\cos^{2}\left(  \theta\right)  \cos^{2}\left(  \varphi\right)
+\sin^{2}\left(  \varphi\right)  }{\cos^{2}(\theta)+\sin^{2}(\theta)\sin
^{2}(\varphi)}\right]  \left(  \frac{\sin\left(  \theta\right)  }{\sin\left(
\alpha\right)  }\right)  =\frac{\sin\left(  \theta\right)  }{\sin\left(
\alpha\right)  }\text{.} \label{mary8}%
\end{equation}
Thus, the Jacobian takes the expected form, $J=\sin\left(  \theta\right)
/\sin\left(  \alpha\right)  $, which is precisely the factor required for the
invariance of the spherical area element. In Eq. (\ref{mary8}), the modulus
can be omitted because $\sin\left(  \alpha\right)  =\sin\left(  \pi/2\right)
=1$, while $\sin\left(  \theta\right)  \geq0$ for $0\leq\theta\leq\pi/2$, as
follows from the time interval $0\leq t\leq\hslash\pi/(4E)$. With this
observation, we proceed to the next comparative investigation.

\medskip

\paragraph{$Y$\textbf{-basis vs. }$Z$\textbf{-basis}}

As previously mentioned, consider the Bloch-sphere decomposition of the state
$\left\vert \psi\right\rangle $ in the $Z$-basis $\mathcal{B}_{\mathrm{\sigma
}_{z}}\overset{\text{def}}{\mathcal{=}}\left\{  \left\vert 0\right\rangle
\text{, }\left\vert 1\right\rangle \right\}  $ \ given by,%
\begin{equation}
\left[  \left\vert \psi\right\rangle \right]  _{\mathcal{B}_{\mathrm{\sigma
}_{z}}}=\cos\left(  \frac{\theta}{2}\right)  \left\vert 0\right\rangle
+e^{i\varphi}\sin\left(  \frac{\theta}{2}\right)  \left\vert 1\right\rangle
\text{,} \label{mary0a}%
\end{equation}
with corresponding Bloch vector
\begin{equation}
\left[  \mathbf{a}\right]  _{\mathcal{B}_{\mathrm{\sigma}_{z}}}=\mathbf{a}%
=(a_{x},a_{y},a_{z})=\left(  \sin\left(  \theta\right)  \cos\left(
\varphi\right)  \text{, }\sin\left(  \theta\right)  \sin\left(  \varphi
\right)  \text{, }\cos\left(  \theta\right)  \right)  \text{.} \label{face3}%
\end{equation}
The same state can be expressed in the $Y$-basis $\mathcal{B}_{\mathrm{\sigma
}_{y}}\overset{\text{def}}{\mathcal{=}}\left\{  \left\vert i\right\rangle
\text{, }\left\vert -i\right\rangle \right\}  $ as%
\begin{align}
\left[  \left\vert \psi\right\rangle \right]  _{\mathcal{B}_{\mathrm{\sigma
}_{y}}}  &  =\frac{\cos\left(  \frac{\theta}{2}\right)  -ie^{i\varphi}%
\sin\left(  \frac{\theta}{2}\right)  }{\sqrt{2}}\left\vert i\right\rangle
+\frac{\cos\left(  \frac{\theta}{2}\right)  +ie^{i\varphi}\sin\left(
\frac{\theta}{2}\right)  }{\sqrt{2}}\left\vert -i\right\rangle \nonumber\\
&  =\frac{c-ie^{i\varphi}s}{\sqrt{2}}\left\vert i\right\rangle +\frac
{c+ie^{i\varphi}s}{\sqrt{2}}\left\vert -i\right\rangle \nonumber\\
&  =A\left\vert +\right\rangle +B\left\vert -\right\rangle \text{,}
\label{mary1a}%
\end{align}
where, for convenience, we have introduced the coefficients
\begin{equation}
A\overset{\text{def}}{=}\frac{c-ie^{i\varphi}s}{\sqrt{2}}\text{, }%
B\overset{\text{def}}{=}\frac{c+ie^{i\varphi}s}{\sqrt{2}}\text{, }%
c\overset{\text{def}}{=}\cos(\frac{\theta}{2})\text{, and }s\overset
{\text{def}}{=}\sin(\frac{\theta}{2})\text{.} \label{mary1bb}%
\end{equation}
To find the Bloch vector $\mathbf{a}^{\prime}$ in the $Y$-basis, consider that
state%
\begin{equation}
\left[  \left\vert \psi\right\rangle \right]  _{\mathcal{B}_{\mathrm{\sigma
}_{y}}}=\cos\left(  \frac{\alpha}{2}\right)  \left\vert i\right\rangle
+e^{i\beta}\sin\left(  \frac{\alpha}{2}\right)  \left\vert -i\right\rangle
\text{.}%
\end{equation}
The corresponding Bloch vector is%
\begin{equation}
\left[  \mathbf{a}\right]  _{\mathcal{B}_{\mathrm{\sigma}_{y}}}=\mathbf{a}%
^{\prime}=(a_{x}^{\prime},a_{y}^{\prime},a_{z}^{\prime})=\left(  \sin\left(
\alpha\right)  \cos\left(  \beta\right)  \text{, }\sin\left(  \alpha\right)
\sin\left(  \beta\right)  \text{, }\cos\left(  \beta\right)  \right)  \text{,}
\label{face4}%
\end{equation}
where%
\begin{equation}
a_{x}^{\prime}=\sin\left(  \alpha\right)  \cos\left(  \beta\right)
=2\operatorname{Re}\left(  A^{\ast}B\right)  \text{, }a_{y}^{\prime}%
=\sin\left(  \alpha\right)  \sin\left(  \beta\right)  =2\operatorname{Im}%
(A^{\ast}B)\text{, and }a_{z}^{\prime}=\cos\left(  \alpha\right)  =\left\vert
A\right\vert ^{2}-\left\vert B\right\vert ^{2}\text{.} \label{mary222}%
\end{equation}
Combining Eqs. (\ref{mary1bb}) and (\ref{mary222}), we obtain the following
expressions for the components of $\mathbf{a}^{\prime}$:%
\begin{equation}
a_{x}^{\prime}=\cos\left(  \theta\right)  \text{, }a_{y}^{\prime}=\sin\left(
\theta\right)  \cos\left(  \varphi\right)  \text{, and }a_{z}^{\prime}%
=\sin\left(  \theta\right)  \sin\left(  \varphi\right)  \text{.}
\label{mary3a}%
\end{equation}
From Eqs. (\ref{mary222}) and (\ref{mary3a}), we obtain the relation between
the Bloch vectors $\mathbf{a}$ in Eq. (\ref{face3}) and $\mathbf{a}^{\prime}$
in Eq. (\ref{face4}). These two vectors, which represent the same physical
quantum state in the $Z$- and $Y$-basis representations, respectively, are
related by the rotation%
\begin{equation}
\left(
\begin{array}
[c]{c}%
a_{x}^{\prime}\\
a_{y}^{\prime}\\
a_{z}^{\prime}%
\end{array}
\right)  =\left(
\begin{array}
[c]{ccc}%
0 & 0 & 1\\
1 & 0 & 0\\
0 & 1 & 0
\end{array}
\right)  \left(
\begin{array}
[c]{c}%
a_{x}\\
a_{y}\\
a_{z}%
\end{array}
\right)  \text{.} \label{wrong1b}%
\end{equation}
The result in Eq. (\ref{wrong1b}) follows directly from,%
\begin{equation}
\left(
\begin{array}
[c]{c}%
\sin\left(  \alpha\right)  \cos\left(  \beta\right) \\
\sin\left(  \alpha\right)  \sin\left(  \beta\right) \\
\cos\left(  \alpha\right)
\end{array}
\right)  =\left(
\begin{array}
[c]{c}%
\cos\left(  \theta\right) \\
\sin\left(  \theta\right)  \cos\left(  \varphi\right) \\
\sin\left(  \theta\right)  \sin\left(  \varphi\right)
\end{array}
\right)  \text{.} \label{mary4a}%
\end{equation}
It is worth emphasizing that the \textrm{SO}$\left(  3\text{; }%
%TCIMACRO{\U{211d} }%
%BeginExpansion
\mathbb{R}
%EndExpansion
\right)  $ matrix appearing on the right-hand-side of Eq. (\ref{wrong1b})
represents a rotation $\mathcal{R}_{\mathbf{n}}\left(  \xi\right)  $ about the
axis $\mathbf{n}\overset{\text{def}}{=}\left(  1\text{, }1\text{, }1\right)
/\sqrt{3}$ through an angle $\xi\overset{\text{def}}{=}(2\pi)/3$. The same
rotation matrix can be obtained by noting that $\mathcal{B}_{\sigma_{y}%
}=U_{yz}\mathcal{B}_{\sigma_{z}}$, where $U_{yz}$ is the unitary
basis-transformation matrix relating the $Z$- and $Y$-bases. To arrive at the
corresponding matrix $\mathcal{R}_{\mathbf{n}}\left(  \xi\right)  $, we first
construct the $\mathrm{SU}\left(  2\text{; }%
%TCIMACRO{\U{2102} }%
%BeginExpansion
\mathbb{C}
%EndExpansion
\right)  $ matrix $\tilde{U}_{yz}=e^{i\frac{\pi}{4}}U_{yz}$ and then use the
standard correspondence between $\mathrm{SU}\left(  2\text{; }%
%TCIMACRO{\U{2102} }%
%BeginExpansion
\mathbb{C}
%EndExpansion
\right)  $ and \textrm{SO}$\left(  3\text{; }%
%TCIMACRO{\U{211d} }%
%BeginExpansion
\mathbb{R}
%EndExpansion
\right)  $.

As a consistency check, we note that Eq. (\ref{mary4a}) is fully consistent
with the dynamical evolution of the spherical angles associated with the two
distinct Bloch-sphere representations considered in our separate analyses,
namely,%
\begin{equation}
Y\text{-basis: }\left\{
\begin{array}
[c]{c}%
\alpha\left(  t\right)  =\frac{2E}{\hslash}t\\
\beta\left(  t\right)  =0
\end{array}
\right.  \text{, and }Z\text{-basis: }\left\{
\begin{array}
[c]{c}%
\theta\left(  t\right)  =\frac{\pi}{2}-\frac{2E}{\hslash}t\text{,}\\
\varphi\left(  t\right)  =\frac{\pi}{2}%
\end{array}
\right.  \text{.}%
\end{equation}
To express the spherical angles in the $Y$-basis in terms of those in the
$Z$-basis, we combine and manipulate the three relations in Eq. (\ref{mary4a}%
), obtaining%
\begin{equation}
\alpha=\alpha\left(  \theta\text{, }\varphi\right)  =\arccos\left[
\sin\left(  \theta\right)  \sin\left(  \varphi\right)  \right]  \text{, and
}\beta=\beta\left(  \theta\text{, }\varphi\right)  =\text{\textrm{atan}%
}2\left[  \sin\left(  \theta\right)  \cos\left(  \varphi\right)  \text{, }%
\cos\left(  \theta\right)  \right]  \text{.} \label{mary5a}%
\end{equation}
From Eqs. (\ref{mary4a}) and (\ref{mary5a}), we can determine the Jacobian $J$
associated with the transformation from the spherical coordinates $\left(
\theta\text{, }\varphi\right)  $ to $\left(  \alpha\text{, }\beta\right)  $.
Specifically,%
\begin{equation}
J\overset{\text{def}}{=}\left\vert \det\left(  \frac{\partial\left(
\alpha\text{, }\beta\right)  }{\partial\left(  \theta\text{, }\varphi\right)
}\right)  \right\vert \text{, with }\frac{\partial\left(  \alpha\text{, }%
\beta\right)  }{\partial\left(  \theta\text{, }\varphi\right)  }%
\overset{\text{def}}{=}\left(
\begin{array}
[c]{cc}%
\frac{\partial\alpha}{\partial\theta} & \frac{\partial\alpha}{\partial\varphi
}\\
\frac{\partial\beta}{\partial\theta} & \frac{\partial\beta}{\partial\varphi}%
\end{array}
\right)  \text{.} \label{mary6a}%
\end{equation}
Differentiating the expressions in Eq. (\ref{mary5a}), we obtain%
\begin{align}
\frac{\partial\alpha}{\partial\theta}  &  =-\frac{\cos\left(  \theta\right)
\sin\left(  \varphi\right)  }{\sin\left(  \alpha\right)  }\text{, }%
\frac{\partial\alpha}{\partial\varphi}=-\frac{\sin\left(  \theta\right)
\cos\left(  \varphi\right)  }{\sin\left(  \alpha\right)  }\text{,}\nonumber\\
\frac{\partial\beta}{\partial\theta}  &  =\frac{\cos\left(  \varphi\right)
}{\cos^{2}(\theta)+\sin^{2}(\theta)\cos^{2}(\varphi)}\text{, }\frac
{\partial\beta}{\partial\varphi}=-\frac{\cos\left(  \theta\right)  \sin\left(
\theta\right)  \sin\left(  \varphi\right)  }{\cos^{2}(\theta)+\sin^{2}%
(\theta)\cos^{2}(\varphi)}\text{.} \label{mary7a}%
\end{align}
Substituting these expressions into Eq. (\ref{mary6a}), and using elementary
trigonometric identities,%
\begin{equation}
J=\left[  \frac{\cos^{2}\left(  \theta\right)  \sin^{2}\left(  \varphi\right)
+\cos^{2}\left(  \varphi\right)  }{\cos^{2}(\theta)+\sin^{2}(\theta)\cos
^{2}(\varphi)}\right]  \left(  \frac{\sin\left(  \theta\right)  }{\sin\left(
\alpha\right)  }\right)  =\frac{\sin\left(  \theta\right)  }{\sin\left(
\alpha\right)  }\text{.} \label{mary8a}%
\end{equation}
Thus, the Jacobian assumes the expected form, $J=\sin\left(  \theta\right)
/\sin\left(  \alpha\right)  $, which is precisely the factor required to
ensure the invariance of the spherical area element. Moreover, the modulus in
Eq. (\ref{mary8a}) can be omitted, since both $\sin\left(  \alpha\right)  $
and $\sin\left(  \theta\right)  $ are nonnegative. Indeed, for $0\leq
t\leq\hslash\pi/(4E)$, the corresponding angular variables satisfy
$0\leq\alpha\leq\pi/2$ and $0\leq\theta\leq\pi/2$.

Having established the basis invariance of our complexity measure, we next
examine its behavior under time reversal.

\section{Time Reversal Invariance}

In this section, after introducing the time-reversal operator in quantum
mechanics, we demonstrate that our complexity measure is invariant under time
reversal and illustrate this property through simple examples.

Time reversal in quantum mechanics is implemented by an antiunitary
transformation that reverses the temporal orientation of a quantum evolution
and transforms physical quantities according to their time-reversal
properties. It provides a fundamental test of the reversibility of quantum
dynamics. From a geometric perspective, examining how quantities
characterizing a quantum trajectory transform under time reversal helps
determine whether they represent intrinsic properties of the evolution or
depend on its temporal orientation.

\subsection{Preliminaries}

\subsubsection{Time-reversal operator}

The time-reversal operator for qubit dynamics is generally defined as
\cite{sakurai},
\begin{equation}
\mathcal{T}\overset{\text{def}}{=}-i\eta\sigma_{y}K\text{,} \label{k1}%
\end{equation}
where $\eta$ is an arbitrary complex number of unit modulus, and $K$ is the
complex-conjugation operator. When acting on a ket, $K$ complex-conjugates the
coefficients multiplying the ket vectors to its right. In our work, we choose
$\eta=-1$ and have $\mathcal{T}\overset{\text{def}}{=}i\sigma_{y}K$. The
time-reversal operator in\ Eq. (\ref{k1}) is a antiunitary and satisfies
$\mathcal{T}\mathcal{T}^{-1}=\mathcal{T}^{-1}\mathcal{T}=\mathbf{1}$, where
$\mathbf{1}$ denotes the identity operator. We emphasize that $\mathcal{T}%
^{2}=-\mathbf{1}$, that is, $\mathcal{T}^{-1}=-\mathcal{T}$. This identity can
be verified straightforwardly using the Pauli matrix algebra, together with
the relations $K\left(  i\sigma_{y}\right)  K^{-1}=\left(  i\sigma_{y}\right)
^{\ast}$ and $K^{2}=\mathbf{1}$. It is important to note that the Pauli
operator $\mathbf{\boldsymbol{\sigma}}$ is odd under time reversal, satisfying
$\mathcal{T\mathbf{\boldsymbol{\sigma}}T}^{-1}=-\mathbf{\boldsymbol{\sigma}}$.
The appearance of $\sigma_{y}$ in the definition of $\mathcal{T}$ in Eq.
(\ref{k1}) is a consequence of the chosen matrix representation, in which
$\sigma_{z}$ is diagonal and the nonvanishing elements of $\sigma_{y}$ are
purely imaginary.\ More explicitly, the relation
$\mathcal{T\mathbf{\boldsymbol{\sigma}}T}^{-1}=-\mathbf{\boldsymbol{\sigma}}$
remains valid for any $\mathbf{\boldsymbol{\sigma}}\overset{\text{def}%
}{\mathbf{=}}\left(  \sigma_{x}\text{, }\sigma_{y}\text{, }\sigma_{z}\right)
$ only if the time-reversal operator is defined with $\sigma_{y}$ in this
representation. This result follows directly from the standard Pauli matrix
relations, $\left[  \sigma_{l}\text{, }\sigma_{m}\right]  =2i\epsilon
_{lmk}\sigma_{k}$ and $\left\{  \sigma_{l}\text{, }\sigma_{m}\right\}
=2\delta_{lm}\mathbf{1}$. For later use, it is also useful to note that the
time-reversal operator satisfies $\mathcal{T}^{-1}i\mathcal{T}=-i$. This
relation follows directly from the antiunitarity of $\mathcal{T}$. In
particular, using $KAK^{-1}=A^{\ast}$ (and, therefore, $A=K^{-1}A^{\ast}K$)
for an arbitrary operator $A$, one readily obtains the above
result.\begin{figure}[t]
\centering
\includegraphics[width=1.0\textwidth] {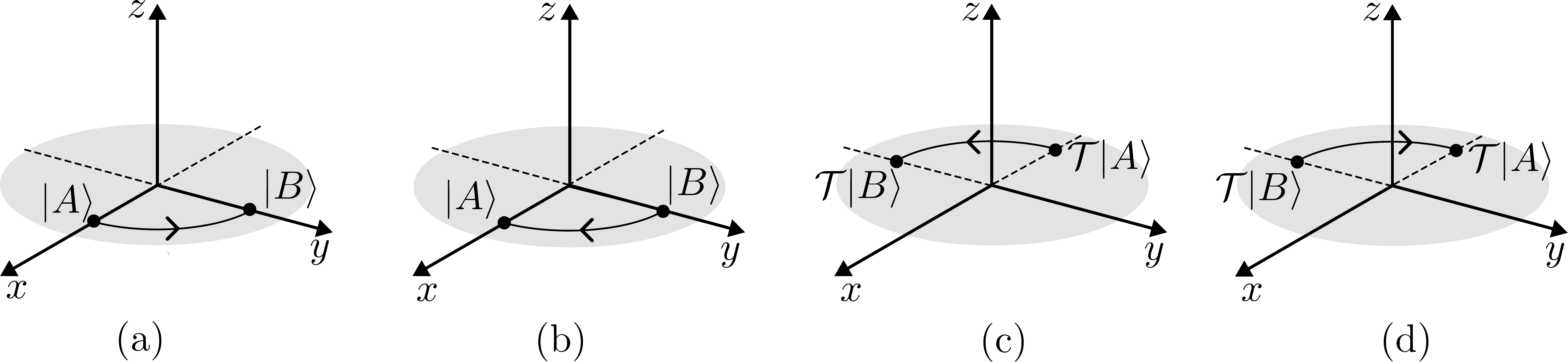}\caption{Illustration of (a) the
forward trajectory from $\left\vert A\right\rangle $ to $\left\vert
B\right\rangle $; (b) the corresponding backward trajectory from$\left\vert
B\right\rangle $ to $\left\vert A\right\rangle $; (c) the corresponding
time-reversed trajectory, parametrized by the original time parameter $t$,
from $\mathcal{T}\left\vert A\right\rangle $ to $\mathcal{T}\left\vert
B\right\rangle $; and (d) the corresponding time-reversed trajectory,
parametrized by the transformed time parameter $t^{\prime}=-t$, from
$\mathcal{T}\left\vert B\right\rangle $ to $\mathcal{T}\left\vert
A\right\rangle $.}%
\end{figure}

\subsubsection{Schr\"{o}dinger equation for the time-reversed state}

Having introduced the time-reversal operator $\mathcal{T}$, let us assume that
the forward evolution is described by the state vector $\left\vert \psi\left(
t\right)  \right\rangle $, which changes according to the Schr\"{o}dinger
equation $i\hslash\partial_{t}\left\vert \psi\left(  t\right)  \right\rangle
=\mathrm{H}\left(  t\right)  \left\vert \psi\left(  t\right)  \right\rangle $.
We are then interested in addressing two questions: (i) what state vector
describes the time-reversed evolution, and (ii) what dynamical equation
governs the evolution of this time-reversed state? Let us proceed as follows.
Using the time-reversal operator $\mathcal{T}$ along with its properties, the
Schr\"{o}dinger equation $i\hslash\partial_{t}\left\vert \psi\left(  t\right)
\right\rangle =\mathrm{H}\left(  t\right)  \left\vert \psi\left(  t\right)
\right\rangle $ becomes%
\begin{equation}
-i\hslash\partial_{t}\mathcal{T}\left\vert \psi\left(  t\right)  \right\rangle
=\left[  \mathcal{T}\mathrm{H}\left(  t\right)  \mathcal{T}^{-1}\right]
\mathcal{T}\left\vert \psi\left(  t\right)  \right\rangle \text{.} \label{k2}%
\end{equation}
Performing a change of variables, let us have $t\rightarrow t^{\prime
}(t)\overset{\text{def}}{=}-t$. Then, Eq. (\ref{k2}) yields%
\begin{equation}
-i\hslash\frac{\partial}{\partial\left(  -t^{\prime}\right)  }\mathcal{T}%
\left\vert \psi\left(  -t^{\prime}\right)  \right\rangle =\left[
\mathcal{T}\mathrm{H}\left(  -t^{\prime}\right)  \mathcal{T}^{-1}\right]
\mathcal{T}\left\vert \psi\left(  -t^{\prime}\right)  \right\rangle \text{.}
\label{k3}%
\end{equation}
Define $\left\vert \psi_{\mathcal{T}}\left(  t^{\prime}\right)  \right\rangle
\overset{\text{def}}{=}\mathcal{T}\left\vert \psi\left(  -t^{\prime}\right)
\right\rangle $ and $\mathrm{H}_{\mathcal{T}}\left(  t^{\prime}\right)
\overset{\text{def}}{=}\mathcal{T}\mathrm{H}\left(  -t^{\prime}\right)
\mathcal{T}^{-1}$. Then,\ Eq. (\ref{k3}) can be recast as%
\begin{equation}
i\hslash\frac{\partial}{\partial t^{\prime}}\left\vert \psi_{\mathcal{T}%
}\left(  t^{\prime}\right)  \right\rangle =\mathrm{H}_{\mathcal{T}}\left(
t^{\prime}\right)  \left\vert \psi_{\mathcal{T}}\left(  t^{\prime}\right)
\right\rangle \text{.} \label{k4}%
\end{equation}
We conclude that if $i\hslash\partial_{t}\left\vert \psi\left(  t\right)
\right\rangle =\mathrm{H}\left(  t\right)  \left\vert \psi\left(  t\right)
\right\rangle $, the time-reversed state vector $\left\vert \psi_{\mathcal{T}%
}\left(  t^{\prime}\right)  \right\rangle \overset{\text{def}}{=}%
\mathcal{T}\left\vert \psi\left(  -t^{\prime}\right)  \right\rangle
=\mathcal{T}\left\vert \psi\left(  t\right)  \right\rangle $ satisfies Eq.
(\ref{k4}), with the time reversed Hamiltonian given by $\mathrm{H}%
_{\mathcal{T}}\left(  t^{\prime}\right)  \overset{\text{def}}{=}%
\mathcal{T}\mathrm{H}\left(  -t^{\prime}\right)  \mathcal{T}^{-1}$ and
$t^{\prime}(t)\overset{\text{def}}{=}-t$. In Fig. $3$, we illustrate forward,
backward, and time-reversed trajectories.

In general, the original Hamiltonian $\mathrm{H}\left(  t\right)  $ does not
generate the time-reversed motion. The time-reversed motion is generated by
$\mathrm{H}_{\mathcal{T}}\left(  t^{\prime}\right)  \overset{\text{def}}%
{=}\mathcal{T}\mathrm{H}\left(  -t^{\prime}\right)  \mathcal{T}^{-1}$ with
$\mathrm{H}_{\mathcal{T}}\left(  t^{\prime}\right)  \neq\mathrm{H}\left(
t^{\prime}\right)  $, in general. The presence of time-reversal symmetry
requires $\mathrm{H}_{\mathcal{T}}\left(  t^{\prime}\right)  =\mathrm{H}%
\left(  t^{\prime}\right)  $ or, alternatively, $\mathrm{H}\left(  t\right)
=\mathcal{T}\mathrm{H}\left(  -t\right)  \mathcal{T}^{-1}$. In particular, a
traceless spin-$1/2$ Hamiltonian of the form $\mathrm{H}\left(  t\right)
=\mathbf{h}\left(  t\right)  \cdot\mathbf{\boldsymbol{\sigma}}$ is
time-reversal invariant when its magnetic field vector $\mathbf{h}\left(
t\right)  $ is odd under time reversal, $\mathbf{h}\left(  -t\right)
=-\mathbf{h}\left(  t\right)  $. Interestingly, although the dynamics
generated by a time-dependent Hamiltonian $\mathrm{H}\left(  t\right)  $ can
break time-reversal symmetry, we shall show that the complexity assigned to
the time-reversed path $\gamma_{\mathcal{T}}(t^{\prime}):t^{\prime}\mapsto$
$\left\vert \psi_{\mathcal{T}}\left(  t^{\prime}\right)  \right\rangle $ is
equal to that of the original path $\gamma(t):t\mapsto$ $\left\vert
\psi\left(  t\right)  \right\rangle $.\begin{figure}[t]
\centering
\includegraphics[width=0.75\textwidth] {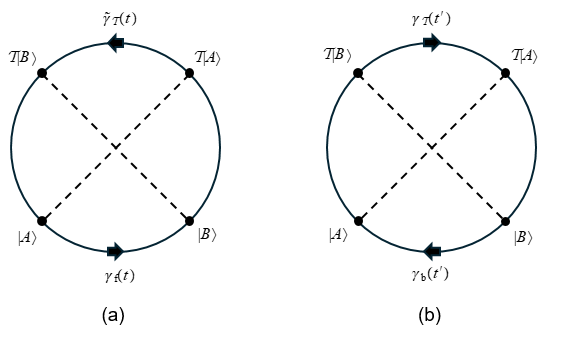}\caption{In (a), we display the
forward trajectory $\gamma_{\mathrm{f}}(t)$ from $\left\vert A\right\rangle $
to $\left\vert B\right\rangle $, together with its corresponding time-reversed
trajectory $\tilde{\gamma}_{\mathcal{T}}(t)$ from $\mathcal{T}\left\vert
A\right\rangle $ to $\mathcal{T}\left\vert B\right\rangle $, both parametrized
by the original time parameter $t$. In (b), we show the backward trajectory
$\gamma_{\mathrm{b}}(t^{\prime})$ from $\left\vert B\right\rangle $ to
$\left\vert A\right\rangle $, together with the time-reversed trajectory
$\gamma_{\mathcal{T}}(t^{\prime})$ from $\mathcal{T}\left\vert B\right\rangle
$ to $\mathcal{T}\left\vert A\right\rangle $, parametrized by the transformed
time parameter $t^{\prime}=-t$.}%
\end{figure}

\subsubsection{Time-reversed quantum trajectories}

In complex calculus, a curve $\gamma:t\mapsto x\left(  t\right)  +iy\left(
t\right)  $ with $t_{A}\leq t\leq t_{B}$, and its corresponding opposite curve
$-\gamma$ represent the same geometric curve, traversed in opposite
directions. The parametrization of the opposite curve is not unique. For
example, one may write $-\gamma:t\mapsto x\left(  t_{A}+t_{B}-t\right)
+iy\left(  t_{A}+t_{B}-t\right)  $ with $t_{A}\leq t\leq t_{B}$ or,
equivalently, introduce $t^{\prime}\overset{\text{def}}{=}-t$ with $-t_{B}\leq
t^{\prime}\leq-t_{A}$ and write $-\gamma:t^{\prime}\mapsto x\left(
-t^{\prime}\right)  +iy\left(  -t^{\prime}\right)  $. In both cases, the
geometric path is unchanged, while its orientation is reversed.

In our quantum-mechanical setting, given a forward trajectory, the backward
trajectory follows the same geometric path but traverses it in the opposite
direction, whereas the time-reversed trajectory is the antipodal image of the
original trajectory. When the time-reversed trajectory is parametrized with
respect to the original time variable, its orientation is opposite to that
obtained when it is parametrized with respect to the reversed time variable.
More explicitly, suppose that the forward trajectory $\gamma_{\mathrm{f}%
}\left(  t\right)  :t\mapsto\left\vert \psi_{\mathrm{f}}\left(  t\right)
\right\rangle \overset{\text{def}}{=}U_{\mathrm{f}}\left(  t\text{, }%
t_{A}\right)  \left\vert \psi_{\mathrm{f}}\left(  t_{A}\right)  \right\rangle
$ with $t_{A}\leq t\leq t_{B}$ propagates from $\left\vert A\right\rangle
\overset{\text{def}}{=}\left\vert \psi\left(  t_{A}\right)  \right\rangle $ to
$\left\vert B\right\rangle \overset{\text{def}}{=}\left\vert \psi\left(
t_{B}\right)  \right\rangle $, with Bloch vector $\mathbf{a}\left(  t\right)
$ for $t_{A}\leq t\leq t_{B}$. Then: i) The corresponding backward trajectory
is obtained by reversing the time parameter according to $t\rightarrow
t^{\prime}\overset{\text{def}}{=}-t$. It can therefore be written as
$\gamma_{\mathrm{b}}(t^{\prime}):$ $t^{\prime}\mapsto$ $\left\vert
\psi_{\mathrm{b}}\left(  t^{\prime}\right)  \right\rangle \overset{\text{def}%
}{=}U_{\mathrm{b}}\left(  t^{\prime}\text{, }-t_{B}\right)  \left\vert
\psi_{\mathrm{b}}\left(  -t_{B}\right)  \right\rangle $ with $-t_{B}\leq
t^{\prime}\leq-t_{A}$. In particular, $\left\vert \psi_{\mathrm{b}}\left(
t^{\prime}\right)  \right\rangle =\left\vert \psi_{\mathrm{f}}\left(
-t^{\prime}\right)  \right\rangle $ or, equivalently, $\left\vert
\psi_{\mathrm{b}}\left(  -t\right)  \right\rangle =\left\vert \psi
_{\mathrm{f}}\left(  t\right)  \right\rangle $. It propagates from $\left\vert
B\right\rangle $ to $\left\vert A\right\rangle $ along the same geometric
path, but with opposite orientation. Its Bloch vector can be parametrized as
$\mathbf{a}\left(  t_{A}+t_{B}-t\right)  $ for $t_{A}\leq t\leq t_{B}$; ii)
The corresponding time-reversed trajectory is the antipodal image of the
forward trajectory. The properly parametrized time-reversed trajectory is
$\gamma_{\mathcal{T}}(t^{\prime}):t^{\prime}\mapsto\left\vert \psi
_{\mathcal{T}}\left(  t^{\prime}\right)  \right\rangle \overset{\text{def}}%
{=}U_{\mathcal{T}}\left(  t^{\prime}\text{, }-t_{B}\right)  \left\vert
\psi_{\mathcal{T}}\left(  -t_{B}\right)  \right\rangle =U_{\mathcal{T}}\left(
t^{\prime}\text{, }-t_{B}\right)  \mathcal{T}\left\vert \psi\left(
t_{B}\right)  \right\rangle $, with $-t_{B}\leq t^{\prime}\leq-t_{A}$ and
$t^{\prime}\overset{\text{def}}{=}-t$. The time-reversed propagator is related
to the forward propagator by $U_{\mathcal{T}}\left(  t^{\prime}\right)
\overset{\text{def}}{=}\mathcal{T}U_{\mathrm{f}}\left(  -t^{\prime}\right)
\mathcal{T}^{-1}$. For a stationary Hamiltonian \textrm{H}, this becomes
$U_{\mathcal{T}}\left(  t^{\prime}\right)  =e^{-\frac{i}{\hslash}%
\mathrm{H}_{\mathcal{T}}t^{\prime}}=e^{+\frac{i}{\hslash}\mathrm{H}t^{\prime}%
}$ for any $-t_{B}\leq t^{\prime}\leq-t_{A}$. It propagates from
$\mathcal{T}\left\vert B\right\rangle $ to $\mathcal{T}\left\vert
A\right\rangle $ and has a Bloch vector $-\mathbf{a}\left(  t_{A}%
+t_{B}-t\right)  $ with $t_{A}\leq t\leq t_{B}$. We refer to this as the
\textquotedblleft proper\textquotedblright\ time-reversed parametrization;
iii) For comparison, the improperly parametrized time-reversed trajectory is
$\tilde{\gamma}_{\mathcal{T}}(t):t\mapsto\left\vert \tilde{\psi}_{\mathcal{T}%
}\left(  t\right)  \right\rangle \overset{\text{def}}{=}\tilde{U}%
_{\mathcal{T}}\left(  t\text{, }t_{A}\right)  \left\vert \tilde{\psi
}_{\mathcal{T}}\left(  t_{A}\right)  \right\rangle $, where $\tilde
{U}_{\mathcal{T}}\left(  t\text{, }t_{A}\right)  \left\vert \tilde{\psi
}_{\mathcal{T}}\left(  t_{A}\right)  \right\rangle =U_{\mathcal{T}}%
^{-1}\left(  t\text{, }t_{A}\right)  \left\vert \psi_{\mathcal{T}}\left(
-t_{A}\right)  \right\rangle =U_{\mathcal{T}}^{-1}\left(  t\text{, }%
t_{A}\right)  \mathcal{T}\left\vert \psi\left(  t_{A}\right)  \right\rangle $
and $\left\vert \tilde{\psi}_{\mathcal{T}}\left(  t\right)  \right\rangle
=\left\vert \psi_{\mathcal{T}}\left(  -t\right)  \right\rangle $ for any
$t_{A}\leq t\leq t_{B}$. Finally, for a stationary Hamiltonian \textrm{H},
$U_{\mathcal{T}}^{-1}\left(  t\text{, }t_{A}\right)  =e^{-\frac{i}{\hslash
}\mathrm{H}\left(  t-t_{A}\right)  }$ for any $t_{A}\leq t\leq t_{B}$. It
propagates from $\mathcal{T}\left\vert A\right\rangle $ to $\mathcal{T}%
\left\vert B\right\rangle $, and has a Bloch vector given by $-\mathbf{a}%
\left(  t\right)  $ with $t_{A}\leq t\leq t_{B}$. We refer to this as the
\textquotedblleft improper\textquotedblright\ time-reversed parametrization.
Geometrically, the two time-reversed trajectories in ii) and iii) are the same
antipodal curve on the Bloch sphere; they differ only in their orientation of
traversal. Thus, the distinction between the improper and proper time-reversed
trajectories concerns their parametrization and orientation, rather than their
underlying geometric path. In Fig. $4$, we display $\gamma_{\mathrm{f}}\left(
t\right)  $, $\gamma_{\mathrm{b}}(t^{\prime})$, $\gamma_{\mathcal{T}%
}(t^{\prime})$, and $\tilde{\gamma}_{\mathcal{T}}(t)$.

For simplicity, in what follows we consider the time-reversed trajectory
parametrized with respect to the original time parameter.

\subsection{Verification}

Let us assume that the time-evolving state vector $\left\vert \psi\left(
t\right)  \right\rangle $ admits the Bloch-sphere representation,%
\begin{equation}
\left\vert \psi\left(  \theta_{t}\text{, }\varphi_{t}\right)  \right\rangle
=\cos\left[  \frac{\theta(t)}{2}\right]  \left\vert 0\right\rangle
+e^{i\varphi\left(  t\right)  }\sin\left[  \frac{\theta(t)}{2}\right]
\left\vert 1\right\rangle \text{,} \label{w1}%
\end{equation}
where $\theta_{t}\overset{\text{def}}{=}\theta\left(  t\right)  $,
$\varphi_{t}\overset{\text{def}}{=}\varphi\left(  t\right)  $, and $t_{A}\leq
t\leq t_{B}$. As discussed above, the distinction between the improper and
proper time-reversed trajectories concerns their parametrization and
orientation, rather than their underlying geometric path. For simplicity, we
therefore consider here the time-reversed trajectory parametrized by the
original time parameter $t$. Specifically, we define the time-reversed state
as $\left\vert \psi_{\mathcal{T}}\left(  \theta_{\mathcal{T}}\text{, }%
\varphi_{\mathcal{T}}\right)  \right\rangle \overset{\text{def}}{=}%
\mathcal{T}\left\vert \psi\left(  \theta_{t}\text{, }\varphi_{t}\right)
\right\rangle =i\sigma_{y}K\left\vert \psi\left(  \theta_{t}\text{, }%
\varphi_{t}\right)  \right\rangle $. After some algebra, we find that
$\left\vert \psi_{\mathcal{T}}\left(  \theta_{\mathcal{T}}\text{, }%
\varphi_{\mathcal{T}}\right)  \right\rangle $ is physically equivalent to its
antipodal state $\left\vert \psi\left(  \pi-\theta_{t}\text{, }\pi+\varphi
_{t}\right)  \right\rangle $, since
\begin{equation}
\left\vert \psi_{\mathcal{T}}\left(  \theta_{\mathcal{T}}\text{, }%
\varphi_{\mathcal{T}}\right)  \right\rangle \simeq\cos\left[  \frac{\pi
-\theta(t)}{2}\right]  \left\vert 0\right\rangle +e^{i\left[  \pi
+\varphi\left(  t\right)  \right]  }\sin\left[  \frac{\pi-\theta(t)}%
{2}\right]  \left\vert 1\right\rangle =\left\vert \psi\left(  \pi-\theta
_{t}\text{, }\pi+\varphi_{t}\right)  \right\rangle \text{,} \label{w2}%
\end{equation}
where $\theta_{\mathcal{T}}\left(  t\right)  \overset{\text{def}}{=}\pi
-\theta_{t}$ and $\varphi_{\mathcal{T}}\left(  t\right)  \overset{\text{def}%
}{=}\pi+\varphi_{t}$. Given $\left\vert \psi\left(  \theta_{t}\text{, }%
\varphi_{t}\right)  \right\rangle $ in Eq. (\ref{w1}) and $\left\vert
\psi_{\mathcal{T}}\left(  \theta_{\mathcal{T}}\text{, }\varphi_{\mathcal{T}%
}\right)  \right\rangle $ in\ Eq. (\ref{w2}), let us evaluate our quantum
IG\ complexities \textrm{C}$\left[  \left\vert \psi\left(  \theta_{t}\text{,
}\varphi_{t}\right)  \right\rangle \right]  $ and \textrm{C}$\left[
\left\vert \psi_{\mathcal{T}}\left(  \theta_{\mathcal{T}}\text{, }%
\varphi_{\mathcal{T}}\right)  \right\rangle \right]  $ with $t_{A}\leq t\leq
t_{B}$. Let $\varphi_{i}\overset{\text{def}}{=}\varphi\left(  t_{A}\right)  $,
$\theta_{i}\overset{\text{def}}{=}\theta\left(  t_{A}\right)  $,
$\varphi_{\mathcal{T}}^{i}\overset{\text{def}}{=}\varphi_{\mathcal{T}}(t_{A}%
)$, and $\theta_{\mathcal{T}}^{i}\overset{\text{def}}{=}\theta_{\mathcal{T}%
}(t_{A})$. Then, the instantaneous volumes $V\left(  t\right)  $ and
$V_{\mathcal{T}}\left(  t\right)  $ reduce to%
\begin{equation}
V\left(  t\right)  =\frac{1}{4}\left\vert \varphi\left(  t\right)
-\varphi_{i}\right\vert \left\vert \cos\left(  \theta_{i}\right)  -\cos\left[
\theta\left(  t\right)  \right]  \right\vert =\frac{1}{4}\left\vert
\varphi\left(  t\right)  -\varphi_{i}\right\vert \left\vert \cos\left[
\theta\left(  t\right)  \right]  -\cos\left(  \theta_{i}\right)  \right\vert
\text{,} \label{w4}%
\end{equation}
and%
\begin{equation}
V_{\mathcal{T}}\left(  t\right)  =\frac{1}{4}\left\vert \varphi_{\mathcal{T}%
}\left(  t\right)  -\varphi_{\mathcal{T}}^{i}\right\vert \left\vert
\cos\left(  \theta_{\mathcal{T}}^{i}\right)  -\cos\left[  \theta_{\mathcal{T}%
}\left(  t\right)  \right]  \right\vert =\frac{1}{4}\left\vert \varphi\left(
t\right)  -\varphi_{i}\right\vert \left\vert \cos\left[  \theta\left(
t\right)  \right]  -\cos\left(  \theta_{i}\right)  \right\vert \text{,}
\label{w5a}%
\end{equation}
respectively. Eqs. (\ref{w4}) and (\ref{w5a}) imply that the instantaneous
volumes satisfy $V\left(  t\right)  =V_{\mathcal{T}}\left(  t\right)  $.
Consequently, their temporal averages over the interval $\left[  t_{A}\text{,
}t_{B}\right]  $, which define the accessed volumes, are also identical:
$\overline{\mathrm{V}}=\overline{\mathrm{V}}_{\mathcal{T}}$. To calculate
\textrm{V}$_{\max}^{\mathcal{T}}$, assume that $\theta_{\min}\leq\theta
\leq\theta_{\max}$ and $\varphi_{\min}\leq\varphi\leq\varphi_{\max}$. Then,
given that $\theta_{\mathcal{T}}\left(  t\right)  \overset{\text{def}}{=}%
\pi-\theta\left(  t\right)  $ and $\varphi_{\mathcal{T}}\left(  t\right)
\overset{\text{def}}{=}\pi+\varphi\left(  t\right)  $, we have $\theta_{\min
}^{\mathcal{T}}=\pi-\theta_{\max}$, $\theta_{\max}^{\mathcal{T}}=\pi
-\theta_{\min}$, $\varphi_{\min}^{\mathcal{T}}=\pi+\varphi_{\min}$, and
$\varphi_{\max}^{\mathcal{T}}=\pi+\varphi_{\max}$. As a consequence,
$\pi-\theta_{\max}\leq\theta_{\mathcal{T}}\leq\pi-\theta_{\min}$ and
$\pi+\varphi_{\min}\leq\varphi_{\mathcal{T}}\leq\pi+\varphi_{\max}$.
Therefore, the accessible volume in the time-reversed scenario becomes%
\begin{equation}
\mathrm{V}_{\max}^{\mathcal{T}}=\frac{1}{4}\left\vert \int_{\theta_{\min
}^{\mathcal{T}}}^{\theta_{\max}^{\mathcal{T}}}\sin(\theta)d\theta\right\vert
\left\vert \int_{\varphi_{\min}^{\mathcal{T}}}^{\varphi_{\max}^{\mathcal{T}}%
}d\varphi\right\vert =\frac{1}{4}\left\vert -\cos\left(  \pi-\theta_{\min
}\right)  +\cos\left(  \pi-\theta_{\max}\right)  \right\vert \left\vert
\varphi_{\max}-\varphi_{\min}\right\vert \text{.} \label{w7a}%
\end{equation}
Using some trigonometry, we note that%
\begin{equation}
-\cos\left(  \pi-\theta_{\min}\right)  +\cos\left(  \pi-\theta_{\max}\right)
=\cos(\theta_{\min})-\cos(\theta_{\max})\text{.} \label{w8}%
\end{equation}
Inserting Eq. (\ref{w8}) into Eq. (\ref{w7a}), $\mathrm{V}_{\max}%
^{\mathcal{T}}$ reduces to%
\begin{equation}
\mathrm{V}_{\max}^{\mathcal{T}}=\frac{1}{4}\left\vert \cos(\theta_{\min}%
)-\cos(\theta_{\max})\right\vert \left\vert \varphi_{\max}-\varphi_{\min
}\right\vert \text{,}%
\end{equation}
that is, $\mathrm{V}_{\max}^{\mathcal{T}}=\mathrm{V}_{\max}$. Since
$\overline{\mathrm{V}}_{\mathcal{T}}=\overline{\mathrm{V}}$ and $\mathrm{V}%
_{\max}^{\mathcal{T}}=\mathrm{V}_{\max}$, we arrive at%
\begin{equation}
\mathrm{C}\left[  \left\vert \psi\left(  \theta_{t}\text{, }\varphi
_{t}\right)  \right\rangle \right]  \overset{\text{def}}{=}\frac
{\mathrm{V}_{\max}-\overline{\mathrm{V}}}{\mathrm{V}_{\max}}=\frac
{\mathrm{V}_{\max}^{\mathcal{T}}-\overline{\mathrm{V}}_{\mathcal{T}}%
}{\mathrm{V}_{\max}^{\mathcal{T}}}\overset{\text{def}}{=}\mathrm{C}\left[
\left\vert \psi_{\mathcal{T}}\left(  \theta_{\mathcal{T}}\text{, }%
\varphi_{\mathcal{T}}\right)  \right\rangle \right]  \text{.} \label{w10}%
\end{equation}
It follows from Eq. (\ref{w10}) that our quantum IG complexity measure is
invariant under time reversal.

\subsection{Examples}

We present two illustrative examples. In the first scenario, we consider a
quantum evolution generated by a stationary Hamiltonian to introduce and
clarify the concepts of backward and time-reversed trajectories. In the second
scenario, we consider a quantum evolution generated by a time-dependent
Hamiltonian and demonstrate explicitly that our proposed complexity measure is
invariant under time reversal.

\subsubsection{First Example}

Consider an evolution from $\left\vert A\right\rangle \overset{\text{def}}%
{=}\left[  \left\vert 0\right\rangle +\left\vert 1\right\rangle \right]
/\sqrt{2}$ to $\left\vert B\right\rangle \overset{\text{def}}{=}\left[
\left\vert 0\right\rangle +i\left\vert 1\right\rangle \right]  /\sqrt{2}$
generated by the Hamiltonian $\mathrm{H}_{\mathrm{f}}\overset{\text{def}}%
{=}E\sigma_{z}$. Setting $\hslash=1$, the forward trajectory is $t\mapsto
\left\vert \psi_{\mathrm{f}}\left(  t\right)  \right\rangle =e^{-iE\sigma
_{z}t}\left\vert A\right\rangle =\left[  e^{-iEt}\left\vert 0\right\rangle
+e^{iEt}\left\vert 1\right\rangle \right]  /\sqrt{2}$ where $t_{A}\leq t\leq
t_{B}$, $t_{A}\overset{\text{def}}{=}0$, and $t_{B}\overset{\text{def}}{=}%
\pi/\left(  4E\right)  $. The corresponding Bloch vector is $\mathbf{a}%
_{\mathrm{f}}\left(  t\right)  =\left(  \cos\left(  2Et\right)  \text{, }%
\sin(2Et)\text{, }0\right)  $. The corresponding backward trajectory, namely
the same geometric path traversed in the opposite direction, can be generated
by evolving from $\left\vert B\right\rangle $ to $\left\vert A\right\rangle $
under the Hamiltonian $\mathrm{H}_{\mathrm{b}}=-E\sigma_{z}$ with $t_{A}\leq
t\leq t_{B}$. Equivalently, one may use $\mathrm{H}_{\mathrm{b}}=E\sigma_{z}$
with the reversed time parameter $t^{\prime}\overset{\text{def}}{=}-t$, so
that $-t_{B}\leq t^{\prime}\leq-t_{A}$. The backward-evolving state is
$\left\vert \psi_{\mathrm{b}}\left(  t\right)  \right\rangle =e^{iE\sigma
_{z}t}\left\vert B\right\rangle =\left[  e^{iEt}\left\vert 0\right\rangle
+ie^{-iEt}\left\vert 1\right\rangle \right]  /\sqrt{2}$, with $0\leq t\leq
\pi/\left(  4E\right)  $. Its corresponding Bloch vector is $\mathbf{a}%
_{\mathrm{b}}\left(  t\right)  =\left(  \sin\left(  2Et\right)  \text{, }%
\cos(2Et)\text{, }0\right)  $. Thus, $\mathbf{a}_{\mathrm{b}}\left(  t\right)
=\mathbf{a}_{\mathrm{f}}\left(  t_{A}+t_{B}-t\right)  =\mathbf{a}_{\mathrm{f}%
}\left(  t_{B}-t\right)  $ since $t_{A}$ is zero. Hence, the backward
trajectory follows precisely the same geometric curve as the forward
trajectory, but with the opposite orientation. We now consider the improperly
parametrized time-reversed trajectory, obtained by applying the time-reversal
operator to the forward state while retaining the original time parameter:
$t\mapsto$ $\left\vert \tilde{\psi}_{\mathcal{T}}\left(  t\right)
\right\rangle \overset{\text{def}}{=}\mathcal{T}\left\vert \psi_{\mathrm{f}%
}\left(  t\right)  \right\rangle =i\sigma_{y}K\left\vert \psi_{\mathrm{f}%
}\left(  t\right)  \right\rangle =\left[  e^{-iEt}\left\vert 0\right\rangle
-e^{iEt}\left\vert 1\right\rangle \right]  /\sqrt{2}$ for $0\leq t\leq
\pi/\left(  4E\right)  $. Its Bloch vector is $\mathbf{\tilde{a}}%
_{\mathcal{T}}\left(  t\right)  =\left(  -\cos(2Et)\text{, }-\sin(2Et)\text{,
}0\right)  $. Consequently, $\left\langle \psi_{\mathrm{f}}\left(  t\right)
\left\vert \tilde{\psi}_{\mathcal{T}}\left(  t\right)  \right.  \right\rangle
=0$, $\mathbf{a}_{\mathrm{f}}\left(  t\right)  \cdot\mathbf{\tilde{a}%
}_{\mathcal{T}}\left(  t\right)  =-1$, and $\mathbf{\tilde{a}}_{\mathcal{T}%
}\left(  t\right)  =-\mathbf{a}_{\mathrm{f}}\left(  t\right)  $. At every
instant, the (improperly parametrized) time-reversed state is orthogonal to
the corresponding forward state and its Bloch vector lies at the antipodal
point on the Bloch sphere. The expression of $\left\vert \tilde{\psi
}_{\mathcal{T}}\left(  t\right)  \right\rangle $ can also be obtained directly
from the time-reversed Hamiltonian. Since $\mathrm{H}_{\mathcal{T}}\left(
t^{\prime}\right)  =\mathcal{T}\mathrm{H}_{\mathrm{f}}\left(  -t^{\prime
}\right)  \mathcal{T}^{-1}=-E\sigma_{z}$, the corresponding propagator is
$U_{\mathcal{T}}\left(  t^{\prime}\right)  =e^{iE\sigma_{z}t^{\prime}}$.
Therefore, $U_{\mathcal{T}}^{-1}\left(  t\right)  =e^{-iE\sigma_{z}t}$ and
$\left\vert \tilde{\psi}_{\mathcal{T}}\left(  t\right)  \right\rangle
=U_{\mathcal{T}}^{-1}\left(  t\right)  \mathcal{T}\left\vert A\right\rangle
=e^{-iE\sigma_{z}t}\left[  \left\vert 0\right\rangle -\left\vert
1\right\rangle \right]  /\sqrt{2}=\left[  e^{-iEt}\left\vert 0\right\rangle
-e^{iEt}\left\vert 1\right\rangle \right]  /\sqrt{2}$, in agreement with the
expression obtained above. At the final time, $\left\vert \tilde{\psi
}_{\mathcal{T}}\left(  t_{B}\right)  \right\rangle \simeq\left[  \left\vert
0\right\rangle -i\left\vert 1\right\rangle \right]  /\sqrt{2}\simeq
\mathcal{T}\left\vert B\right\rangle $, where $\simeq$ denotes equality up to
an irrelevant global phase. This simple example makes the distinction between
the backward trajectory and the time-reversed trajectory particularly
transparent. The backward trajectory retraces the original geometric path in
the opposite direction, whereas the time-reversed trajectory is obtained by
applying $\mathcal{T}$ to the quantum states and, with the original time
parameterization, corresponds to the antipodal image of the forward trajectory
on the Bloch sphere.

\subsubsection{Second Example}

We consider a trajectory of a forward-evolving state of the form $t\mapsto$
$\left\vert \psi_{\mathrm{f}}\left(  t\right)  \right\rangle =\cos(\omega
_{0}t)\left\vert 0\right\rangle +e^{i\nu_{0}t}\sin(\omega_{0}t)\left\vert
1\right\rangle $ with $0\leq t\leq\pi/(2\omega_{0})$. Thus, the system evolves
from $\left\vert A\right\rangle =\left\vert 0\right\rangle $ to $\left\vert
B\right\rangle =\left\vert 1\right\rangle $ during the time interval $\left[
t_{A}\text{, }t_{B}\right]  =\left[  0\text{, }\pi/(2\omega_{0})\right]  $.
Omitting technical details, which can be found in
Refs.~\cite{uzdin12,cafaropra25}, we note that this trajectory can be
interpreted as the evolution generated by the time-dependent qubit Hamiltonian
$\mathrm{H}\left(  t\right)  \overset{\text{def}}{=}\mathbf{h}\left(
t\right)  \cdot\mathbf{\boldsymbol{\sigma}}$, where the magnetic field vector
$\mathbf{h}\left(  t\right)  $ is%
\begin{equation}
\mathbf{h}\left(  t\right)  \overset{\text{def}}{=}\left(
\begin{array}
[c]{c}%
-\frac{\dot{\beta}}{2}\cos(2\alpha)\sin(2\alpha)\cos\left(  \beta\right)
-\dot{\alpha}\sin\left(  \beta\right) \\
-\frac{\dot{\beta}}{2}\cos(2\alpha)\sin(2\alpha)\sin\left(  \beta\right)
+\dot{\alpha}\cos\left(  \beta\right) \\
\frac{\dot{\beta}}{2}\sin^{2}(2\alpha)
\end{array}
\right)  \text{,} \label{magno}%
\end{equation}
with $\alpha\left(  t\right)  \overset{\text{def}}{=}\omega_{0}t$,
$\beta\left(  t\right)  \overset{\text{def}}{=}\nu_{0}t$, $\omega_{0}\geq0$,
and $\nu_{0}\geq0$. Interestingly, for the above choice of parameters,
$\mathbf{h}\left(  -t\right)  \neq-\mathbf{h}\left(  t\right)  $, so that the
dynamics generated by this time-dependent Hamiltonian does not possess
time-reversal symmetry. After some algebra, the properly parametrized
time-reversed state, $\left\vert \psi_{\mathcal{T}}\left(  t^{\prime}\right)
\right\rangle \overset{\text{def}}{=}\mathcal{T}\left\vert \psi\left(
-t^{\prime}\right)  \right\rangle $ with $t^{\prime}\overset{\text{def}}{=}%
-t$, takes the form%
\begin{equation}
\left\vert \psi_{\mathcal{T}}\left(  t^{\prime}\right)  \right\rangle
=-e^{i\nu_{0}t^{\prime}}\left[  \cos(\frac{\pi}{2}-\omega_{0}t^{\prime
})\left\vert 0\right\rangle +e^{-i\nu_{0}t^{\prime}}\sin(\frac{\pi}{2}%
-\omega_{0}t^{\prime})\left\vert 1\right\rangle \right]  \text{,} \label{yoyo}%
\end{equation}
with $-\pi/(2\omega_{0})\leq t^{\prime}\leq0$. Eq. (\ref{yoyo}) shows that
$\left\vert \psi_{\mathcal{T}}(-\pi/(2\omega_{0}))\right\rangle \simeq
\left\vert 0\right\rangle =\mathcal{T}\left\vert B\right\rangle $ and
$\left\vert \psi_{\mathcal{T}}(0)\right\rangle \simeq\left\vert 1\right\rangle
=\mathcal{T}\left\vert A\right\rangle $. Using $t^{\prime}\overset{\text{def}%
}{=}-t$ and exploiting the physical equivalence of quantum states that differ
only by a global phase, the improperly parametrized time-reversed state
$\left\vert \tilde{\psi}_{\mathcal{T}}\left(  t\right)  \right\rangle
=\left\vert \psi_{\mathcal{T}}\left(  t^{\prime}\left(  t\right)  \right)
\right\rangle $ with $0\leq t\leq\pi/(2\omega_{0})$ can be written as%
\begin{equation}
\left\vert \tilde{\psi}_{\mathcal{T}}\left(  t\right)  \right\rangle
\simeq\cos(\frac{\pi}{2}+\omega_{0}t)\left\vert 0\right\rangle +e^{i\nu_{0}%
t}\sin(\frac{\pi}{2}+\omega_{0}t)\left\vert 1\right\rangle \text{.}%
\end{equation}
In particular, $\left\vert \tilde{\psi}_{\mathcal{T}}\left(  t\right)
\right\rangle \simeq\left\vert 1\right\rangle \simeq\mathcal{T}\left\vert
A\right\rangle $ and $\left\vert \tilde{\psi}_{\mathcal{T}}\left(
-\pi/(2\omega_{0})\right)  \right\rangle \simeq\left\vert 0\right\rangle
=\mathcal{T}\left\vert B\right\rangle $.

Following the calculations of the previous section, the instantaneous
accessible volume for the forward trajectory is $V\left(  t\right)  =\left(
\nu_{0}/4\right)  t\left\vert 1-\cos(2\omega_{0}t)\right\vert $. The
corresponding accessible and accessed volumes are%
\begin{equation}
\mathrm{V}_{\max}=\frac{\pi}{4}\frac{\nu_{0}}{\omega_{0}}=\mathrm{V}_{\max
}^{\mathcal{T}}\text{, and }\overline{\mathrm{V}}=\frac{\pi^{2}+4}{16\pi}%
\frac{\nu_{0}}{\omega_{0}}=\overline{\mathrm{V}}_{\mathcal{T}}\text{,}%
\end{equation}
respectively. Consequently, the complexity is invariant under time reversal.
We have,
\begin{equation}
\mathrm{C}\left[  \left\vert \psi_{\mathrm{f}}\left(  t\right)  \right\rangle
\right]  \overset{\text{def}}{=}\frac{\mathrm{V}_{\max}-\overline{\mathrm{V}}%
}{\mathrm{V}_{\max}}=\frac{3\pi^{2}-4}{4\pi^{2}}=\frac{\mathrm{V}_{\max
}^{\mathcal{T}}-\overline{\mathrm{V}}_{\mathcal{T}}}{\mathrm{V}_{\max
}^{\mathcal{T}}}\overset{\text{def}}{=}\mathrm{C}\left[  \left\vert
\tilde{\psi}_{\mathcal{T}}\left(  t\right)  \right\rangle \right]  \text{.}
\label{elly11}%
\end{equation}
This example therefore demonstrates that, although the underlying
time-dependent Hamiltonian breaks time-reversal symmetry, the proposed
complexity measure remains invariant under time reversal.

Next, we examine the behavior of our complexity measure under time translations.

\section{Time Translation Invariance}

In this section, we investigate the violation of time-translation invariance
of our complexity measure through simple considerations and illustrative examples.

\subsection{Considerations}

We begin by defining what we mean by time-translation invariance of our
complexity measure.

The complexity \textrm{C}$\left(  t_{A}\text{, }t_{B}\right)  $ in Eq.
(\ref{QCD}) is time-translation invariant iff \textrm{C}$\left(  t_{A}%
+\tau\text{, }t_{B}+\tau\right)  =$\textrm{C}$\left(  t_{A}\text{, }%
t_{B}\right)  $ for any $\tau\geq0$. Since time-translation invariance
requires a quantity to depend only on the duration of the evolution and not on
the location of the interval along the time axis, we examine this property by
partitioning the full evolution interval into $n$ equal subintervals, each of
duration $\Delta t\overset{\text{def}}{=}(t_{B}-t_{A})/n$. If the complexity
were time-translation invariant, all subpaths of equal duration would have the
same complexity, since each subinterval is related to the preceding one by a
time translation. Therefore, finding different complexity values for different
subpaths provides a direct demonstration of the violation of time-translation invariance.

Specifically, consider a quantum evolution described by the state $\left\vert
\psi\left(  t\right)  \right\rangle $, with $t_{A}\leq t\leq t_{B}$, and let
$\gamma_{\left[  t_{A}\text{, }t_{B}\right]  }\left(  t\right)  :t\mapsto
\left\vert \psi\left(  t\right)  \right\rangle $ denote the corresponding the
corresponding trajectory in projective Hilbert space. We say that the
complexity measure is time-translation invariant if, for any positive integer
$n$, the complexity associated with each of the $n$ equally spaced subpaths of
$\gamma_{\left[  t_{A}\text{, }t_{B}\right]  }$ is identical. More precisely,
having defined $\Delta t\overset{\text{def}}{=}\left(  t_{B}-t_{A}\right)
/n$, the complexity \textrm{C}$_{k}$ of the $k$-th subpath $\gamma_{\left[
t_{A}+\left(  k-1\right)  \Delta t\text{, }t_{A}+k\Delta t\text{ }\right]  }$
of $\gamma_{\left[  t_{A}\text{, }t_{B}\right]  }$ must satisfy%
\begin{equation}
\mathrm{C}_{k}\overset{\text{def}}{=}\mathrm{C}\left[  \gamma_{\left[
t_{A}+\left(  k-1\right)  \Delta t\text{, }t_{A}+k\Delta t\text{ }\right]
}\right]  =\mathrm{C}\left[  \gamma_{\left[  t_{A}\text{, }t_{A}+\Delta
t\text{ }\right]  }\right]  \text{,} \label{TTI}%
\end{equation}
for every $1\leq k\leq n$. Thus, time-translation invariance requires the
complexity of each subpath to depend only on the duration $\Delta t$ of the
corresponding time interval, and not on its temporal location, i.e., on the
particular value of $k$. Since this condition is required for any choice of
$n$, it expresses the invariance of the complexity under arbitrary
translations of the initial time along the evolution.

A convenient way to express the total complexity \textrm{C}$_{\mathrm{tot}}$
of the trajectory $\gamma_{\left[  t_{A}\text{, }t_{B}\right]  }$ in terms of
the complexities \textrm{C}$_{k}$ of its subpaths\ $\gamma_{\left[
t_{A}+\left(  k-1\right)  \Delta t\text{, }t_{A}+k\Delta t\text{ }\right]  }$
is through the following tautological decomposition:%
\begin{equation}
\mathrm{C}_{\mathrm{tot}}=\frac{1}{n}\sum_{k=1}^{n}\left(  \frac
{\mathrm{C}_{\mathrm{tot}}}{\mathrm{C}_{k}}\right)  \mathrm{C}_{k}\text{.}
\label{ta1}%
\end{equation}
Eq. (\ref{ta1}) expresses $\mathrm{C}_{\mathrm{tot}}$ as the arithmetic mean
of the \textquotedblleft scaled\textquotedblright\ subpath complexities
$\mathrm{C}_{k}$, where the factors $\mathrm{C}_{\mathrm{tot}}/\mathrm{C}_{k}$
quantify the relative magnitude of the total complexity with respect to the
complexity of the $k$-th subpath.

An interesting analogy can be drawn with the series composition of $n$
capacitors having capacitances $\mathrm{C}_{k}$, $1\leq k\leq n$. If
$\mathrm{C}_{\mathrm{tot}}$ in Eq. (\ref{ta1}) is replaced by the equivalent
capacitance $\mathrm{C}_{\mathrm{equivalent}}$, defined by $\mathrm{C}%
_{\mathrm{equivalent}}^{-1}=\sum_{k=1}^{n}1/\mathrm{C}_{k}$, then Eq.
(\ref{ta1}) becomes precisely the relation expressing the equivalent
capacitance of $n$ capacitors connected in series. In this case, the ratios
$\mathrm{C}_{\mathrm{equivalent}}/\mathrm{C}_{k}$ satisfy $\sum_{k=1}%
^{n}\mathrm{C}_{\mathrm{equivalent}}/\mathrm{C}_{k}=1$ and, consequently, each
ratio belongs to the interval $\left[  0\text{, }1\right]  $. Thus, they can
be interpreted as probability-like weights in the corresponding arithmetic
average. The analogy, however, does not extend beyond this formal
correspondence. In our complexity setting, three important differences arise.
First, unlike $\mathrm{C}_{\mathrm{equivalent}}$, the total complexity
$\mathrm{C}_{\mathrm{tot}}$ may be larger than $\mathrm{C}_{k}$ for one or
more subpaths. Second, unlike the equivalent capacitance, $\mathrm{C}%
_{\mathrm{tot}}$ is well defined independently of the existence of the
individual subpath complexities $\left\{  \mathrm{C}_{k}\right\}  _{1\leq
k\leq n}$. Third, unlike the ratios $\mathrm{C}_{\mathrm{equivalent}%
}/\mathrm{C}_{k}$, the scaling factors $\mathrm{C}_{\mathrm{tot}}%
/\mathrm{C}_{k}$ in Eq. (\ref{ta1}) do not, in general, behave as
probability-like weights.

When comparing our complexity measure with the arc-length distance on the
Bloch sphere, several remarks are worth emphasizing. Unlike the arc-length
distance \cite{anandan90},
\begin{equation}
\mathrm{s}\left(  t_{A}\text{, }t_{B}\right)  \overset{\text{def}}{=}\frac
{2}{\hslash}\int_{t_{A}}^{t_{B}}\Delta E\left(  t^{\prime}\right)  dt^{\prime
}=\frac{2}{\hslash}\sum_{k=1}^{n}\int_{t_{A}+(k-1)\Delta t}^{t_{A}+k\Delta
t}\Delta E\left(  t^{\prime}\right)  dt^{\prime}=\sum_{k=1}^{n}s\left(
t_{A}+(k-1)\Delta t\text{, }t_{A}+k\Delta t\right)  \text{,} \label{lisamarie}%
\end{equation}
our complexity measure, $\mathrm{C}_{\mathrm{tot}}=\mathrm{C}\left[
\gamma_{\left[  t_{A}\text{, }t_{B}\right]  }\right]  $, is not additive.
Nevertheless, like the arc-length distance, it can be time-translation
invariant when the quantum dynamics is generated by a time-independent
Hamiltonian. In contrast, for nonstationary Hamiltonian evolutions, neither
$\mathrm{s}\left(  t_{A}\text{, }t_{B}\right)  $ nor, in general,
$\mathrm{C}_{\mathrm{tot}}$ is time-translation invariant (see Fig. $5$). The
tautological decomposition in Eq. (\ref{ta1}) provides an instructive way to
characterize this distinction. When $\mathrm{C}_{\mathrm{tot}}$ is
time-translation invariant, all subpath complexities are identical,
$\mathrm{C}_{k}=\mathrm{C}_{\mathrm{tot}}$, and hence all scaling factors
satisfy $\mathrm{C}_{\mathrm{tot}}/\mathrm{C}_{k}=1$ for any $1\leq k\leq n$.
Consequently, Eq. (\ref{ta1}) reduces to an ordinary arithmetic average of the
subpath complexities. When time-translation invariance is broken, the
quantities $\mathrm{C}_{k}$ depend on the temporal location of the
corresponding subpath, and the scaling factors $\mathrm{C}_{\mathrm{tot}%
}/\mathrm{C}_{k}$ are no longer uniformly equal to one. In this case,
$\mathrm{C}_{\mathrm{tot}}$ can be viewed as a transition from an
\textquotedblleft exact\textquotedblright\ arithmetic average to a
\textquotedblleft scaled\textquotedblright\ arithmetic average of the subpath
complexities $\mathrm{C}_{k}$.

In what follows, we consider two simple examples to illustrate the concepts of
additivity and time translation invariance.\begin{figure}[t]
\centering
\includegraphics[width=0.75\textwidth] {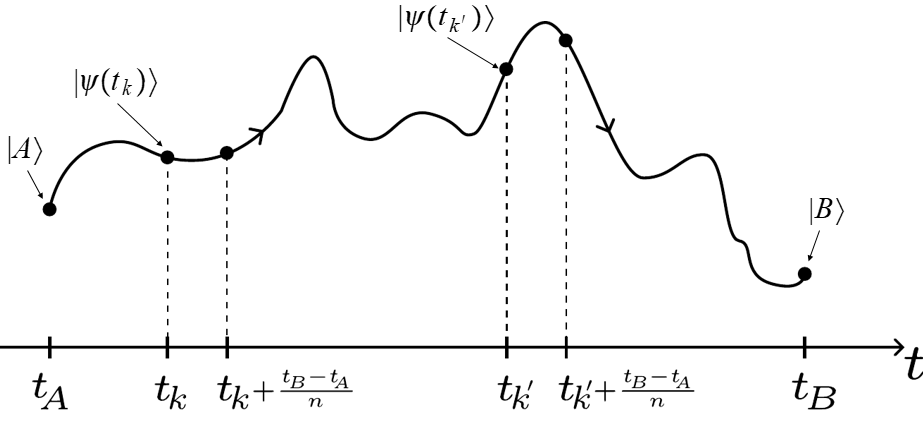}\caption{Sketch of a dynamical
path $t\mapsto\left\vert \psi\left(  t\right)  \right\rangle $ with $t_{A}\leq
t\leq t_{B}$ from $\left\vert A\right\rangle $ to $\left\vert B\right\rangle
$. The time interval $\left[  t_{A}\text{, }t_{B}\right]  $ is partitioned
into $n$ equal subintervals $\left[  t_{k-1}\text{, }t_{k}\right]  $, each of
duration $t_{k}-t_{k-1}=(t_{B}-t_{A})/n$ with $1\leq k\leq n$, $t_{0}=t_{A}$,
and $t_{n}=t_{B}$. The path length $s$ is additive under concatenation but, in
general, is not invariant under time translation. More specifically, for the
path length $s$, additivity implies that $s_{\left[  t_{A}\text{, }%
t_{B}\right]  }=\sum_{k=1}^{n}s_{\left[  t_{k-1}\text{, }t_{k}\right]  }$. In
general, however, the path length is not invariant under time translations,
since $s_{\left[  t_{k-1}\text{, }t_{k}\right]  }\neq s_{\left[  t_{k^{\prime
}-1}\text{, }t_{k^{\prime}}\right]  }$ if $k\neq k^{\prime}$. In contrast to
the path length, our complexity measure is generally neither additive nor
invariant under time translations.}%
\end{figure}

\subsection{Examples}

In the first example, we demonstrate the time-translation invariance of the
complexity measure for an evolution generated by a specific time-independent
Hamiltonian and a particular choice of initial state. In the second example,
we show that this invariance is generally broken for an evolution generated by
a particular time-dependent Hamiltonian.

\subsubsection{First example}

As a first example, consider the evolution from $\left\vert A\right\rangle
\overset{\text{def}}{=}\left[  \left\vert 0\right\rangle +\left\vert
1\right\rangle \right]  /\sqrt{2}$ to $\left\vert B\right\rangle
\overset{\text{def}}{=}\left[  \left\vert 0\right\rangle +i\left\vert
1\right\rangle \right]  /\sqrt{2}$ generated by the time-independent
Hamiltonian \textrm{H}$\overset{\text{def}}{=}E\sigma_{z}$ over the time
interval $\left[  0\text{, }\left(  \pi\hslash\right)  /(4E)\right]  $. To
illustrate time-translation invariance, we partition this interval into two
equal subintervals, $\left[  0\text{, }\left(  \pi\hslash\right)
/(4E)\right]  =\left[  0\text{, }\left(  \pi\hslash\right)  /(8E)\right]
\cup\left[  \left(  \pi\hslash\right)  /(8E)\text{, }\left(  \pi
\hslash\right)  /(4E)\right]  $. Accordingly, the evolution from $\left\vert
A\right\rangle $ to $\left\vert B\right\rangle $ passes through the
intermediate state $\left\vert C\right\rangle \overset{\text{def}}{=}\left[
\left\vert 0\right\rangle +e^{i\frac{\pi}{4}}\left\vert 1\right\rangle
\right]  /\sqrt{2}$. A direct calculation yields \textrm{C}$_{\left\vert
A\right\rangle \rightarrow\left\vert B\right\rangle }=$\textrm{C}$_{\left\vert
A\right\rangle \rightarrow\left\vert C\right\rangle }=$\textrm{C}$_{\left\vert
C\right\rangle \rightarrow\left\vert B\right\rangle }=1/2$, with
$\overline{\mathrm{V}}=\pi/16$ and \textrm{V}$_{\max}=\pi/8$ for each of the
three trajectories. Consequently, the corresponding scaling factors are
\textrm{C}$_{\left\vert A\right\rangle \rightarrow\left\vert B\right\rangle
}/$\textrm{C}$_{\left\vert A\right\rangle \rightarrow\left\vert C\right\rangle
}=$\textrm{C}$_{\left\vert A\right\rangle \rightarrow\left\vert B\right\rangle
}/$\textrm{C}$_{\left\vert C\right\rangle \rightarrow\left\vert B\right\rangle
}=1$. Thus, in this case, \textrm{C}$_{\left\vert A\right\rangle
\rightarrow\left\vert B\right\rangle }$ is simply the arithmetic average of
the complexities of the two subpaths, \textrm{C}$_{\left\vert A\right\rangle
\rightarrow\left\vert B\right\rangle }=(\mathrm{C}_{\left\vert A\right\rangle
\rightarrow\left\vert C\right\rangle }+\mathrm{C}_{\left\vert C\right\rangle
\rightarrow\left\vert B\right\rangle })/2$. Notice, however, that the
complexity measure is not additive:%
\begin{equation}
\mathrm{C}_{\left\vert A\right\rangle \rightarrow\left\vert B\right\rangle
}\neq\mathrm{C}_{\left\vert A\right\rangle \rightarrow\left\vert
C\right\rangle }+\mathrm{C}_{\left\vert C\right\rangle \rightarrow\left\vert
B\right\rangle }\text{.} \label{nonadditive}%
\end{equation}
By contrast, the arc-length distance is additive along the trajectory. Indeed,
$\mathrm{s}\left(  t_{A}\text{, }t_{B}\right)  =\mathrm{s}\left(  t_{A}\text{,
}t_{C}\right)  +\mathrm{s}\left(  t_{C}\text{, }t_{B}\right)  =\pi/2$, with
$\mathrm{s}\left(  t_{A}\text{, }t_{C}\right)  =\mathrm{s}\left(  t_{C}\text{,
}t_{B}\right)  =\pi/4$. This example therefore illustrates explicitly the
coexistence of time-translation invariance and nonadditivity of our complexity
measure for a specific stationary Hamiltonian evolution. The argument above
was presented for $n=2$. Its extension to an arbitrary number $n$ of equally
spaced temporal intervals is straightforward: for this time-independent
Hamiltonian and this initial state, all subpaths of equal duration have the
same complexity, and hence all corresponding scaling factors are equal to
unity. However, unlike path length, the time-independence of the Hamiltonian
does not, in general, guarantee that our proposed complexity measure is
invariant under time translations. Further details are provided in Appendix A.

Before moving to the second example, we reiterate that our proposed complexity
measure quantifies the relative inefficiency of state-space exploration rather
than the absolute volume explored. Consequently, in the limit of
infinitesimally short evolution intervals, the explored volume may vanish
while the complexity measure approaches a finite, nonzero value. This behavior
arises because the measure depends on the relative scaling of the
time-averaged accessed volume and the maximum accessible volume, rather than
on their absolute magnitudes. Indeed, in the short-time limit, both volumes
may vanish at the same rate, allowing their normalized difference to approach
a finite, nonzero value. In the case being investigated here, for example, we
find exact relations: $\overline{\mathrm{V}}\left(  \delta t\right)  =\frac
{E}{2\hslash}\delta t$ and \textrm{V}$_{\max}\left(  \delta t\right)
=\frac{E}{\hslash}\delta t$. Therefore, as $\delta t$ approaches
zero\textbf{,} $\overline{\mathrm{V}}\left(  \delta t\right)  /$%
\textrm{V}$_{\max}\left(  \delta t\right)  $ approaches $1/2$.

\subsubsection{Second example}

In the second example, we consider the evolution from $\left\vert
A\right\rangle \overset{\text{def}}{=}\left\vert 0\right\rangle $ to
$\left\vert B\right\rangle \overset{\text{def}}{=}\left\vert 1\right\rangle $,
generated by the time-varying Hamiltonian $\mathrm{H}\left(  t\right)
\overset{\text{def}}{=}\mathbf{h}\left(  t\right)  \cdot
\mathbf{\boldsymbol{\sigma}}$ over the time interval $\left[  0\text{, }%
\pi/(2\omega_{0})\right]  $, where $\mathbf{h}\left(  t\right)  $ appears in
Eq. (\ref{magno}). The corresponding evolving state vector is $\left\vert
\psi\left(  t\right)  \right\rangle =\cos(\omega_{0}t)\left\vert
0\right\rangle +e^{i\nu_{0}t}\sin(\omega_{0}t)\left\vert 1\right\rangle $. We
consider two different partitions of the evolution, corresponding to $n=2$ and
$n=4$.

Assume $n=2$ and partition the time interval $\left[  0\text{, }\pi
/(2\omega_{0})\right]  $ in two equally spaced time intervals so that $\left[
0\text{, }\pi/(2\omega_{0})\right]  =\left[  0\text{, }\pi/(4\omega
_{0})\right]  \cup\left[  \pi/(4\omega_{0})\text{, }\pi/(2\omega_{0})\right]
$. This means that the evolution from $\left\vert A\right\rangle $ to
$\left\vert B\right\rangle $ passes through the intermediate state $\left\vert
C\right\rangle \overset{\text{def}}{=}\left\vert \psi\left(  \pi/(4\omega
_{0})\right)  \right\rangle $. A direct calculation (for details, see Appendix
B) yields,%
\begin{align}
\mathrm{C}_{\left\vert A\right\rangle \rightarrow\left\vert B\right\rangle }
&  =(3\pi^{2}-4)/(4\pi^{2})\simeq0.65\text{, }\mathrm{C}_{\left\vert
A\right\rangle \rightarrow\left\vert C\right\rangle }=\left(  4\pi+\pi
^{2}-8\right)  /(2\pi^{2})\simeq0.73\text{, and}\nonumber\\
& \label{bruno}\\
\mathrm{C}_{\left\vert C\right\rangle \rightarrow\left\vert B\right\rangle }
&  =\left(  \pi^{2}-4\right)  /\pi^{2}\simeq0.59\text{.}\nonumber
\end{align}
These results immediately demonstrate two important properties of our
complexity measure. First, it is not additive, since \textrm{C}$_{\left\vert
A\right\rangle \rightarrow\left\vert B\right\rangle }\neq$\textrm{C}%
$_{\left\vert A\right\rangle \rightarrow\left\vert C\right\rangle }%
+$\textrm{C}$_{\left\vert C\right\rangle \rightarrow\left\vert B\right\rangle
}$. Second, it is not invariant under time translations, as evidenced by
\textrm{C}$_{\left\vert A\right\rangle \rightarrow\left\vert C\right\rangle
}\neq$\textrm{C}$_{\left\vert C\right\rangle \rightarrow\left\vert
B\right\rangle }$. Furthermore, the corresponding scale factors are not equal
to unity: \textrm{C}$_{\left\vert A\right\rangle \rightarrow\left\vert
B\right\rangle }/$\textrm{C}$_{\left\vert A\right\rangle \rightarrow\left\vert
C\right\rangle }=\left(  3\pi^{2}-4\right)  /\left(  8\pi+2\pi^{2}-16\right)
\simeq0.89\neq1$ and \textrm{C}$_{\left\vert A\right\rangle \rightarrow
\left\vert B\right\rangle }/$\textrm{C}$_{\left\vert C\right\rangle
\rightarrow\left\vert B\right\rangle }=\left(  3\pi^{2}-4\right)  /\left(
4\pi^{2}-16\right)  \simeq1.\,09\neq1$.

We next consider a finer partition with $n=4$, dividing the total interval
into four equally spaced subintervals:$\left[  0\text{, }\pi/(2\omega
_{0})\right]  =\left[  0\text{, }\pi/(8\omega_{0})\right]  \cup\left[
\pi/(8\omega_{0})\text{, }\pi/(4\omega_{0})\right]  \cup\left[  \pi
/(4\omega_{0})\text{, }3\pi/(8\omega_{0})\right]  \cup\left[  3\pi
/(8\omega_{0})\text{, }\pi/(2\omega_{0})\right]  $. In this case, the
evolution from $\left\vert A\right\rangle $ to $\left\vert B\right\rangle $
passes through the three intermediate states: $\left\vert D\right\rangle
\overset{\text{def}}{=}\left\vert \psi\left(  \pi/(8\omega_{0})\right)
\right\rangle $, $\left\vert C\right\rangle \overset{\text{def}}{=}\left\vert
\psi\left(  \pi/(4\omega_{0})\right)  \right\rangle $, and $\left\vert
E\right\rangle \overset{\text{def}}{=}\left\vert \psi\left(  3/(8\omega
_{0})\right)  \right\rangle $. After some straightforward, albeit tedious,
algebraic manipulations, we obtain%
\begin{align}
\mathrm{C}_{\left\vert A\right\rangle \rightarrow\left\vert D\right\rangle }
&  =\frac{8\sqrt{2}\pi+8\pi-32-\sqrt{2}\pi^{2}}{2\pi^{2}}\simeq0.75\text{,
}\mathrm{C}_{\left\vert D\right\rangle \rightarrow\left\vert C\right\rangle
}=\frac{8\sqrt{2}\pi+\pi^{2}-32}{2\pi^{2}}\simeq0.68\nonumber\\
\mathrm{C}_{\left\vert C\right\rangle \rightarrow\left\vert E\right\rangle }
&  =\frac{4\pi+\pi^{2}-16}{\pi^{2}}\simeq0.65\text{, and }\mathrm{C}%
_{\left\vert E\right\rangle \rightarrow\left\vert B\right\rangle }=\frac
{\sqrt{2}\pi^{2}+3\pi^{2}-32}{2\pi^{2}}\simeq0.58\text{.} \label{brunetto}%
\end{align}
Once again, the complexity assigned to the individual segments does not
combine additively to reproduce the complexity of the complete evolution, and
the complexities of different segments are not equal even when the
corresponding time intervals have the same duration. Thus, the $n=4$ partition
confirms both the non-additivity and the lack of time-translation invariance
of our complexity measure. Finally, recalling that \textrm{C}$_{\left\vert
A\right\rangle \rightarrow\left\vert B\right\rangle }=(3\pi^{2}-4)/(4\pi
^{2})\simeq0.65$, we emphasize that the complexity measure cannot be
interpreted simply as a measure of trajectory length. Indeed, the results
above show that a shorter segment of the trajectory can possess a larger
complexity than a longer segment. This illustrates the genuinely geometric
character of the proposed measure, which depends not only on the length of the
trajectory but also on the fraction of the accessible parameter-space volume
explored during the evolution.

Before presenting our conclusive observations, we remark that in this second
example with $n=4$, we also have $\mathrm{C}_{\left\vert A\right\rangle
\rightarrow\left\vert C\right\rangle }\simeq0.73$, $\mathrm{C}_{\left\vert
D\right\rangle \rightarrow\left\vert E\right\rangle }\simeq0.66$,
$\mathrm{C}_{\left\vert C\right\rangle \rightarrow\left\vert B\right\rangle
}\simeq0.59$, and \textrm{C}$_{\left\vert A\right\rangle \rightarrow\left\vert
B\right\rangle }\simeq0.65$. Therefore, recalling that $\left\vert
A\right\rangle \rightarrow\left\vert D\right\rangle \rightarrow\left\vert
C\right\rangle \rightarrow\left\vert E\right\rangle \rightarrow\left\vert
B\right\rangle $, from Eq. (\ref{brunetto}) and these latter estimates, we
have the following inequalities:
\begin{align}
\mathrm{C}_{\left\vert A\right\rangle \rightarrow\left\vert D\right\rangle
}+\mathrm{C}_{\left\vert D\right\rangle \rightarrow\left\vert C\right\rangle
}  &  \geq\mathrm{C}_{\left\vert A\right\rangle \rightarrow\left\vert
C\right\rangle }\text{, }\mathrm{C}_{\left\vert D\right\rangle \rightarrow
\left\vert C\right\rangle }+\mathrm{C}_{\left\vert C\right\rangle
\rightarrow\left\vert E\right\rangle }\geq\mathrm{C}_{\left\vert
D\right\rangle \rightarrow\left\vert E\right\rangle }\text{, }\nonumber\\
\mathrm{C}_{\left\vert C\right\rangle \rightarrow\left\vert E\right\rangle
}+\mathrm{C}_{\left\vert E\right\rangle \rightarrow\left\vert B\right\rangle
}  &  \geq\mathrm{C}_{\left\vert C\right\rangle \rightarrow\left\vert
B\right\rangle }\text{, }\mathrm{C}_{\left\vert A\right\rangle \rightarrow
\left\vert C\right\rangle }+\mathrm{C}_{\left\vert C\right\rangle
\rightarrow\left\vert B\right\rangle }\geq\mathrm{C}_{\left\vert
A\right\rangle \rightarrow\left\vert B\right\rangle }\text{.} \label{ineq}%
\end{align}
Although a general proof of the triangle inequality for the proposed
volume-based complexity measure has not yet been established, the illustrative
examples examined so far in this paper are consistent with this property.
However, a systematic analytical investigation of the conditions under which
the triangle inequality holds is left for future work.

\section{Conclusion}

In this paper, we investigated the invariance properties of an information
geometry-based complexity measure for the quantum evolution of two-level
systems. The measure (Eq. (\ref{QCD}) and Fig. $1$) is defined in terms of the
fraction of the accessible parameter-space volume that remains unexplored
during a dynamical transition, thereby providing a geometric characterization
of quantum evolution that is distinct from a measure based solely on
trajectory length. Our analysis has focused on three fundamental
transformations: changes of basis, time reversal, and time translation.

Basis independence tests whether the measure is intrinsic. Time-reversal
invariance tests whether complexity depends on orientation. Time-translation
invariance tests what temporal information the measure retains. The study of
these invariance properties is therefore not merely formal: it establishes the
geometric and dynamical content of the proposed complexity, identifying which
transformations leave the measure unchanged and which aspects of the
underlying quantum evolution remain physically encoded in it.

Our main findings can be summarized as follows:

\medskip

\begin{enumerate}
\item[{[i]}] \emph{Basis invariance}: We established that the proposed
complexity measure is invariant under arbitrary changes of basis (Eq.
(\ref{way17})), demonstrating that it is an intrinsic property of the quantum
evolution rather than of its representation (Fig. $2$).

\item[{[ii]}] \emph{Time-reversal symmetry}: We showed that the complexity
measure is invariant under time reversal (Eq. (\ref{w10})), assigning the same
complexity to a quantum evolution and its time-reversed counterpart (Figs. $3$
and $4$).

\item[{[iii]}] \emph{Non-additivity and broken time-translation invariance}:
We demonstrated that, in general, the complexity measure is neither additive
(Eqs. (\ref{nonadditive}), (\ref{bruno}), and (\ref{brunetto})) nor invariant
under time translations (Eqs. (\ref{bruno}) and (\ref{brunetto})), revealing a
nontrivial dependence on the temporal placement of the evolution and
distinguishing it from more conventional geometric measures of quantum motion
(Fig. $5$).
\end{enumerate}

\medskip\medskip

We first demonstrated that the proposed complexity measure is invariant under
changes of the representation used to describe the qubit dynamics (Eq.
(\ref{way17})). In particular, by considering different orthonormal bases and
the corresponding transformations of the Bloch-sphere coordinates, we showed
explicitly that the relevant volume elements, accessed volumes, and maximal
accessible volumes transform consistently so that the resulting complexity
remains unchanged (Eqs. (\ref{com1}), (\ref{com2B}), and (\ref{com3A})). This
basis independence confirms that the measure characterizes the underlying
quantum evolution rather than a particular choice of coordinates or
Hilbert-space representation.

We next investigated time reversal and distinguished carefully between the
backward evolution along a dynamical trajectory and the time-reversed
evolution obtained through the time-reversal transformation (Eq. (\ref{k1})).
For both stationary and time-dependent qubit Hamiltonians, including a
time-dependent example for which the Hamiltonian itself does not possess
time-reversal symmetry, we found that the proposed complexity measure is
unchanged under time reversal. Thus, the time reversal invariance of the
complexity (Eq. (\ref{w10})) does not require the underlying Hamiltonian
dynamics to be time-reversal symmetric. Rather, it follows from the geometric
construction of the measure and the corresponding transformation of the
accessible and accessed volumes.

Finally, we examined time-translation invariance (Eq. (\ref{TTI})). The fact
that the Hamiltonian of a system is time-independent does not imply that every
dynamical quantity associated with the system is necessarily time-translation
invariant. In particular, time-translation invariance of our proposed
complexity measure is not determined solely by whether the underlying
Hamiltonian is time-independent, but also depends on how the Hamiltonian
generates the temporal exploration of the relevant geometric space. To
understand this distinction, it is important to recognize that uniform
rotation of the Bloch vector on the Bloch sphere does not necessarily
correspond to uniform motion in spherical coordinates. Although a constant
Hamiltonian generates a uniform rotation of the Bloch vector in
three-dimensional space, the corresponding angular velocities in the
spherical-coordinate representation\textbf{,} $\theta$ and $\varphi$,\textbf{
}can vary with time. Consequently, even for a time-independent Hamiltonian,
the temporal evolution of the volume explored in the $\left(  \theta\text{,
}\varphi\right)  $-representation can exhibit nontrivial behavior, potentially
resulting in a complexity measure that is not time-translation invariant. For
a genuinely time-dependent Hamiltonian, equal-duration segments of the same
overall evolution generally possess different complexities. Explicit
partitions with two (Eq. (\ref{bruno})) and four (Eq. (\ref{brunetto})) equal
temporal intervals demonstrate that the complexity is neither additive nor
invariant under translations of the time interval. These results show that the
complexity depends on where a particular dynamical segment is situated within
the evolution and therefore retains information about the temporal structure
of the underlying dynamics. The lack of additivity and time-translation
invariance also clarifies the geometric meaning of the proposed quantity. The
complexity should not be interpreted simply as a measure of the length of a
quantum trajectory. Two segments with different lengths can exhibit different
complexities in a manner that is not determined by length alone, because the
measure also depends on the fraction of the accessible parameter-space volume
explored by the evolution. In this sense, the quantity captures a geometric
feature of the dynamical process that is complementary to path-based measures
of quantum evolution.

\medskip

Although the present analysis concerns a specific geometric complexity
measure, the transformation-based approach developed here can be applied more
broadly to investigate the symmetry properties of alternative measures of
quantum dynamical complexity. Furthermore, the present analysis is restricted
to pure-state evolution of two-level systems. It would therefore be
interesting to investigate how these invariance properties extend to
higher-dimensional quantum systems, mixed-state dynamics, and open quantum
evolutions. Such extensions may also clarify the relationship between the
present volume-based complexity and other geometric notions of quantum
complexity, including Krylov \cite{nath25,das26} and Nielsen-type
\cite{nielsen06} constructions.

\medskip

A potential technological application of the proposed information-geometric
complexity is the characterization and optimization of qubit-control protocols
\cite{nielsen06B,pastorello17,goll26,dong21,propson22,lucarelli26}. Its basis
independence ensures that the resulting complexity is an intrinsic descriptor
of the quantum evolution, independent of the particular representation or
measurement basis used to reconstruct the qubit dynamics, while its
time-reversal invariance makes it insensitive to the direction in which a
trajectory is traversed. At the same time, the absence of time-translation
invariance indicates that the complexity can retain information about the
temporal location of an evolution within a generally time-dependent control
process. Thus, two control protocols with comparable fidelity, duration, and
energy cost may nevertheless exhibit different geometric complexities because
they explore different portions of the accessible parameter space. This
suggests that the proposed measure could provide a control descriptor
complementary to conventional performance metrics and could be investigated as
an additional criterion for designing geometrically economical single-qubit
gates \cite{colmenar22}. Experimental state tomography
\cite{james01,schmied16} could provide a direct means of reconstructing the
Bloch-vector evolution and evaluating the associated complexity.

We leave to future work the investigation of whether this geometric
characterization correlates with experimentally relevant measures of control
robustness, sensitivity to systematic parameter errors, and susceptibility to
noise \cite{hocker14,poggi24,ding26}. Such studies could help further
elucidate the operational significance of the proposed geometric framework.

\begin{acknowledgments}
C.C. is grateful to the Griffiss Institute (Rome-NY) and to the United States
Air Force Research Laboratory (AFRL) Visiting Faculty Research Program (VFRP)
for providing support for this work. J.S. acknowledges support from the AFRL.
Any opinions, findings and conclusions or recommendations expressed in this
material are those of the authors and do not necessarily reflect the views of
the AFRL.
\end{acknowledgments}

\pagebreak

\appendix

\section{Stationary Hamiltonians and Time-Translation Invariance}

In this appendix, we first present an illustrative example demonstrating that
a time-independent Hamiltonian does not, in general, guarantee
time-translation invariance of the proposed complexity measure. We then
consider a second example in which the Hamiltonian is also time-independent,
but the complexity measure exhibits time-translation invariance. Finally, we
conclude with some remarks on the implications of these observations for the
construction and interpretation of our complexity measure.

\subsection{Nongeodesic evolution}

We consider the nongeodesic evolution of a qubit from the initial state
$\left\vert \psi\left(  t_{i}\right)  \right\rangle =\left\vert A\right\rangle
\overset{\text{def}}{=}\left\vert 0\right\rangle $ to the final state
$\left\vert \psi\left(  t_{f}\right)  \right\rangle =\left\vert B\right\rangle
\overset{\text{def}}{=}\left\vert +\right\rangle =\left(  \left\vert
0\right\rangle +\left\vert 1\right\rangle \right)  /\sqrt{2}$, governed by the
time-independent Hamiltonian $\mathrm{H}\overset{\text{def}}{=}(\hslash
\omega/2)\mathbf{n\cdot\boldsymbol{\sigma}}$ with energy uncertainty $\Delta
E\overset{\text{def}}{=}\sqrt{\left\langle 0\left\vert \mathrm{H}%
^{2}\right\vert 0\right\rangle -\left\langle 0\left\vert \mathrm{H}\right\vert
0\right\rangle ^{2}}=\hslash\omega/\sqrt{6}$. Here, $\mathbf{n}\overset
{\text{def}}{=}(1/\sqrt{3})\left(  1\text{, }1\text{, }1\right)  $ and
$\mathbf{\boldsymbol{\sigma}}\overset{\text{def}}{=}\left(  \sigma_{x}\text{,
}\sigma_{y}\text{, }\sigma_{z}\right)  $ denotes the vector of Pauli matrices.
A straightforward calculation shows that the evolved quantum state,
$\left\vert \psi\left(  t\right)  \right\rangle =e^{-\frac{i}{\hslash
}\mathrm{H}t}\left\vert 0\right\rangle $ with $t_{i}\leq t\leq t_{f}$, takes
the form%
\begin{equation}
\left\vert \psi\left(  t\right)  \right\rangle =\left[  \cos\left(
\frac{\omega t}{2}\right)  -i\frac{1}{\sqrt{3}}\sin(\frac{\omega t}%
{2})\right]  \left\vert 0\right\rangle -i\frac{1+i}{\sqrt{3}}\sin\left(
\frac{\omega t}{2}\right)  \left\vert 1\right\rangle \text{.} \label{voice1a}%
\end{equation}
From Eq. (\ref{voice1a})\textbf{,} we observe that $\left\vert \psi\left(
t_{f}\right)  \right\rangle $ is physically equivalent to $\left\vert
+\right\rangle $, i.e., $\left\vert \psi\left(  t_{f}\right)  \right\rangle
=e^{i\phi}\left\vert +\right\rangle $ for some phase $\phi\in%
%TCIMACRO{\U{211d} }%
%BeginExpansion
\mathbb{R}
%EndExpansion
$, if and only if%
\begin{equation}
\frac{-i\frac{1+i}{\sqrt{3}}\sin\left(  \frac{\omega t_{f}}{2}\right)  }%
{\cos\left(  \frac{\omega t_{f}}{2}\right)  -i\frac{1}{\sqrt{3}}\sin
(\frac{\omega t_{f}}{2})}=1\text{.}%
\end{equation}
Solving this condition yields $t_{f}=\left(  2\pi\right)  /(3\omega)$. In what
follows, we assume to consider $t_{i}\overset{\text{def}}{=}0$ and
$t_{f}\overset{\text{def}}{=}\left(  2\pi\right)  /(3\omega)$. Using the
Bloch-sphere parametrization,
\begin{equation}
\left\vert \psi\left(  t\right)  \right\rangle =a(t)\left\vert 0\right\rangle
+b(t)\left\vert 1\right\rangle =\cos\left[  \frac{\theta\left(  t\right)  }%
{2}\right]  \left\vert 0\right\rangle +e^{i\varphi\left(  t\right)  }%
\sin\left[  \frac{\theta\left(  t\right)  }{2}\right]  \left\vert
1\right\rangle \text{,}%
\end{equation}
the polar and azimuthal angles are determined by the complex probability
amplitudes $a(t)$ and $b(t)$ as $\theta\left(  t\right)  =2\arccos\left[
\left\vert a(t)\right\vert \right]  $ and $\varphi\left(  t\right)
=\arg\left[  b\left(  t\right)  \right]  -\arg\left[  a\left(  t\right)
\right]  $, respectively. Here, the normalization condition $\left\vert
a\left(  t\right)  \right\vert ^{2}+\left\vert b(t)\right\vert ^{2}=1$ is
assumed. For the time interval under consideration, $t_{i}\overset{\text{def}%
}{=}0$ and $t_{f}\overset{\text{def}}{=}\left(  2\pi\right)  /(3\omega)$,
substituting the amplitudes $a(t)$ and $b(t)$ from Eq. (\ref{voice1a}) into
these expressions yields the corresponding Bloch-sphere angles $\theta\left(
t\right)  $ and $\varphi\left(  t\right)  $. After some algebraic
manipulations, the polar angle can be expressed as follows:
\begin{equation}
\theta\left(  t\right)  =2\arccos\left[  \sqrt{1-\frac{2}{3}\sin^{2}\left(
\frac{\omega t}{2}\right)  }\right]  \text{,} \label{ava1}%
\end{equation}
with $\theta\left(  0\right)  =0$ and $\theta(\frac{2\pi}{3\omega})=\pi/2$.
Moreover, the azimuthal angle can be written as follows:
\begin{equation}
\varphi\left(  t\right)  =-\frac{\pi}{4}+\arctan\left[  \frac{1}{\sqrt{3}}%
\tan\left(  \frac{\omega t}{2}\right)  \right]  \text{,} \label{ava2}%
\end{equation}
with $\varphi\left(  0\right)  =-\frac{\pi}{4}$ and $\varphi(\frac{2\pi
}{3\omega})=0$. We observe that $\theta\left(  t\right)  $ and $\varphi\left(
t\right)  $ given in\ Eqs. (\ref{ava1}) and (\ref{ava2}), respectively, are
strictly monotonically increasing over the interval $\left[  0\text{, }\left(
2\pi\right)  /(3\omega)\right]  $. We now partition this interval into two
subintervals of equal duration: $\left[  0\text{, }\left(  2\pi\right)
/(3\omega)\right]  =\left[  0\text{, }\pi/(3\omega)\right]  \cup\left[
\pi/(3\omega)\text{, }(2\pi)/(3\omega)\right]  $. Defining the intermediate
state as $\left\vert C\right\rangle \overset{\text{def}}{=}\left\vert
\psi\left(  \pi/(3\omega)\right)  \right\rangle $, we evaluate the complexity
of the evolution from the initial state $\left\vert A\right\rangle $ to
$\left\vert C\right\rangle $ and compare it with the complexity of the
subsequent evolution from $\left\vert C\right\rangle $ to the final state
$\left\vert B\right\rangle $. This comparison allows us to investigate how the
complexity of the evolution is distributed across two consecutive intervals of
equal duration,%
\begin{equation}
\left\vert A\right\rangle _{t=0}\overset{\mathrm{C}_{\left\vert A\right\rangle
\rightarrow\left\vert C\right\rangle }}{\longrightarrow}\left\vert
C\right\rangle _{t=\frac{\pi}{3\omega}}\overset{\mathrm{C}_{\left\vert
C\right\rangle \rightarrow\left\vert B\right\rangle }}{\longrightarrow
}\left\vert B\right\rangle _{t=\frac{2\pi}{3\omega}}:\text{
\textrm{nongeodesic evolution}.}%
\end{equation}

For the evolution from $\left\vert A\right\rangle $ to $\left\vert
C\right\rangle $, the instantaneous volume $V\left(  t\right)  $ is given by%
\begin{align}
V\left(  t\right)   &  =\frac{1}{4}\left\vert \left(  \int_{\theta\left(
0\right)  }^{\theta\left(  t\right)  }\sin(\theta)d\theta\right)  \left(
\int_{\varphi\left(  0\right)  }^{\varphi\left(  t\right)  }d\varphi\right)
\right\vert \nonumber\\
&  =\frac{1}{4}\left\vert \left\{  1-\cos\left[  2\arccos\left(  \sqrt
{1-\frac{2}{3}\sin^{2}(\frac{\omega t}{2})}\right)  \right]  \right\}
\arctan\left[  \frac{1}{\sqrt{3}}\tan(\frac{\omega t}{2})\right]  \right\vert
\text{.} \label{vox5}%
\end{align}
The accessed volume, defined as $\overline{\mathrm{V}}\overset{\text{def}}%
{=}\left(  t_{f}-t_{i}\right)  ^{-1}\int_{t_{i}}^{t_{f}}V(t)dt$, can be
estimated numerically using Eq. (\ref{vox5}) by setting $t_{i}=0$ and
$t_{f}=\pi/\left(  3\omega\right)  $. This yields $\left[  \overline
{\mathrm{V}}\right]  _{_{\left\vert A\right\rangle \rightarrow\left\vert
C\right\rangle }}\simeq6.77\times10^{-3}$, a value that is independent of the
specific choice of $\omega$. Finally, the accessible volume is given by
\begin{equation}
\left[  \mathrm{V}_{\max}\right]  _{_{\left\vert A\right\rangle \rightarrow
\left\vert C\right\rangle }}=\frac{1}{4}\left(  \int_{\theta_{\min}}%
^{\theta_{\max}}\sin(\theta)d\theta\right)  \left(  \int_{\varphi_{\min}%
}^{\varphi_{\max}}d\varphi\right)  \simeq2.\,68\times10^{-2}\text{,}%
\end{equation}
where $\theta_{\min}=0$, $\theta_{\max}=2\arccos(\sqrt{5/6})$, $\varphi_{\min
}=-\pi/4$, and $\varphi_{\max}=\pi/4-\arctan(3)$. \ Therefore, the quantum IGC
reduces to
\begin{equation}
\mathrm{C}_{\left\vert A\right\rangle \rightarrow\left\vert C\right\rangle
}\overset{\text{def}}{=}\frac{\left[  \mathrm{V}_{\max}\right]  _{_{\left\vert
A\right\rangle \rightarrow\left\vert C\right\rangle }}-\left[  \overline
{\mathrm{V}}\right]  _{_{\left\vert A\right\rangle \rightarrow\left\vert
C\right\rangle }}}{\left[  \mathrm{V}_{\max}\right]  _{_{\left\vert
A\right\rangle \rightarrow\left\vert C\right\rangle }}}\simeq0.75\text{.}
\label{vox4b}%
\end{equation}

For the evolution from $\left\vert C\right\rangle $ to $\left\vert
B\right\rangle $, the instantaneous volume $V\left(  t\right)  $ is equal to%
\begin{align}
V\left(  t\right)   &  =\frac{1}{4}\left\vert \left(  \int_{\theta\left(
\frac{\pi}{3\omega}\right)  }^{\theta\left(  t\right)  }\sin(\theta
)d\theta\right)  \left(  \int_{\varphi\left(  \frac{\pi}{3\omega}\right)
}^{\varphi\left(  t\right)  }d\varphi\right)  \right\vert \nonumber\\
&  =\frac{1}{4}\left\vert \left\{  \cos\left[  2\arccos(\sqrt{\frac{5}{6}%
})\right]  -\cos\left[  2\arccos\left(  \sqrt{1-\frac{2}{3}\sin^{2}%
(\frac{\omega t}{2})}\right)  \right]  \right\}  \allowbreak\left(
\arctan\left(  \frac{1}{3}\sqrt{3}\tan\frac{1}{2}t\omega\right)  -\frac{1}%
{2}\pi+\arctan3\right)  \right\vert \text{.} \label{vox6}%
\end{align}
The accessed volume, defined as $\overline{\mathrm{V}}\overset{\text{def}}%
{=}\left(  t_{f}-t_{i}\right)  ^{-1}\int_{t_{i}}^{t_{f}}V(t)dt$, can be
estimated numerically using Eq. (\ref{vox6}) by putting $t_{i}=\pi/(3\omega)$
and $t_{f}=\left(  2\pi\right)  /\left(  3\omega\right)  $. This leads to
$\left[  \overline{\mathrm{V}}\right]  _{_{\left\vert C\right\rangle
\rightarrow\left\vert B\right\rangle }}\simeq2.41\times10^{-2}$, a value that
is independent of the specific choice of $\omega$. Finally, the accessible
volume becomes
\begin{equation}
\left[  \mathrm{V}_{\max}\right]  _{_{\left\vert C\right\rangle \rightarrow
\left\vert B\right\rangle }}=\frac{1}{4}\left(  \int_{\theta_{\min}}%
^{\theta_{\max}}\sin(\theta)d\theta\right)  \left(  \int_{\varphi_{\min}%
}^{\varphi_{\max}}d\varphi\right)  \simeq7.73\times10^{-2}\text{,}%
\end{equation}
where $\theta_{\min}=2\arccos(\sqrt{5/6})$, $\theta_{\max}=\pi/2$,
$\varphi_{\min}=\pi/4-\arctan(3)$, and $\varphi_{\max}=0$. Therefore, the
quantum IGC reduces to
\begin{equation}
\mathrm{C}_{\left\vert C\right\rangle \rightarrow\left\vert B\right\rangle
}\overset{\text{def}}{=}\frac{\left[  \mathrm{V}_{\max}\right]  _{_{\left\vert
C\right\rangle \rightarrow\left\vert B\right\rangle }}-\left[  \overline
{\mathrm{V}}\right]  _{_{\left\vert C\right\rangle \rightarrow\left\vert
B\right\rangle }}}{\left[  \mathrm{V}_{\max}\right]  _{_{\left\vert
C\right\rangle \rightarrow\left\vert B\right\rangle }}}\simeq0.69\text{.}
\label{vox5b}%
\end{equation}
Taken together, Eqs. (\ref{vox4b}) and (\ref{vox5b}) demonstrate that the
complexity of quantum evolution need not be invariant under time translations,
even when the system is governed by a time-independent Hamiltonian. This
observation highlights a subtle yet important feature of the proposed
complexity measure: the temporal homogeneity of the underlying dynamics does
not, in itself, guarantee the time-translation invariance of the complexity.

Unlike the trajectory length, which is invariant under time translations for
evolution generated by a time-independent Hamiltonian, the proposed
volume-based complexity measure need not share this invariance. This
distinction reflects the different geometric information captured by the two
quantities: whereas the trajectory length depends only on the distance
traversed, the complexity measure depends on the volume explored relative to
the maximum accessible volume over the interval considered.

\subsection{Geodesic evolution}

Interestingly, the evolution from $\left\vert A\right\rangle \overset
{\text{def}}{=}\left\vert 0\right\rangle $ to $\left\vert B\right\rangle
\overset{\text{def}}{=}\left\vert +\right\rangle $ can also be realized along
a geodesic path generated by the time-independent Hamiltonian $\mathrm{H}%
\overset{\text{def}}{=}(1/\sqrt{6})\hslash\omega\sigma_{y}$ with energy
uncertainty $\Delta E=\hslash\omega/\sqrt{6}$. \ The corresponding evolved
normalized quantum state, $\left\vert \psi\left(  t\right)  \right\rangle
=e^{-\frac{i}{\hslash}\mathrm{H}t}\left\vert 0\right\rangle $ with $t_{i}\leq
t\leq t_{f}$, is given by%
\begin{equation}
\left\vert \psi\left(  t\right)  \right\rangle =\cos\left(  \frac{\omega
t}{\sqrt{6}}\right)  \left\vert 0\right\rangle +\sin\left(  \frac{\omega
t}{\sqrt{6}}\right)  \left\vert 1\right\rangle \text{.}%
\end{equation}
From Eq. (\ref{voice1a}), we identify the initial and final times as
$t_{i}\overset{\text{def}}{=}0$ and $t_{f}\overset{\text{def}}{=}(\pi\sqrt
{6})/\left(  4\omega\right)  $, respectively. Interestingly, $t_{f}$ coincides
with the minimum time $t_{\mathrm{geo}}$ required to evolve from $\left\vert
0\right\rangle $ to $\left\vert +\right\rangle $ under a Hamiltonian
$\mathrm{H}$ with energy uncertainty $\Delta E=\hslash\omega/\sqrt{6}$.
Indeed, under these conditions, the minimum time becomes%
\begin{equation}
t_{\mathrm{geo}}\overset{\text{def}}{=}\frac{\hslash\arccos\left[  \left\vert
\left\langle 0\left\vert +\right.  \right\rangle \right\vert \right]  }{\Delta
E}=\frac{\sqrt{6}\arccos(1/\sqrt{2})}{\omega}=\frac{\pi\sqrt{6}}{4\omega
}=t_{f}\text{.}%
\end{equation}
In the present scenario, the polar and azimuthal angles specifying the
Bloch-sphere representation of the state $\left\vert \psi\left(  t\right)
\right\rangle $ in Eq. (\ref{voice1a}) are given by $\theta\left(  t\right)
=2\omega t/\sqrt{6}$ and $\varphi\left(  t\right)  =0$, respectively, with
$0\leq t\leq(\pi\sqrt{6})/(4\omega)$. Consider the geodesic evolution from
$\left\vert A\right\rangle $ to $\left\vert B\right\rangle $, with
intermediate state $\left\vert C\right\rangle $,%
\begin{equation}
\left\vert A\right\rangle _{t=0}\overset{\mathrm{C}_{\left\vert A\right\rangle
\rightarrow\left\vert C\right\rangle }}{\longrightarrow}\left\vert
C\right\rangle _{t=\frac{\pi\sqrt{6}}{8\omega}}\overset{\mathrm{C}_{\left\vert
C\right\rangle \rightarrow\left\vert B\right\rangle }}{\longrightarrow
}\left\vert B\right\rangle _{t=\frac{\pi\sqrt{6}}{4\omega}}:\text{
\textrm{geodesic evolution}.}%
\end{equation}
A straightforward calculation then yields the following expressions:%
\begin{equation}
\mathrm{C}_{\left\vert A\right\rangle \rightarrow\left\vert C\right\rangle
}\overset{\text{def}}{=}\frac{\left[  \mathrm{V}_{\max}\right]  _{\left\vert
A\right\rangle \rightarrow\left\vert C\right\rangle }-\left[  \overline
{\mathrm{V}}\right]  _{\left\vert A\right\rangle \rightarrow\left\vert
C\right\rangle }}{\left[  \mathrm{V}_{\max}\right]  _{\left\vert
A\right\rangle \rightarrow\left\vert C\right\rangle }}=1/2=\frac{\left[
\mathrm{V}_{\max}\right]  _{\left\vert C\right\rangle \rightarrow\left\vert
B\right\rangle }-\left[  \overline{\mathrm{V}}\right]  _{\left\vert
C\right\rangle \rightarrow\left\vert B\right\rangle }}{\left[  \mathrm{V}%
_{\max}\right]  _{\left\vert C\right\rangle \rightarrow\left\vert
B\right\rangle }}=\mathrm{C}_{\left\vert C\right\rangle \rightarrow\left\vert
B\right\rangle }\text{,}%
\end{equation}
where $\left\vert C\right\rangle \overset{\text{def}}{=}$ $\left\vert
\psi(t_{f}/2)\right\rangle $.

\medskip

\subsection{Further Remarks}

A few remarks are in order. First, symmetries of the Hamiltonian need not be
necessarily symmetries of our proposed complexity measure. Indeed, for
instance, while our proposed complexity measure is time-reversal invariant for
arbitrary qubit Hamiltonians, time-independent Hamiltonians can break
time-reversal symmetry. Therefore, the fact that time-independent Hamiltonians
are time-translation invariant does not necessarily imply that our complexity
measure should be time-translation invariant for any quantum evolution
specified by a stationary Hamiltonian. Time-translation invariance of the
Hamiltonian is a property of the generator of the dynamics, whereas
time-translation invariance of our complexity measure is a property of the
resulting trajectory and the way its explored volume is evaluated. The
volume-based measure depends on the geometric construction of the accessed
region over each interval, as well as on the normalization used to define the
measure. Second, there are indications that the proposed volume-based
complexity measure captures features of quantum evolution beyond those encoded
in trajectory length is provided by its time-translation behavior. For a
time-independent qubit Hamiltonian, the geodesic efficiency \cite{anandan90}
remains invariant under time translations of an evolution interval of fixed
duration, since both the actual trajectory length and the geodesic distance
between the endpoint states remain unchanged. Finally, we have not yet
identified general necessary and sufficient conditions for time-translation
invariance of the proposed complexity measure under either stationary or
nonstationary Hamiltonian evolution. Establishing such conditions requires a
systematic investigation of the interplay between the dynamics, the geometry
of the explored region, and the normalization entering the definition of the
measure. We anticipate that further work will clarify these relationships and
provide a deeper understanding of the features of quantum evolution captured
by our volume-based approach. With these remarks, we conclude our discussion.

\section{Derivation of Eq. (\ref{bruno})}

In this appendix, we provide details of the complexity calculations for the
second example discussed in Section V. In particular, we consider the
partition with $n=2$ and explicitly calculate the three corresponding
complexities, \textrm{C}$_{\left\vert A\right\rangle \rightarrow\left\vert
B\right\rangle }$, \textrm{C}$_{\left\vert A\right\rangle \rightarrow
\left\vert C\right\rangle }$, and \textrm{C}$_{\left\vert C\right\rangle
\rightarrow\left\vert B\right\rangle }$ in Eq. (\ref{bruno}).

\medskip

First, we consider the evolution from $\left\vert A\right\rangle $ to
$\left\vert B\right\rangle $, for which $\theta\left(  t\right)  =2\omega
_{0}t$, $\varphi\left(  t\right)  =\nu_{0}t$, and $t\in\left[  0\text{, }%
\pi/(2\omega_{0})\right]  $. When both spherical angles evolve during the
quantum evolution, the instantaneous accessed volume is given by $V\left(
t\right)  \overset{\text{def}}{=}(1/4)\left\vert \varphi_{t}-\varphi
_{i}\right\vert \left\vert \cos\left(  \theta_{i}\right)  -\cos\left(
\theta_{t}\right)  \right\vert $. For the present evolution, this expression
reduces to
\begin{equation}
\left[  V\left(  t\right)  \right]  _{\left\vert A\right\rangle \rightarrow
\left\vert B\right\rangle }=\frac{\nu_{0}t}{4}\left[  1-\cos(2\omega
_{0}t)\right]  \text{.} \label{volle0}%
\end{equation}
Furthermore, since $\theta_{\min}=0$, $\theta_{\max}=\pi$, $\varphi_{\min}=0$,
and $\varphi_{\max}=\frac{\pi}{2}\frac{\nu_{0}}{\omega_{0}}$, the
time-averaged accessed volume and the corresponding maximally accessible
volume are%
\begin{equation}
\left[  \overline{\mathrm{V}}\right]  _{\left\vert A\right\rangle
\rightarrow\left\vert B\right\rangle }=\frac{\pi^{2}+4}{16\pi}\frac{\nu_{0}%
}{\omega_{0}}\text{, and }\left[  \mathrm{V}_{\max}\right]  _{\left\vert
A\right\rangle \rightarrow\left\vert B\right\rangle }=\frac{\pi}{4}\frac
{\nu_{0}}{\omega_{0}}\text{,} \label{volle1}%
\end{equation}
respectively. Therefore, using Eq. (\ref{volle1}), the complexity
\textrm{C}$_{\left\vert A\right\rangle \rightarrow\left\vert B\right\rangle }$
becomes%
\begin{equation}
\mathrm{C}_{\left\vert A\right\rangle \rightarrow\left\vert B\right\rangle
}=\frac{\left[  \mathrm{V}_{\max}\right]  _{\left\vert A\right\rangle
\rightarrow\left\vert B\right\rangle }-\left[  \overline{\mathrm{V}}\right]
_{\left\vert A\right\rangle \rightarrow\left\vert B\right\rangle }}{\left[
\mathrm{V}_{\max}\right]  _{\left\vert A\right\rangle \rightarrow\left\vert
B\right\rangle }}=\frac{3\pi^{2}-4}{4\pi^{2}}\simeq0.65\text{.} \label{UNO}%
\end{equation}

Second, we consider the evolution from $\left\vert A\right\rangle $ to
$\left\vert C\right\rangle $, for which $\theta\left(  t\right)  =2\omega
_{0}t$, $\varphi\left(  t\right)  =\nu_{0}t$, and $t\in\left[  0\text{, }%
\pi/(4\omega_{0})\right]  $. Since the instantaneous volume $\left[  V\left(
t\right)  \right]  _{\left\vert A\right\rangle \rightarrow\left\vert
C\right\rangle }$ is given by the same expression as that of $\left[  V\left(
t\right)  \right]  _{\left\vert A\right\rangle \rightarrow\left\vert
B\right\rangle }$ in Eq. (\ref{volle0}), and since $\theta_{\min}=0$,
$\theta_{\max}=\pi/2$, $\varphi_{\min}=0$, and $\varphi_{\max}=\frac{\pi}%
{4}\frac{\nu_{0}}{\omega_{0}}$, we obtain%
\begin{equation}
\left[  \overline{\mathrm{V}}\right]  _{\left\vert A\right\rangle
\rightarrow\left\vert C\right\rangle }=\frac{\pi^{2}-4\pi+8}{32\pi}\frac
{\nu_{0}}{\omega_{0}}\text{, and }\left[  \mathrm{V}_{\max}\right]
_{\left\vert A\right\rangle \rightarrow\left\vert C\right\rangle }=\frac{\pi
}{16}\frac{\nu_{0}}{\omega_{0}}\text{.} \label{volle2}%
\end{equation}
Therefore, making use of Eq. (\ref{volle2}), the complexity \textrm{C}%
$_{\left\vert A\right\rangle \rightarrow\left\vert C\right\rangle }$ reduces
to%
\begin{equation}
\mathrm{C}_{\left\vert A\right\rangle \rightarrow\left\vert C\right\rangle
}=\frac{\left[  \mathrm{V}_{\max}\right]  _{\left\vert A\right\rangle
\rightarrow\left\vert C\right\rangle }-\left[  \overline{\mathrm{V}}\right]
_{\left\vert A\right\rangle \rightarrow\left\vert C\right\rangle }}{\left[
\mathrm{V}_{\max}\right]  _{\left\vert A\right\rangle \rightarrow\left\vert
C\right\rangle }}=\frac{4\pi+\pi^{2}-8}{2\pi^{2}}\simeq0.73\text{.}
\label{DUE}%
\end{equation}

Finally, consider the evolution from $\left\vert C\right\rangle $ to
$\left\vert B\right\rangle $, for which $\theta\left(  t\right)  =2\omega
_{0}t$, $\varphi\left(  t\right)  =\nu_{0}t$, and $t\in\left[  \pi
/(4\omega_{0})\text{, }\pi/(2\omega_{0})\right]  $. In this case, the
instantaneous accessed volume is given by
\begin{equation}
\left[  V\left(  t\right)  \right]  _{\left\vert C\right\rangle \rightarrow
\left\vert B\right\rangle }=\frac{\nu_{0}}{4}\left(  t-\frac{\pi}{4\omega_{0}%
}\right)  \left[  \cos(2\omega_{0}t)\right]  \text{.}%
\end{equation}
Furthermore, since $\theta_{\min}=\pi/2$, $\theta_{\max}=\pi$, $\varphi_{\min
}=\frac{\pi}{4}\frac{\nu_{0}}{\omega_{0}}$, and $\varphi_{\max}=\frac{\pi}%
{2}\frac{\nu_{0}}{\omega_{0}}$, we have
\begin{equation}
\left[  \overline{\mathrm{V}}\right]  _{\left\vert C\right\rangle
\rightarrow\left\vert B\right\rangle }=\frac{1}{4\pi}\frac{\nu_{0}}{\omega
_{0}}\text{, and }\left[  \mathrm{V}_{\max}\right]  _{\left\vert
C\right\rangle \rightarrow\left\vert B\right\rangle }=\frac{\pi}{16}\frac
{\nu_{0}}{\omega_{0}}\text{.} \label{volle3}%
\end{equation}
Consequently, making use of Eq. (\ref{volle3}), the complexity \textrm{C}%
$_{\left\vert C\right\rangle \rightarrow\left\vert B\right\rangle }$ reduces
to%
\begin{equation}
\mathrm{C}_{\left\vert C\right\rangle \rightarrow\left\vert B\right\rangle
}=\frac{\left[  \mathrm{V}_{\max}\right]  _{\left\vert C\right\rangle
\rightarrow\left\vert B\right\rangle }-\left[  \overline{\mathrm{V}}\right]
_{\left\vert C\right\rangle \rightarrow\left\vert B\right\rangle }}{\text{
}\left[  \mathrm{V}_{\max}\right]  _{\left\vert C\right\rangle \rightarrow
\left\vert B\right\rangle }}=\frac{\pi^{2}-4}{\pi^{2}}\simeq0.59\text{.}
\label{TRE}%
\end{equation}
With Eqs. (\ref{UNO}), (\ref{DUE}), (\ref{TRE}) established, we conclude our discussion.

\end{document}